\documentclass[11pt,a4paper]{article}
\usepackage[T1]{fontenc}
\usepackage{lmodern,mathtools,amssymb,amsthm,booktabs,array}
\usepackage[left=27mm,right=27mm,top=26mm,bottom=26mm,headheight=15pt,headsep=7mm]{geometry}
\usepackage{microtype,xcolor,fancyhdr}
\usepackage{xurl}
\definecolor{navy}{HTML}{193649}
\definecolor{teal}{HTML}{046563}
\usepackage[hypertexnames=false,colorlinks=true,citecolor=teal,linkcolor=teal,urlcolor=teal,
pdftitle={Higher-Order Noise Stability on the Boolean Cube},pdfauthor={Vu Khac Ky}]{hyperref}
\newcommand{\E}{\mathbb E}

\newcommand{\R}{\mathbb R}
\newcommand{\1}{\mathbf 1}

\newcommand{\code}[1]{{\small\nolinkurl{#1}}}
\newtheorem{theorem}{Theorem}[section]
\newtheorem{corollary}[theorem]{Corollary}
\newtheorem{proposition}[theorem]{Proposition}
\newtheorem{lemma}[theorem]{Lemma}
\newtheorem{conjecture}[theorem]{Conjecture}
\theoremstyle{definition}

\newtheorem{remark}[theorem]{Remark}
\numberwithin{equation}{section}
\allowdisplaybreaks[2]
\begin{document}
\thispagestyle{plain}
\begin{center}
{\LARGE\bfseries\color{navy}Higher-Order Noise Stability on the Boolean Cube\par}
\vspace{9pt}
{\large Vu Khac Ky\par}
\vspace{2pt}
{\small FPT University, Hanoi, Vietnam\par}
\end{center}
\begin{abstract}
We prove Lei Yu's asymmetric higher-order noise stability conjecture
for balanced Boolean functions. The problem asks which unbiased
Boolean rule maximizes moments of its conditional probability of output~1
under binary symmetric noise. At integer orders, these moments equal
the probability that observers receiving conditionally independent
noisy copies of a common uniform input all produce output~1 under the
same rule. We show that a dictator, which reads a single coordinate,
is optimal for every real order $1<\alpha\le9$, in every dimension
and at every noise level. The order-one limit gives a one-sided
entropy inequality and implies the balanced Courtade--Kumar bound.
We then determine the sharp upper order $p_3\approx9.86135$.
Dictator optimality holds through this order, while three-bit majority
beats a dictator at a fixed noise level for every larger order.
We characterize equality and prove quantitative stability below and
at the critical order, with constants independent of dimension.
The proof combines analytic inequalities with certified interval
and exact integer computations.
\end{abstract}

\section{Introduction}
We ask which balanced Boolean rule best preserves agreement on
output~1 when several observers receive noisy copies of a common
input, with independent noise for each observer. Conditioning on that
input expresses the agreement
probability as a moment of a single random variable. This formulation
also lets us study noninteger orders.

Let $X$ be uniform on $\{-1,1\}^n$, $n\ge1$. Conditional on $X$, form
$Y$ by independently flipping each coordinate with probability
$p=(1-\rho)/2$, where $0\le\rho\le1$. Write
\[
 q=1-p=\frac{1+\rho}{2},\qquad
 Z=T_\rho f(X)=\E[f(Y)\mid X].
\]
An indicator $f:\{-1,1\}^n\to\{0,1\}$ is \emph{balanced} if
$\E f=1/2$. We call each $d(x)=(1+\sigma x_i)/2$,
$i\in\{1,\ldots,n\}$ and $\sigma\in\{-1,1\}$, a dictator.
Its two noisy values are $p$ and $q$, each with probability $1/2$.

Lei Yu conjectured that dictators maximize the asymmetric moment
$\E Z^\alpha$ for all orders in $[1,9]$, with a logarithmic
interpretation at one~\cite[Conjecture~1]{yuphi}; see also
\cite[Conjecture~1.3]{yu}. We prove this conjecture and determine the
largest order for which the comparison holds uniformly over all
finite cubes and correlations. Three-bit majority determines this
threshold. We also quantify the distance of near-maximizers to the
equality cases and study how the maximizers change beyond the
threshold. The proof combines analytic reductions with rigorous
finite arithmetic verification.

\begin{theorem}[Asymmetric higher-order stability]\label{thm:main}
For every balanced indicator, every real $1<\alpha\le9$ and every
$0\le\rho\le1$,
\begin{equation}\label{eq:main}
 \E Z^\alpha\le\frac{p^\alpha+q^\alpha}{2}.
\end{equation}
At order one the comparison is
\begin{equation}\label{eq:mainlog}
 \E[Z\log Z]\le\frac{p\log p+q\log q}{2},
 \qquad 0\log 0=0 .
\end{equation}
At either endpoint of the correlation interval every balanced indicator
attains equality. For $0<\rho<1$, equality holds precisely for dictators.
At order nine the deficit satisfies
\begin{equation}\label{eq:nine}
 \frac{p^9+q^9}{2}-\E Z^9
 \ \ge\ \frac{\rho^2(1-\rho)}{400}\min_d\Pr\{f(X)\ne d(X)\}.
\end{equation}
\end{theorem}

For integer orders, summing the two one-sided comparisons gives the
probability bound for agreement on either output. At order one the
logarithmic functional is the derivative of the moment with respect
to its order. All logarithms are natural.

\subsection{The critical order}
We now ask how far the comparison extends beyond order nine.
For $s>1$ let $\mathcal P(s)$ denote \eqref{eq:main} at $\alpha=s$
for every balanced indicator in every finite dimension and every
correlation. Define
\[
 p_*=\sup\{t\ge2:\mathcal P(s)\text{ holds for every }s\in[2,t]\}.
\]
Define $p_3$ by the same prescription with the test function restricted to
\[
 H(x)=\mathbf1_{\{x_1+x_2+x_3>0\}}.
\]
Continuity in the order, for each fixed function and correlation,
includes any finite endpoint in these definitions. We will see that
validity at any order above two implies validity at all intervening
orders. The next theorem shows that $p_3$ is the first order at which
this majority ties a dictator at an interior correlation.

\begin{theorem}[The sharp critical order, computer-assisted]
\label{thm:threshold}
For every balanced indicator in every finite dimension,
\eqref{eq:main} holds for every $1<\alpha\le p_3$, where
\begin{equation}\label{eq:bracket}
 p_*=p_3,\qquad
 9.86134994665340473902<p_3<9.86134994665340473903.
\end{equation}
There is a unique interior correlation $r_3$ at which three-bit
majority ties a dictator at order $p_3$, with
\[
 0.49870052098692983434<r_3<0.49870052098692983435.
\]
For $0<\rho<1$ and $1<\alpha<p_3$, equality holds precisely for
dictators. At $\alpha=p_3$ the only additional equality cases are
signed coordinate permutations of three-bit majority, and these
occur only at $\rho=r_3$. At this same correlation they strictly
outperform dictators for every real $\alpha>p_3$.
The critical order in every fixed dimension $n\ge3$ is also $p_3$;
in dimensions one and two it is infinite.
\end{theorem}

The comparison at order one is the logarithmic statement in
Theorem~\ref{thm:main}. At $\rho=0,1$ all balanced indicators tie.
Theorem~\ref{thm:threshold} also holds for balanced $[0,1]$-valued
functions; in that class, equality at $\rho=1$ characterizes
indicators. Already at $\rho=1/2$ and $\alpha=10$, the gap for $H$
is the exact rational number
$-298847279985/1125899906842624$.

\subsection{Quantitative stability}
To quantify proximity to the equality cases, let $\mathcal D$ be the
family of dictators and $\mathcal H$ the
family of signed coordinate permutations of three-bit majority in
the given cube. Write
$d_1(f,\mathcal F)=\inf_{h\in\mathcal F}\E|f-h|$, with distance
to the empty family equal to $+\infty$.

\begin{theorem}[Explicit stability below the critical order]
\label{thm:quantitative}
For every balanced $0\le f\le1$, every $2\le\alpha\le p_3$ and
every $0\le\rho\le1$,
\begin{equation}\label{eq:quantitative-endpoint}
 \frac{p^\alpha+q^\alpha}{2}-\E(T_\rho f)^\alpha
 \ge\frac{p_3-\alpha}{231}\rho^2(1-\rho^2)d_1(f,\mathcal D).
\end{equation}
The separate linear orders of vanishing in $p_3-\alpha$ and
$1-\rho$, and the quadratic order in $\rho$, cannot be improved
uniformly. The numerical constant is not asserted to be optimal.
\end{theorem}

At order nine, \eqref{eq:quantitative-endpoint} implies
\eqref{eq:nine}. At the critical order the lower bound vanishes.
We therefore give a second estimate that also measures distance to
three-bit majority and displacement from the contact.

\begin{theorem}[Stability at the contact]\label{thm:contact-stability}
For $2\le\alpha\le p_3$, put
\[
 \Delta_\alpha(\rho,f)=\min\{d_1(f,\mathcal D),\,
 d_1(f,\mathcal H)+(\rho-r_3)^2+p_3-\alpha\}.
\]
There are absolute constants $c,C>0$ such that, for every finite
cube, every balanced $0\le f\le1$ and every $0\le\rho\le1$,
\begin{equation}\label{eq:contact-stability}
 c\rho^2(1-\rho^2)\Delta_\alpha(\rho,f)
 \le \frac{p^\alpha+q^\alpha}{2}-\E(T_\rho f)^\alpha
 \le C\Delta_\alpha(\rho,f).
\end{equation}
\end{theorem}

The constants in this last theorem are not evaluated numerically.

\subsection{Related work}\label{sec:related-work}

\paragraph{Asymmetric moments and mutual information.}
Li--M\'edard~\cite{lm} and Yu~\cite{yuphi,yu} distinguish the
one-sided moment $\E Z^\alpha$ from its symmetrization
$\E[Z^\alpha+(1-Z)^\alpha]$. The asymmetric objective treats output~1
separately. For antipodal functions the two one-sided moments coincide;
balance alone does not imply this identity. Parseval proves dictator
optimality at order two. The identity
$z^3+(1-z)^3=1-3z(1-z)$ reduces symmetric cubic optimality to that
case, whereas the asymmetric cubic comparison is a further result.
Yu proved asymmetric orders $[2,3]$ and symmetric orders $[2,5]$
\cite{yuphi}. Li--M\'edard established fixed-dimensional endpoint
regimes and large-order majority optimality in odd dimension
\cite{lm}; Yu proved dimension-independent local dictator optimality
at each fixed interior correlation~\cite{yu}.

At order one, differentiation gives $\E Z\log Z$. For balanced $f$,
\[
 I(f(X);Y)=\log2+\E[Z\log Z+(1-Z)\log(1-Z)].
\]
Barnes--\"Ozg\"ur~\cite{barnes} proved that balanced one-sided
Shannon optimality is equivalent to asymmetric powers in $(1,2)$,
and balanced Courtade--Kumar to the corresponding symmetric powers.
The original Courtade--Kumar problem allows arbitrary output bias
\cite{ck}. Its high-noise analysis includes the bounds of
Ordentlich--Shayevitz--Weinstein~\cite{osw}, Samorodnitsky's
dimension-independent small-correlation theorem~\cite{samor}, and
Yu's explicit balanced range $\rho\le0.914$~\cite{yu}.
The two-Boolean-summary problem was settled in~\cite{ppm}.
That problem compresses both vectors to one bit, whereas the
Courtade--Kumar problem retains the entire noisy vector.
Fixed-mean lexicographic optimality also fails in general~\cite{kow}.
The differential-equation approach of Chen--Gohari--Nair
\cite{cgn2025} is developed in the full-range CK proof of
\cite{ck2026}. Other full-range proofs appear in~\cite{kyck,mb2026},
with quantitative stability studied in~\cite{kystab}.

\paragraph{Half-order stability, Hellinger affinity, and R\'enyi divergence.}
Let $B=f(X)$, $\mu=\E f$, $Q=\mathcal L(Y)$ and
$P_b=\mathcal L(Y\mid B=b)$. By reversibility, $Z$ has the same
law as the posterior probability $\Pr(B=1\mid Y)$. For $0<\mu<1$,
\[
 \operatorname{Aff}(P_1,Q)=\frac{\E\sqrt Z}{\sqrt\mu},\qquad
 \operatorname{Aff}(P_1,P_0)=
       \frac{\E\sqrt{Z(1-Z)}}{\sqrt{\mu(1-\mu)}}.
\]
Thus the one-sided square-root moment and the Hellinger product
describe different affinities. The arbitrary-prior Hellinger
conjecture~\cite{abcjn} asks
$h_H(\mu)-\E h_H(Z)\le1-\sqrt{1-\rho^2}$, where
$h_H(u)=2\sqrt{u(1-u)}$, and implies CK. A computer-assisted proof
for arbitrary priors is given in~\cite[Theorem~1.1]{oai}.
Related functional comparisons and sensitivity bounds were developed
in~\cite{cn2024}.
Yu's theorem at order $7/8$~\cite{yu78} uses the asymmetric
kernel estimates of~\cite{oai}. He proves the asymmetric half-order
inequality for balanced indicators and the extension through order
two in~\cite[Theorems~1 and~2]{yuhalf}.

Our half-order companion~\cite[Theorem~1.1 and Corollary~7.1]{kyhalf} proves
$\E\sqrt Z\ge(\sqrt p+\sqrt{1-p})/2$ at balance and transfers it
through order two. Applying it to both labels, then using
$(\sqrt u+\sqrt{1-u})^2=1+h_H(u)$ and Jensen, gives balanced
Hellinger. The arbitrary-prior half-Tsallis comparison concerns
$b_T(u)=2(\sqrt u+\sqrt{1-u}-1)$ instead:
$b_T(\mu)-\E b_T(Z)\le b_T(1/2)-b_T(p)$.
It was proved for $\rho\ge0.9$ in~\cite[Theorem~3.10]{jmw} and is treated on
the full interval in~\cite[Theorem~1.2]{kyhalf} and
\cite[Theorem~1]{le2026}. The implication to Hellinger compares
entropy reductions at the actual prior $\mu$. A separate symmetric
half-order proof and transfer appear in~\cite[Theorems~1 and~2]{cwy}.

Using the usual R\'enyi divergence~\cite{veh},
$D_\alpha(P_1\Vert Q)
=(\log\E Z^\alpha-\alpha\log\mu)/(\alpha-1)$.
Consequently, at balance the half-order companion and the present
theorem give
\[
 D_\alpha(P_b\Vert Q)\le\log2-H_\alpha(\operatorname{Bern}(p)),
 \qquad b=0,1,\quad\tfrac12\le\alpha\le p_3,
\]
with the continuous Shannon value at one. This is a comparison of
conditional laws with their mixture; arbitrary-prior entropy
reduction is a different optimization, discussed in
Section~\ref{sec:related-conjectures}.

\paragraph{Agreement, analytic tools, and stability.}
In noninteractive correlation distillation, $k$ conditionally
independent noisy copies of a common input yield probability
$\E Z^k$ of unanimous output~1. Adding the moment for output~0
gives the probability of agreement on either output. Mossel--O'Donnell
\cite{mo} proved the two- and three-observer cases and exhibited
the order-ten majority obstruction. Noisy-tree variants are studied
in~\cite{morss}. Javanmard--Mirrokni--Woodruff~\cite{jmw} prove the
symmetric range $[1/2,1)\cup(1,9]$ and record the upper crossing
bound $9.862$. Here the exact endpoint and its equality cases are
identified for both output values, with stability below and at the critical order.

Our analytic framework uses forward hypercontractivity
\cite{bonami,beckner,gross,ahlswede_gacs}, reverse hypercontractivity
\cite{borell_reverse,mos}, and Fourier structure~\cite{odonnell_book}.
FKN~\cite{fkn} and its Rademacher refinements~\cite{jow} relate
first-level concentration to dictators; the density-$1/8$
average-distance theorem~\cite{fh} supplies another localization
input. Noise sensitivity~\cite{bks}, Gaussian halfspace optimality
\cite{borell_gaussian}, Majority Is Stablest~\cite{moo}, and its
Gaussian robustness theory~\cite{mossel_neeman} concern a complementary
low-influence regime. Here dictators remain admissible and the
first competing majority has only three coordinates, so stability
must accommodate both discrete families at the critical order.

\subsection{Proof strategy}
The central quantity is the difference between the dictator moment
and the moment of the given function.
Write $r=\rho$, $a=(1-r)/2$, $b=(1+r)/2$ and $U=T_rf$;
from now on $q$ denotes a moment order. Set
\begin{equation}\label{eq:defgap}
 G_q(r,f)=\frac{a^q+b^q}{2}-\E U^q,\qquad P=p_3.
\end{equation}
To compare different orders, we construct a nonnegative scalar
remainder that vanishes to second order at the two dictator values
$a,b$. We obtain it by matching two curvature integrals.
This gives interpolation between powers, including equality cases.
We then express the interpolation coefficients as expectations under
positive measures. A concave density representation and a comparison
of Green kernels give the uniform coefficient bounds needed for
quantitative stability.

At the critical order, we successively restrict the possible Fourier
coefficients and local behavior of a function. Outside each restricted
class, we obtain a strict differential comparison. Within the remaining
classes, we verify the required inequalities by finite computations.
Together these estimates give a lower bound for
$G_P+|\partial_rG_P|/8$ away from the two reference families.
Combined with a minimum principle in $r$, this bound proves the
endpoint comparison and dimension-free separation. The quadratic Fourier
deficit then gives quantitative stability below the threshold.

For orders below two, we first establish the logarithmic endpoint.
At low correlation we transfer the bound for the complementary ninth
moment. We treat intermediate and high correlations by coupled moment
certificates and a scalar criterion for product noise, respectively.
Interpolation at the two dictator values then fills $(1,2)$.
To study perturbations of the power profile, global separation excludes
functions far from the reference families, while a gradient estimate
controls functions nearby. This gives the reduction to the two families of candidate maximizers
used in the stability analysis. Quadratic control of curvature
perturbations extends the classification to every interior correlation,
and the scalar contact determines the phase transition.
The proof of the higher-order comparison uses no half-order theorem
and has not been formalized in a proof assistant.

\subsection{Contributions}\label{sec:contributions}
The main results can be summarized as follows.
\begin{enumerate}
\item We prove Yu's asymmetric conjecture, including its logarithmic
endpoint, and identify the sharp critical order $p_3$. We classify
all equality cases and give certified enclosures for the critical
order and its unique interior contact correlation.
\item For balanced $[0,1]$-valued functions, we prove an explicit
stability bound with optimal orders of vanishing below the critical
order and a bound that also measures distance to three-bit majority
at the contact.
\item We classify maximizers for nearby $C^2$ profiles without a
convexity assumption. For $n\ge3$ this gives two switching
correlations when $p_3<\alpha<p_3+\eta$, for an absolute $\eta>0$
that is not evaluated numerically.
\item A separate certified calculation classifies maximizers through
order ten at every interior correlation for $3\le n\le8$.
\end{enumerate}

\subsection{Organization of the paper}\label{sec:organization}
Sections~\ref{sec:setup}--\ref{sec:three} collect the cube reductions,
Fourier estimates, two-contact interpolation, and the scalar analysis
of three-bit majority. Sections~\ref{sec:minima}--\ref{sec:endpoint}
prove the universal comparison at the critical order, progressing
from the differential framework through the analytic bounds and local
alternatives to a finite cover of the parameter domain. The neighborhood
estimates in this part are inputs to the endpoint proof. The subsequent
stability and phase-transition theorems use the completed comparison.

Section~\ref{sec:newquant} gives the explicit deficit bound below the
critical order and completes the remaining order comparisons.
Section~\ref{sec:contactstability} establishes stability at the contact,
the classification for nearby $C^2$ profiles, and the local transition
above the threshold. Section~\ref{sec:finite-eight} supplies the separate
classification through order ten in dimensions at most eight.
Section~\ref{sec:related-conjectures} states further questions.
Appendix~\ref{sec:capped-rademacher} proves the Rademacher
inequality used in the first-level estimate.
Appendix~\ref{sec:shannon} proves the one-sided Shannon inequality
needed for the lower-order range; Appendix~\ref{sec:check} describes
the computational certificates and their verification.
Readers interested primarily in the structural consequences can
proceed to Sections~\ref{sec:newquant}--\ref{sec:finite-eight}
after the endpoint and separation statements in Section~\ref{sec:endpoint}.

\section{Reductions on the cube}
\label{sec:setup}

We begin with Fourier notation and a monotone rearrangement
argument. For a balanced indicator, set $g=2f-1$. In the Walsh basis $\chi_S(x)=\prod_{i\in S} x_i$,
the coefficients are $\widehat h(S)=\E h\chi_S$. Write
$\Pi_k h=h_k$ for the degree-$k$ projection and
$W_k(h)=\|h_k\|_2^2$ for its squared norm. We use
\[
 a_i=\widehat g(\{i\}),\quad L=\Pi_1g=\sum_i a_iX_i,\quad
 w=W_1(g),\quad \beta=\max_i |a_i|,\quad \delta=(1-\beta)/2 .
\]
The first-level coefficients determine the distance to the dictators.
For $d=(1+\sigma X_i)/2$, the distance $\E|f-d|$ equals
$(1-\sigma a_i)/2$, also for functions with values in $[0,1]$.
The symbol $a$ without a subscript denotes the error probability.
Symbols for auxiliary variables, in particular the noisy values of
sections, are local to the estimates in which they occur.

For the two sections $h_\pm$ in coordinate $i$, put
$\Delta_i h=h_+-h_-$ and $\partial_i h=\Delta_i h/2$.
The noise and number operators have respective multipliers $r^{|S|}$
and $|S|$ on $\chi_S$. In particular,
\[
 r\partial_r T_rh=\mathcal L T_r h,\qquad
 \E[v\mathcal L h]=\sum_i\E[\partial_i v\,\partial_i h].
\]
Both identities follow by expansion in the Walsh basis, since
$\partial_i\chi_S$ vanishes for $i\notin S$ and is
$\chi_{S\setminus\{i\}}$ otherwise. These identities give the normalization of the edge sums below.

\begin{lemma}[Sorting on the balanced slice]\label{lem:minima}
For each balanced indicator $f$ there is an increasing shifted
balanced indicator $f^\uparrow$ such that
\[
 \E\Phi(T_rf^\uparrow)\ge\E\Phi(T_rf)
\]
for every convex $\Phi:[0,1]\to\mathbb R$ and every $0\le r\le1$.
At a fixed $r$, the maximum over the bounded balanced slice is
attained at an indicator. If $\Phi$ is strictly convex and $r>0$,
every maximizer is an indicator; for $0<r<1$, every individual
sort preserving the moment is an identity, a coordinate reflection,
or a coordinate transposition.
\end{lemma}
\begin{proof}
The vertices of the balanced slice are indicators. Indeed, the prescribed
sum is an integer, so a nonvertex has at least two fractional entries;
perturbing them in opposite directions preserves that sum. Convexity
therefore gives the maximum assertion. For $r>0$, the Walsh multipliers of $T_r$ are
nonzero; injectivity and strict convexity exclude a nonvertex
maximizer.

Sort the sections in each coordinate, placing the larger on the
positive side. At a fixed output on the other coordinates put
$S=T_r(f_++f_-)$, $D=T_r(f_+-f_-)$, and
$B=T_r|f_+-f_-|$. The two noisy values change from
$(S\pm rD)/2$ to $(S\pm rB)/2$. Their sum is fixed and
$B\ge|D|$, so no convex moment decreases.
For $i<j$, also sort the $+-$ and $-+$ sections, placing the
larger at $+-$. The equal-sign outputs do not change; the mixed
outputs have fixed sum and their difference changes from
$rT_r(f_{+-}-f_{-+})$ to $rT_r|f_{+-}-f_{-+}|$, because
$b^2-a^2=r$. Every operation that changes the function strictly increases the
sum of the binary ranks of accepted words. The procedure therefore terminates
at an increasing shifted indicator, with
$a_1\ge a_2\ge\cdots\ge0$.

For $0<r<1$ the remaining-coordinate noise kernel has full support.
If the difference of the two affected sections takes both signs,
then $B>|D|$ and strict convexity gives a strict increase.
Otherwise the difference has one sign throughout, so the operation is
the stated global reflection, transposition, or identity.
\end{proof}

For a fixed $f$, differentiating with the number-operator identity gives
\begin{equation}\label{eq:stat}
 \partial_rG_q(r,f)
 =\frac q4(b^{q-1}-a^{q-1})
  -\frac qr\E[U^{q-1}\mathcal LU],
 \qquad U=T_rf,\quad 0<r<1.
\end{equation}
For an increasing indicator, $a_i=\E(f_+-f_-)$ is the influence of
coordinate $i$, that is, the probability that flipping this
coordinate changes the value of the function.

\subsection{Norm inequalities}\label{sec:hyper}
Hypercontractivity controls upper moments; its reverse form will give
a logarithmic bound.
For $1<p\le q$, forward hypercontractivity \cite{gross,beckner} gives
\[
 r^2\le\frac{p-1}{q-1}
 \quad\Longrightarrow\quad \|T_rh\|_q\le\|h\|_p.
\]
\begin{lemma}[Reverse hypercontractivity]\label{newc:reverse}
For nonnegative functions, write $\|u\|_p=(\E u^p)^{1/p}$.
For $0<p,q<1$ and $0\le\theta\le1$,
\begin{equation}\label{newc:reversebound}
 \theta^2\le(1-p)(1-q)
 \quad\Longrightarrow\quad
 \E[uT_\theta v]\ge\|u\|_p\|v\|_q.
\end{equation}
For $0<q\le p<1$, one also has
\begin{equation}\label{newc:reverse-smoothing}
 \theta^2\le\frac{1-p}{1-q}
 \quad\Longrightarrow\quad
 \|T_\theta u\|_q\ge\|u\|_p.
\end{equation}
\end{lemma}
These are the bilinear and norm forms of reverse hypercontractivity
\cite{mos}; homogeneity and continuity include zero means.

For an indicator $h$ of mean $\delta>0$, take input exponent
$1-r^2$ and let the output exponent in
\eqref{newc:reverse-smoothing} decrease to zero. Since
$T_rh>0$ on the finite cube for $r<1$, this gives
\begin{equation}\label{eq:zero}
 \E\log T_rh\ge\frac{\log\delta}{1-r^2}\qquad(0<r<1).
\end{equation}
All these bounds are independent of dimension.

\section{A sharp bound on first-level Fourier weight}
\label{sec:first75}

We need to control the first-level Fourier weight in terms of the
largest coordinate correlation. We first prove the following bound for a ternary function $h$:
\begin{equation}\label{eq:ternary}
 h\in\{-1,0,1\},\quad \mathbb E|h|\le p\le\tfrac12
 \quad\Longrightarrow\quad
 W_1(h)\le p-\min\{p/4,(1/2-p)^2\}.
\end{equation}
In particular, if $g$ is a sign function and
$\beta=\max_i|\widehat g(\{i\})|$, then
\begin{equation}\label{eq:first75}
 W_1(g)\le\tfrac34+\beta(\beta-\tfrac34)_+ .
\end{equation}
If $f$ is an indicator of mean $\mu\le1/8$, then
\begin{equation}\label{eq:indicator38}
                         W_1(f)\le3\mu/8 .
\end{equation}
No balance or monotonicity is needed. The last bound is attained on
a subcube of codimension three. Equality in \eqref{eq:first75} with
$\beta=3/4$ occurs for the function on four signs that equals $x_1$
unless $x_2=x_3=x_4$, in which case it equals $x_2$.

The bound at $\mu=1/8$ is the Fourier form of the average-distance
theorem of Fang and Huang~\cite{fh}. We give the details of the
two-frequency argument in the ternary setting, since the dependence
on $p$ in \eqref{eq:ternary} will also be needed above $1/4$.

\paragraph{Two frequencies.}
We compare the characteristic function at two frequencies.
Write $B=\sum_i b_i x_i$ for the degree-one projection of $h$,
$v=\mathbb E B^2$ and $\epsilon=\min\{\sqrt p/2,1/2-p\}$.
Suppose $v>p-\epsilon^2$. Then $\epsilon>0$,
$v>3p/4$ and $\mathbb E(B-h)^2\le p-v<\epsilon^2\le1/16$.
The function $s\mapsto\cos(\pi\sqrt s)$ on $[0,1]$, extended by $-1$
on $[1,\infty)$, is convex by differentiation.
Since $h$ is integer-valued, Jensen's inequality applied to $4(B-h)^2$
gives
\[
 P=\prod_i\cos(2\pi b_i)
 =\mathbb E\cos(2\pi(B-h))>\cos(2\pi\epsilon)\ge0 .
\]
Each cosine has modulus greater than $\cos(2\pi\epsilon)$, and
$|b_i|\le p\le1/2-\epsilon$. Thus $|b_i|<\epsilon\le1/4$.
All factors are positive, so
\[
 P\le e^{-2\pi^2v}<e^{-3\pi^2p/2}.
\]
Here we used $\cos t\le e^{-t^2/2}$ on $[-\pi/2,\pi/2]$.

If $0<p\le0.23$, then $\cos(\pi\sqrt p)\ge e^{-3\pi^2p/2}$.
Indeed $\log\cos(\pi\sqrt p)$ is concave on $[0,1/4)$ since
$\tan t/t$ increases on $(0,\pi/2)$. At $p=0.23$ one has
\[
 \cos(\pi\sqrt p)>\sin(\pi/50)>1/27>e^{-3\pi^2p/2},
\]
using $0.345\pi^2>27/8$ and $e^{9/8}>3$.
This contradicts $P>\cos(2\pi\epsilon)$.
Hence $p>0.23$, $v>0.1725$ and $P<1/27$.

We use the scalar inequality
\[
 (\arccos z)^2\ge \frac{\pi^2}4-\pi z+
                    \left(\pi-\frac{\pi^2}4\right)z^2
 \qquad(-1\le z\le1).
\]
Indeed $q(z)=(\arccos z)^2=4(\arcsin\sqrt{(1-z)/2})^2$ has a
power series with nonnegative coefficients in $1-z$, so $q''$
is decreasing on $(-1,1)$. The Taylor remainder divided by $z^2$
is $\int_0^1(1-t)q''(tz)\,dt$, minimized as $z\uparrow1$.
The endpoint values follow by continuity.
For $Z=\cos(2\pi(B-h))$ we have
$\mathbb E q(Z)\le4\pi^2\mathbb E(B-h)^2<\pi^2/4$.
Thus $\mathbb E Z^2<P/(1-\pi/4)<5P$ and
\[
 Q=-\prod_i\cos(4\pi b_i)=1-2\mathbb E Z^2>1-10P .
\]
At least three $|b_i|$ exceed $1/8$. Otherwise the remaining
coefficients have squared sum greater than $0.1725-2/16>1/24$,
forcing $Q\le e^{-\pi^2/3}$, contrary to the preceding lower bound.
Choose three such indices and denote
their $\cos(2\pi b_i)$ by $c_1,c_2,c_3$.
Then $c_1c_2c_3\ge P$, and by the arithmetic--geometric mean inequality
\[
 Q\le\prod_{j=1}^3(1-2c_j^2)
 \le e^{-6P^{2/3}}\le\frac1{1+18P}\le1-10P ,
\]
using $P<1/27$. This contradiction proves \eqref{eq:ternary}.

\paragraph{Consequences.}
For $\beta\le1/2$ apply the same convexity argument to $(L-g)^2$,
where $L=\sum_i a_ix_i$ is the degree-one projection of $g$.
It gives
\[
 \cos(\pi\sqrt{1-W_1(g)})\le\mathbb E\cos(\pi(L-g))
 =-\prod_i\cos(\pi a_i)\le0 ,
\]
so $W_1(g)\le3/4$.
For $\beta>1/2$ orient a largest coefficient as $a_1=\beta$.
The two sections of $g$ disagree with probability at least $\beta$,
so their average $h$ satisfies $\mathbb E|h|\le1-\beta$.
Use \eqref{eq:ternary} with $p=1-\beta$ and
$W_1(g)=\beta^2+W_1(h)$ to obtain \eqref{eq:first75}.
Finally, $h(x)=f(x)-f(-x)$ satisfies $\mathbb E|h|\le2\mu$
and $W_1(h)=4W_1(f)$. Taking $p=2\mu$ gives \eqref{eq:indicator38}.

\subsection{The quadratic deficit}
This first-level estimate gives the quadratic deficit needed for interpolation.
Throughout, $\delta$ denotes the distance to the nearest dictator
before any sorting, unless the argument explicitly concerns a sorted
function. By \eqref{eq:first75},
\[
 1-w\ge (1-\beta)/4=\delta/2 .
\]
Indeed this follows from $w\le3/4$ if $\beta\le3/4$, and otherwise
$1-w\ge(1-\beta)(\beta+1/4)$. Orthogonality and balance give
\begin{equation}\label{eq:parseval}
 4G_2=r^2-\E(T_rg)^2
 =\sum_{k\ge2}(r^2-r^{2k})W_k(g)
 \ge r^2(1-r^2)(1-w)
 \ge \tfrac12r^2(1-r^2)\delta.
\end{equation}
Thus $G_2$ is strictly positive at every interior correlation for
every nondictator.

\section{Interpolation at two contact points}\label{sec:transfer}

We transfer comparisons between orders by matching values and slopes
at the two values of the reference law. The argument applies more
generally to arbitrary contacts $0<a<b<1$ and a comparison law
assigning probabilities $\theta,1-\theta$ to $a,b$.
For $U\in[0,1]$ with the same mean, put
\[
 \mathcal D_F(U)=\theta F(a)+(1-\theta)F(b)-\E F(U).
\]
This functional annihilates affine functions. For a positive
curvature $p$ on $[a,b]$, write
\[
 B_p=\int_a^b p(x)\,dx,\qquad
 m_p=B_p^{-1}\int_a^b xp(x)\,dx.
\]
These are the mass and centroid of the curvature on the contact interval.

\begin{theorem}[Two-contact curvature comparison]
\label{ip:curvature-transfer}
Let $F_0,F_1,F\in C([0,1])\cap C^2((0,1))$ have positive
curvatures $p_0,p_1,p$, respectively, with
$m_{p_0}<m_p<m_{p_1}$. Define
\[
 \lambda=\frac{B_p(m_{p_1}-m_p)}
                  {B_{p_0}(m_{p_1}-m_{p_0})},\qquad
 \mu=\frac{B_p(m_p-m_{p_0})}
             {B_{p_1}(m_{p_1}-m_{p_0})}.
\]
Suppose that
$J=\lambda p_0+\mu p_1-p$ satisfies
$J(x)/w(x)=\psi(q(x))$ on $(0,1)$ for a positive function $w$,
a continuous strictly monotone map $q$, and a strictly convex
function $\psi$ on the range of $q$. Then $\lambda,\mu>0$ and
\begin{equation}\label{ip:exact-residual}
 \mathcal D_F(U)=
 \lambda\mathcal D_{F_0}(U)+\mu\mathcal D_{F_1}(U)+\E R(U),
\end{equation}
where $R$ is continuous, positive except at its double zeros
$a,b$, and depends only on the generators and contacts.
In particular,
\begin{equation}\label{ip:curvature-comparison}
 \mathcal D_F(U)\ge
 \lambda\mathcal D_{F_0}(U)+\mu\mathcal D_{F_1}(U),
\end{equation}
with equality exactly when $U\in\{a,b\}$ almost surely.
Moreover $R(x)\ge\kappa\operatorname{dist}(x,\{a,b\})^2$
on $[0,1]$ for some $\kappa>0$.
\end{theorem}
\begin{proof}
The formulas give positive coefficients and
$\int_a^b J=\int_a^b xJ=0$. These moment identities force at
least two sign changes in $(a,b)$: one sign contradicts the
zeroth moment, and a single sign change at $z$ would make
$(x-z)J(x)$ have one strict sign. Strict convexity permits at
most two zeros. Thus $J$ has exactly two zeros $z_1<z_2$ in
$(a,b)$, with signs $+,-,+$.

Subtract the tangent at $a$ from $\lambda F_0+\mu F_1-F$ and
call the result $R$. Then $R''=J$ and $R(a)=R'(a)=0$;
the two moment identities give $R(b)=R'(b)=0$.
On the outer intervals $R$ is strictly convex with a zero
tangent at the adjacent contact. On $(z_1,z_2)$ it is concave
with positive endpoint values. Hence it is positive away
from $a,b$, including at $0,1$ by continuity and monotonicity.
The affine term cancels on averaging, proving
\eqref{ip:exact-residual} and the equality statement.
Finally, $R(x)/\operatorname{dist}(x,\{a,b\})^2$ extends
continuously at the contacts with positive values
$J(a)/2,J(b)/2$, so its minimum is positive.
\end{proof}

The proof uses only that the matched curvature has exactly two
zeros in $(a,b)$ and strict signs $+,-,+$ on the three complementary
intervals of $(0,1)$. A direct proof of this property can therefore
replace the convexity hypothesis.

The next representation controls the coefficients as the curvature varies.
\begin{proposition}[Coefficient measures]\label{ip:coefficient-measures}
Suppose the three curvatures belong to $C^1([a,b])$ and
$(p_0/p_1)'<0$ on $(a,b)$. Set
\[
 K_i(x)=\int_a^x p_i(t)(m_{p_i}-t)\,dt,\qquad i=0,1.
\]
The probability measures
\[
 d\nu_1=\frac{-K_1(p_0/p_1)'\,dx}
                  {B_{p_0}(m_{p_1}-m_{p_0})},\qquad
 d\nu_0=\frac{K_0(p_1/p_0)'\,dx}
                  {B_{p_1}(m_{p_1}-m_{p_0})}
\]
are independent of $p$, and the matched coefficients satisfy
\begin{equation}\label{ip:coefficient-expectations}
 \lambda=\E_{\nu_1}\frac{(p/p_1)'}{(p_0/p_1)'},\qquad
 \mu=\E_{\nu_0}\frac{(p/p_0)'}{(p_1/p_0)'}.
\end{equation}
\end{proposition}
\begin{proof}
Each $K_i$ is positive on $(a,b)$ and zero at its endpoints.
Integration by parts gives
\[
 \int_a^b p_i(x)(m_{p_i}-x)v(x)\,dx
       =-\int_a^b K_i(x)v'(x)\,dx.
\]
Taking $i=1$ and $v=p_0/p_1,p/p_1$ proves normalization and
the formula for $\lambda$. Taking $i=0$ and
$v=p_1/p_0,p/p_0$, with reversed signs, proves the other claims.
\end{proof}

\paragraph{Power generators.}
To treat powers and entropy in one continuous family, for $t>0$ define
\[
 \Phi_t(x)=
 \begin{cases}
 (x^t-x)/(t(t-1)),&t\ne1,\\
 x\log x,&t=1.
 \end{cases}
\]
Use continuous values at zero; then $\Phi_t''(x)=x^{t-2}$.
For the balanced comparison $a=(1-r)/2$, $b=(1+r)/2$,
$0<r<1$, put
\[
 \mathcal G_t=\frac{\Phi_t(a)+\Phi_t(b)}2-\E\Phi_t(U).
\]
Thus $\mathcal G_t=G_t/[t(t-1)]$ for $t>1$.

\begin{lemma}[Two contacts]\label{lem:contact}
For $0<h<t<A$ there are $\lambda,\mu>0$, depending only on
$h,t,A,r$, such that
\begin{equation}\label{eq:contact-transfer}
 \mathcal G_t\ge\lambda\mathcal G_h+\mu\mathcal G_A.
\end{equation}
For $2<t<A$, this gives
\begin{equation}\label{eq:raw}
 G_t\ge c_{t,A}(r)G_2+d_{t,A}(r)G_A,\qquad c_{t,A},d_{t,A}>0.
\end{equation}
Equality in either transfer holds exactly for
$U\in\{a,b\}$ almost surely.
\end{lemma}
\begin{proof}
The centroid of $x^v$ on $[a,b]$ increases strictly in $v$:
its derivative is the covariance of $x$ and $\log x$ under
the density proportional to $x^v$. For
$\eta=(t-h)/(A-h)\in(0,1)$,
\[
 x^{2-h}J(x)=\lambda+\mu y-y^\eta,\qquad y=x^{A-h},
\]
is strictly convex in $y$. Apply
Theorem~\ref{ip:curvature-transfer}; for \eqref{eq:raw},
take $h=2$ and multiply by $t(t-1)$.
\end{proof}

For power curvatures, the coefficient representation in
Proposition~\ref{ip:coefficient-measures} becomes
\[
 \lambda=\frac{A-t}{A-h}\E_{\nu_1}x^{t-h},\qquad
 \mu=\frac{t-h}{A-h}\E_{\nu_0}x^{t-A},
\]
where the respective densities are proportional to
$K_A(x)x^{h-A-1}$ and $K_h(x)x^{A-h-1}$.
Here $K_j(x)=\int_a^x y^{j-2}(m_{x^{j-2}}-y)\,dy$.
Thus $\lambda/(A-t)$ and $\mu/(t-h)$ are strictly log-convex
in $t$, by the variance formula for a Mellin transform.
The normalized generators, coefficients and residuals extend
continuously through order one.

Strict interpolation also controls changes of sign with the order.
\begin{corollary}[The comparison orders form an interval]
\label{ip:order-interval}
For any fixed contacts, comparison weights, and law of $U$
with the same mean as, but different from, the comparison law,
$t\mapsto\mathcal D_{\Phi_t}(U)$ has at most two distinct zeros.
Its nonnegative orders form an interval in $(0,\infty)$,
and the deficit is strictly positive between any two distinct
orders in that interval. The orders for which the comparison
holds uniformly over any specified family of laws also form
an interval.
\end{corollary}
\begin{proof}
The power argument applies to arbitrary comparison weights.
Nonnegative endpoint deficits give a strictly positive
intermediate deficit by \eqref{ip:exact-residual}.
This proves the interval assertion and rules out three zeros.
Intersect the resulting intervals over the specified family;
the comparison law itself contributes all positive orders.
\end{proof}

\section{The three-bit contact}\label{sec:three}
We locate the candidate endpoint by comparing three-bit majority with
a dictator. The Fourier expansion of majority gives a scalar function
of order and correlation.
Put $H=\1_{\{X_1+X_2+X_3>0\}}$ and $g(s,r)=G_s(r,H)$.
The identity $2H-1=(X_1+X_2+X_3-X_1X_2X_3)/2$ gives
\begin{equation}\label{eq:majority}
\begin{gathered}
 8g(s,r)=4(a^s+b^s)-u^s-(1-u)^s-3v^s-3(1-v)^s,
 \\
 u=\frac{2+3r-r^3}{4},\qquad v=\frac{2+r+r^3}{4}.
\end{gathered}
\end{equation}

\begin{lemma}[Majority contact, computer-assisted]\label{lem:majority}
There is a unique pair $(P,r_3)$ in the brackets of
Theorem~\ref{thm:threshold} such that $g(P,r_3)=g_r(P,r_3)=0$.
Moreover $P=p_3$, $g(P,r)\ge0$ for every $r$, with equality in
the interior only at $r_3$, and
\begin{equation}\label{newe:derivatives}
 -.0019461<g_s(P,r_3)<-.0019459,
 \qquad .13459<g_{rr}(P,r_3)<.13460.
\end{equation}
\end{lemma}
\begin{proof}
Write $F(s,a)=8g(s,1-2a)$, let $q_-,q_+$ be the order bounds in
\eqref{eq:bracket}, and put $I=[.250,.251]$,
$a_0=.25064973950653508283$, $\epsilon=10^{-18}$.
The interval checks in
\code{inherited/note01/Qstar_01/transition.py} establish
\[
\begin{gathered}
 F(q_-,a)>0\quad(0<a<1/2),\qquad F(q_+,a_0)<0,\\
 F(q_+,a)>0\quad(0<a\le.250\text{ or }.251\le a<1/2),\\
 F_{aa}(s,a)>0\quad(q_-\le s\le q_+,\ a\in I),\qquad
 F_a(s,a_0-\epsilon)<0<F_a(s,a_0+\epsilon).
\end{gathered}
\]
Here and below paths are relative to the extracted \code{QSTAR_06}
supplement, and terminating domain decimals are exact rationals.
Powers and their first two derivatives are
enclosed by truncating the exponent after 132 binary digits and
rounding successive square roots outwards at 170 bits. On a cell of
radius $h$, with $L\le F$, $B\ge|F_a|$ at its center and
$K\le F_{aa}$ throughout, the tests are
$L-Bh+\min(0,K)h^2/2>0$ or $K>0, 2KL>B^2$.
Cells meeting $a=0$ use $F_a>0$; those meeting $a=1/2$ use
$F_{aa}>0$ and $F=F_a=0$ at that endpoint. Undecided cells are bisected.

Continuity of $\min_{a\in I}F(s,a)$ gives an intermediate zero;
strict convexity gives its unique correlation. Outside $I$,
\eqref{eq:raw} transfers positivity from $q_+$. At the contact,
$G_2(r_3,H)>0$, so the same interpolation proves strict negativity
at every larger order and positivity at every smaller order above two.
Thus this is the global first crossing for $H$.

To obtain the finer enclosure, \code{q06/contact.py} uses a rectangle of radii
$10^{-66},10^{-62}$ in $(s,r)$ around its stated rational centers.
It verifies opposite signs of $g$ on the two order faces and of
$g_r$ on the two correlation faces, as well as \eqref{newe:derivatives}
throughout the rectangle. Strict convexity gives one stationary
correlation at each order; its gap decreases strictly with the order.
This isolates the same contact and proves the stated bounds.
\end{proof}

\section{Differential certificates and a minimum principle}\label{sec:minima}
Fix $P=p_3$. We prove the endpoint comparison by combining cube
identities with inequalities verified on closed parameter domains.
These combinations control the gap together with its noise derivative.
At an interior minimum the derivative vanishes; positive boundary
gaps then complete the argument.

The cube constraints in the dual certificates are independent of the
order. The target order enters through the columns containing $u^P$
and $u^{P-1}$, and the local comparison inputs are independently
verified at $P$.

Each certificate consists of rational coefficients and closed
parameter domains. Its validity follows from the analytic reduction
and the corresponding check by outward-rounded interval arithmetic or
exact integer arithmetic. The verification uses only the specified
coefficients and domains. Every order-dependent power is enclosed
using the interval for $P$.

\begin{lemma}[Dual certificate]\label{ana:duality}
Fix a class of cube inputs and a closed parameter domain. Suppose that
the available identities have expectation zero and the available
one-sided tests have nonpositive expectation throughout that domain.
An admissible combination controlled by a joint bound counts as one test.
Start with a linear combination $A G_P+B\partial_rG_P$, where $A>0$,
add arbitrary multiples of the identities and nonnegative multiples
of the one-sided tests, and deduct all approximation allowances.
If the resulting pointwise expression is at least $\gamma>0$, then
\begin{equation}\label{ana:dual-bound}
 A G_P+B\partial_rG_P\ge\gamma.
\end{equation}
An upper bound on the expected approximation error suffices; no
pointwise bound on a noise derivative is required.
\end{lemma}
\begin{proof}
Take expectations. The added tests and the deducted allowances can
only decrease the expected expression.
\end{proof}

\begin{lemma}[Finite certificates and a minimum principle]
\label{ana:decision-separation}
Let $K=[r_-,r_+]\Subset(0,1)$ and let $d(f)$ be independent of $r$.
Fix $\eta>0$. Suppose that every input with $d(f)\ge\eta$ and every
$r\in K$ can be assigned, using exact structural implications, to
one of finitely many comparisons
\[
 A_j(\theta)G_P+B_j(\theta)\partial_rG_P\ge\gamma_j(\eta)>0.
\]
Here $\theta$ belongs to the comparison's closed parameter domain,
$A_j>0$, $\sup A_j<\infty$, and
$|B_j|/A_j\le B_*$. The assignment may stop whenever a proposed
local restriction fails, provided that failure is covered by its
own comparison. Then, with
\[
 \varepsilon(\eta)=\min_j
 \frac{\gamma_j(\eta)}{\sup A_j}>0,
\]
one has
\begin{equation}\label{ana:finite-barrier}
 G_P(r,f)+B_*|\partial_rG_P(r,f)|\ge\varepsilon(\eta).
\end{equation}
If in addition $G_P\ge e(\eta)>0$ at both endpoints of $K$, then
\begin{equation}\label{ana:minimum-bound}
 G_P(r,f)\ge\min\{e(\eta),\varepsilon(\eta)\}
 \qquad(r\in K).
\end{equation}
\end{lemma}
\begin{proof}
Divide the comparison assigned to $(r,f)$ by its positive gap
coefficient and enlarge its derivative term to $B_*|\partial_rG_P|$.
This proves \eqref{ana:finite-barrier}. For the second assertion
minimize the continuously differentiable function $G_P(\cdot,f)$
on $K$. At an endpoint use $e(\eta)$; at an interior minimizer the
derivative vanishes and \eqref{ana:finite-barrier} gives
$\varepsilon(\eta)$.
\end{proof}

The localization argument uses smallness of the differential
quantity in \eqref{ana:finite-barrier}. If it is below every
comparison's normalized margin, no local restriction can fail.
All the resulting structural restrictions must therefore hold.
At the single minimum used in \eqref{ana:minimum-bound}, the
differential quantity equals $G_P$ itself.

\section{Conditional entropy and the noise derivative}\label{mid:edge}

In this section $f$ is a balanced increasing indicator, $0<r<1$,
$U=T_rf$ and $Y=r\partial_r U$. At a fixed output, condition the
noise law on $f=0$. We bound the changes in its coordinate marginals
to control the incident edges and hence the noise derivative.

\subsection{Two estimates for one event}

Let $P$ be a product of nondegenerate Bernoulli laws,
$R=P(\,\cdot\mid B)$ and $\Lambda=-\log P(B)\in(0,\infty)$.
For each $K\in\{E,C\}$ choose a product probability $Q_K$ with
$R\ll Q_K$. On its support put
\[
 c_{Ki}=\E_R\log\frac{dQ_{Ki}}{dP_i},\qquad
 W_K=\log\frac{dQ_K}{dP}-\sum_i c_{Ki}.
\]
Both centerings are with respect to the conditional law $R$.
Since $\E_R W_K=0$, changing measure gives
\[
 e^{-\Lambda+\sum_i c_{Ki}}
 =\E_{Q_K}\big[\mathbf 1_B(1+W_K)e^{-W_K}\big]
 \le \E_{Q_K} H(W_K),\qquad H(z)=(1+z)_+e^{-z}.
\]
Fix $J\ge1$ and $\omega_j=j\pi/8$. Choose finite $Z_{Kij}\ge0$
such that
\[
 \left|\E_{Q_{Ki}}\exp\left(\mathrm{i}\omega_j
                    \log\frac{dQ_{Ki}}{dP_i}\right)\right|
 \le e^{-Z_{Kij}},\qquad \mathrm{i}=\sqrt{-1}.
\]
For a Bernoulli parameter $v$ under the reference and a change $\ell$
in log odds, the squared modulus is
$1-4v(1-v)\sin^2(\omega_j\ell/2)$. A deterministic marginal has
modulus one. The modulus for $W_K$ is at most
$\exp(-\sum_i Z_{Kij})$ by independence.

Define $Z_{Ki}=(Z_{Kij})_{j=1}^J$ and
\[
 F_K(z)=-\log\left(1-\sum_{j=1}^J w_{Kj}(1-e^{-z_j})\right),
 \qquad
 \begin{array}{c|cc}
 K&w_{Kj}&\gamma_K\\ \hline
 E&1/[2(1+\omega_j^2)^2]&0\\
 C&\tanh(8)/[4(1+\omega_j^2)]&1-\log(2\tanh8).
 \end{array}
\]
Each $F_K$ is increasing in each variable and concave by
H\"older's inequality, with unused mass $1-\sum_jw_{Kj}>0$
assigned to zero. We claim that
\begin{equation}\label{mid:budget}
 \Lambda\ge\sum_i c_{Ki}+F_K\left(\sum_i Z_{Ki}\right)-\gamma_K .
\end{equation}
For $E$, the even function $h(z)=(1+|z|)e^{-|z|}$ dominates $H$
by $\operatorname{artanh}(u)\ge u$ for $0\le u<1$.
Its periodization with period $16$ has nonconstant cosine coefficients
$w_{Ej}$ by integration. For $|z|\le8$ and $k\ge1$,
$h(16k+z)+h(16k-z)\ge2h(16k)$ by convexity. Subtracting the
periodized values at $z$ from those at zero gives
$\sum_{j\ge1}w_{Ej}(1-\cos(\omega_j z))\le1-h(z)$.
The inequality persists under truncation and holds for all $z$ by
reduction to the nearest period. Taking expectations proves the claim.
For $C$, periodize $H$ itself. Its Fourier transform at frequency $u$
is $e^{1+\mathrm{i}u}/(1+\mathrm{i}u)^2$. This periodization majorizes
$H$. Taking absolute values of its Fourier coefficients and using
\[
 \frac18+\sum_{j\ge1}\frac1{4(1+\omega_j^2)}=\coth8
\]
gives \eqref{mid:budget}, bounding characteristic functions by one
beyond $J$. The identity follows by periodizing $e^{-|z|}$ at zero.

\begin{lemma}[Reduction to pairs]\label{mid:pairs}
Take the prior as both references on unchanged marginals and omit
these coordinates. On the remaining coordinates suppose that each
$c_{Ki}$ is positive. Positive lower bounds for $c_{Ki}$ may be used.
For proposed costs $d_i>0$ and a probability vector $\mu$ put
\[
 H_K(\mu)=F_K\left(\Lambda\sum_i\mu_i Z_{Ki}/d_i\right)
       -\gamma_K+\Lambda\sum_i\mu_i(c_{Ki}/d_i-1).
\]
If $\max\{H_E(\mu),H_C(\mu)\}\ge0$ whenever $\mu$ is supported on
at most two coordinates, then $\sum_i d_i\le\Lambda$.
\end{lemma}

\begin{proof}
The two functions are concave. If both are negative somewhere, take
their affine upper tangents there. Their joint image of the simplex is the convex
hull of the vertex images in the plane and meets the open negative
quadrant. If it has dimension two, move from such an intersection
point in direction $(-1,-1)$ until meeting an edge. In dimension at
most one no movement is needed. A convex combination of at most two
vertices makes both tangents, and hence both functions, negative,
contradicting the hypothesis.

If $s=\sum_i d_i>\Lambda$, take $\mu_i=d_i/s$ and choose $K$ with
$H_K(\mu)\ge0$. By \eqref{mid:budget} and monotonicity,
\[
 \Lambda\ge\sum_i c_{Ki}+F_K\left(\frac{\Lambda}{s}\sum_i Z_{Ki}\right)
          -\gamma_K
 \ge\Lambda+\left(1-\frac{\Lambda}{s}\right)\sum_i c_{Ki}>\Lambda .
\]
The strict inequality uses the positivity of the reference costs.
\end{proof}

\subsection{An inequality on each edge}

We turn these marginal costs into a bound for the noise derivative.
Let $A,B$ now denote nonnegative continuous piecewise linear functions
on $[0,1]$ and put $\phi(x)=3\int_x^1 A(v)\,dv$.
For an edge write $u=U_+\ge U_-=v$, $\Delta=u-v$,
$x^3=1-u$, $z^3=1-v$, and $\eta=z/x$. With all other coordinates
noised, let $s_\pm$ be the probabilities of $f=0$ with the input
sign fixed at $\pm1$. If $\Delta>0$, define
$\theta=\log(s_-/s_+)$ and $s=1-e^{-\theta}$, allowing
$\theta=\infty$. At the two endpoints the prior plus probabilities
$\pi_0$ are $b$ and $a$, respectively. Direct substitution gives
\[
 \eta^3=1+\frac{rs}{1-bs},\qquad
 N=\frac{\pi_0(1-\pi_0)s^2}{2(1-\pi_0s)^2}
   =\frac{ab\Delta^2}{2r^2(1-U)^2}.
\]
The conditional plus probability is $v(1)$, where
$v(\lambda)=\pi_0 e^{-\lambda\theta}/(1-\pi_0+\pi_0 e^{-\lambda\theta})$.
Choosing $v(\lambda)$ as a reference gives
\[
 c=-\log(1-\pi_0+\pi_0e^{-\lambda\theta})-\lambda\theta v(1),
 \qquad \ell=-\lambda\theta .
\]
Use the deterministic limit at infinity. Assign costs $d_i=Ng_i$
by Lemma~\ref{mid:pairs} at each output separately, with the event
$f=0$ and $\Lambda=-\log(1-U)$. Set $d_i=0$ for an unchanged marginal.

\begin{lemma}[Edge inequality]\label{mid:edgelemma}
Suppose the respective normalized costs $g_+,g_-$ satisfy
\begin{equation}\label{mid:polygon}
 \frac{1+\eta+\eta^2}{3}
     \left[g_+B(x)+\eta^{-2}g_-B(z)\right]
 \ge\frac{2}{z-x}\int_x^z A(v)\,dv
\end{equation}
on every edge with $\Delta>0$. For every nonnegative coordinatewise
decreasing weight $\Omega$, writing $x=(1-U)^{1/3}$ at a vertex,
\begin{equation}\label{mid:spline}
 \E\left[\Omega\left(Y\phi(x)-
       \frac{2r^2}{1-r^2}x^4\Lambda B(x)\right)\right]\le0 .
\end{equation}
\end{lemma}

\begin{proof}
The identity $Y=\sum_i(I-\E_i)U$, where $\E_i$ averages in sign $i$,
follows on Walsh characters. The edge contribution to the first term
is $\Delta[\Omega_+\phi(x)-\Omega_-\phi(z)]/4$, at most
$\Delta\Omega_+[\phi(x)-\phi(z)]/4$. The contribution available
from the costs in the second term is
\[
 \frac{\Delta^2}{8}
 \left(\frac{\Omega_+g_+B(x)}{x^2}+\frac{\Omega_-g_-B(z)}{z^2}\right).
\]
Use $\Omega_-\ge\Omega_+$ and $\Delta=z^3-x^3$ to obtain the
desired inequality from \eqref{mid:polygon}. Sum in $i$ and use
$\sum_i d_i\le\Lambda$ at each vertex.
\end{proof}

\subsection{Verification of the edge inequalities}

The following finite tests establish the hypotheses of
Lemma~\ref{mid:pairs} and yield \eqref{mid:spline} on their full parameter domains. For the even kernel alone, concavity reduces
the test to individual marginals. Write $C=c/N$, $Z=Z_{Ei}/N$.
The iteration
\[
 g_0=C,\qquad
 g_{k+1}=C+\frac{g_k}{\Lambda}F_E(\Lambda Z/g_k)
\]
gives admissible costs at every step. Indeed the right side is
increasing in $g_k$ by concavity and $F_E(0)=0$, so
$g_{k+1}\ge g_k$, which is the single-marginal test for $g_k$.

The two kernels may use different exponential tilts. On each interval in $\Lambda$,
interpolate $\Lambda/g_i$ affinely.
At each corner of a rectangle in $(\pi_0,\theta)$ use common
lower enclosures of the normalized reference data valid under
bilinear interpolation. For example an upper bound $D$ for a pure
second derivative on a side of length $h$ permits subtracting
$Dh^2/8$ at both ends before interpolation. The enclosure at
infinite odds uses constant lower bounds. If the corner weights are
$\alpha_i$, use $g=\sum_i\alpha_i g_i$. After division by $g$
the weights for the two normalized data sets are the same,
$\alpha_i g_i/g$. Thus it suffices to check the simplex on the
corners. Assign each corner a kernel that works at both ends of
the $\Lambda$ interval. For two corners with distinct assignments
the verifier requires a common mixture $m/256$, $1\le m\le255$,
at which both kernels work at both ends. Concavity first in $\Lambda$
and then in the mixing parameter covers both segments.
This order of the tests ensures that the two estimates refer to the
same conditional law.

The knots of $A,B$ are $j/20$ and both profiles vanish on
$[0,1/20]$ and $[16/20,1]$. On a rectangle of two knot intervals,
an enclosure $\eta_0\le\eta\le\eta_1$ restricts $(x,z)$ to a polygon
by $\eta_0x\le z\le\eta_1x$. Bound the two coefficients of $B$ in
\eqref{mid:polygon} from below. On a common interval the right side
is $A(x)+A(z)$. On distinct intervals multiplication by $z-x$
leaves a quadratic inequality. The verifier tests the symmetric
polarization of this quadratic at every pair of vertices of an
enclosing polygon. This suffices since a convex combination with
weights $\alpha_i$ gives products $\alpha_i\alpha_j$ after
polarization. The checks use the piecewise linear functions in \code{q05/edge}, \code{edge2}, \code{edge3} and
\code{q05/sections/pair}, \code{short}; each profile is verified over its entire parameter domain.

We also use shifted tests with $p_0=1-U$ and
$z=(1-(p_0/d)^{1/3})_+$ in the expression
\[
 \E\left[\Omega\left(3Yz^2-\frac{4r^2}{1-r^2}
 z(1-z)p_0(b_0\Lambda-c_0 U)\right)\right]\le0 .
\]
The edge proof is given in \texttt{additional/upper3/shift94} and
\texttt{inherited/Qstar\_03/edge}. On an edge with $z_-=0<z_+$, we use the following bound. Put $L_0=\log(1/d)$ and
$B_0(L)=b_0-c_0(1-e^{-L})/L$. The test at $p_{0,-}=d$ suffices
because $B_0(L)/(e^{(L-L_0)/3}-1)$ decreases on $L>L_0$.
Indeed $B_0(L_0)\ge3B_0'(L_0)$ for the listed parameters and
$B_0'(L)=c_0\int_0^1 t e^{-Lt}\,dt$ decreases. The normalized cost
also decreases weakly with $L$ by the iteration. The program
\texttt{joint\_work/entropy\_guard.py} ensures that each shift is used only within its verified correlation
interval. In particular $d=.0025$ is used only on $[.550,.555]$.
The verification checks every profile used and both endpoints of
each correlation interval; see \code{q06/section/edge_audit.md}.

\section{Differential comparisons at low and high correlations and for two sections}
\label{sl:section}

We now combine global spectral bounds with constraints on two sections
of a balanced increasing indicator.
Put $q=P$, $g=2f-1$, $U=T_rf$, $D_q=(a^q+b^q)/2$, and
\[
 C_q=(\mathcal LT_rg)U^{q-1}-r(b^{q-1}-a^{q-1})/2,
 \qquad \E C_q=-2rG_q'/q.
\]
The coefficient of $C_q$ is free, so the comparisons retain the noise
derivative. Write $L=\sum_i t_iX_i$,
$\beta=\max t_i$ and $w=\sum_i t_i^2$.
Each certificate row specifies its closed parameter box, side conditions
and coefficients.

\begin{proposition}[Outer and two-section tests, computer-assisted]\label{sl:prop}
The lower-correlation tests in \code{inherited/note02/front}, the
upper tests in \code{inherited/Qstar_03/upper3/proof/q3.json}, the
96 two-section tests in \code{inherited/Qstar_03/section3/v1}, and
the additional upper and two-section rows of \code{q06/section/boxes.json}
prove $G_P+b(r,\beta,w)G_P'\ge\gamma>0$ on the row's
closed box and under its stated side conditions, with
$|b|<1/8$ and a row-dependent uniform $\gamma$.
For v1 rows with section endpoint $E\le.175$, the refined ternary
bound applies without the assumption $w\le.72$. Rows with
$D\ge.175$ require this upper bound. The fifty contact rows
are included in Proposition~\ref{mid:cert} below.
\end{proposition}

\begin{proof}[Construction and verification]
Apply Lemma~\ref{ana:duality} to a positive multiple of
$D_q-U^q$, or its average over a distinguished sign, retaining the
coefficient of $C_q$. The resulting expression has a strictly positive
uniform lower bound after expected approximation errors are deducted.
We give the normalization for each class of certificates below. Uniform polynomial approximations of
the real powers use the following coefficient and tail bounds.

For $s=q-1$, the shifted Chebyshev coefficients of $x^s$ have
constant term $c_0/2$ and satisfy
\[
 c_0=\frac{2\Gamma(2s+1)}{4^s\Gamma(s+1)^2},\qquad
 c_{j+1}=\frac{s-j}{s+j+1}c_j,\qquad
 \sum_{j\ge n}|c_j|=\frac{s+n}{2s}|c_n|\quad(n>s).
\]
The beta integral gives $c_0$; integration of
$(\cos^{2s+1}(\theta/2)\sin((j+1/2)\theta))'$ gives the
recursion, and telescoping gives the tail. The interval computations
enclose the entire order bracket, including coefficient rounding.
Multiplying the same approximation by $x$ encloses $x^q$.

\subsection{Lower correlations}

The following linear combinations cancel the lowest Fourier levels.
Put $N=2U-1$, $Y=\mathcal L N$ and
\[
 A=g-L,\qquad B=\frac{N-rL}{r^2},\qquad
 C=\frac{Y-2N+rL}{r^3},\qquad Z=A-B.
\]
At level $2+j$, $(A,B,C)$ has multipliers $(1,r^j,jr^{j-1})$
relative to $g$, with third entry zero at $j=0$. All vanish below level
two. Hence $A,B,C$ are centered and orthogonal to $L$,
$ZL^2,CL^2$ have mean zero, and so does
$(C-Z/(1-r))L^3$, since the factor in parentheses vanishes through
level three. Further available terms are $g$, the odd powers of $L$ through
seven, and the derivative term $C_q$. For any quadratic form $\mathcal Q$ one may use $\mathcal Q(A,B,C)$
minus $\max(0,\sup_{j\ge0}\mathcal Q(1,r^j,jr^{j-1}))$ by Parseval.

On a weight interval $[l,h]$ put $t=L^2$, and let $T_j,C_j^*$ be,
respectively, the tangent at the midpoint and the chord on $[l,h]$
of $x^j$, evaluated at $t$. Thus $\E T_j\le w^j\le\E C_j^*$.
Set $M=\beta_{\max}$ and $W=(3T_2-t^2)/2$. The following
expressions have nonpositive expectation:
\begin{align*}
 &t-h,\quad l-t,\quad W-M^2t,\quad t^2-3C_2^*,\quad
 t^3-7ht^2+6T_3,\\
 &t^3-15C_3^*+(30l-16M^2)_+W,\quad
 (t^2+T_2)/2-gL^3,\quad t^5-63h^2t^3 .
\end{align*}
To see their signs, write $m_j=\E L^j$, $s_j=\sum_i t_i^j$.
Then $m_4=3w^2-2s_4$, $m_6=15w^3-30ws_4+16s_6$ and
$s_6\le\min(w,M^2)s_4$. In particular $\E W\le s_4\le M^2 w$.
Writing $\partial_i$ for the half-difference, expansion gives
\[
 \E gL^3-\tfrac12(m_4+w^2)
 =\sum_i t_i\E[(\partial_i g)(L-t_i\xi_i)^2]\ge0.
\]
Finally $m_{2j}\le(2j-1)w m_{2j-2}$ for $j\ge2$ by expanding
$\E L L^{2j-1}$ along each coordinate and bounding the secant slope of
$x^{2j-1}$ by the average of the endpoint derivatives. This proves
the tenth moment bound used above.

On the low-correlation intervals, \code{inherited/note02/front/verify.py}
interpolates the rational multipliers in $r$, bounds the finitely many
spectral levels by Bernstein coefficients and the remaining decaying
multipliers at the tail threshold. The degree-eleven approximation error is
less than $3\cdot10^{-10}$ on the order bracket, and its allowance
uses $\|Y\|_2\le1$. For $g=\pm1$ the resulting polynomial is
quadratic in $C$ with positive leading coefficient. Minimize in $C$,
clear positive denominators, and substitute $L=\pm4v/(1-v)$.
Bernstein subdivision on the resulting unit cube in $v,U,r$ verifies
strict positivity, including the compactified rays.

\subsection{An entropy bound for the edges}\label{sl:kl}

Let $H$ be an increasing indicator of arbitrary mean, $x=T_rH$,
$p=1-x$, $\Lambda=-\log p$. Constant cases follow by continuity.
At a fixed output the input law $P$ is a product. Condition on
$H=0$ and write $D_i$ for the relative entropy of the conditional
$i$th marginal with respect to its prior. The chain rule gives
$\sum_i D_i\le\Lambda$. On an edge write $e=x_+-x_-\ge0$. The two prior probabilities
of a positive input in this coordinate are $b,a$, and the posteriors are
$b-ab e/(rp_+),a-ab e/(rp_-)$ by conditioning on that sign. Put
$h=e/p_+$, $j=e/p_-=h/(1+h)$ and $\kappa_r=(1-r^2)/(4r^2)$.
Taylor's integral formula for binary relative entropy gives
\begin{align}
 D_{i,\pm}&=N_{\pm} C_{\pm},\qquad
 N_{\pm}=\frac{ab e^2}{2r^2p_\pm^2},\nonumber\\
 C_{\pm}&=\int_0^1\frac{2(1-t)\,dt}{1+v_\pm t-\kappa_r v_\pm^2 t^2},
 \qquad (v_+,v_-)=(h,-j).\label{sl:KLidentity}
\end{align}
Here $h$ denotes the local edge ratio only, and endpoint integrals are
understood as limits. For a single indicator, we can improve the
normalized costs $C_\pm$ as follows.

For an indicator, take the product of these conditional marginals
as reference in the even estimate \eqref{mid:budget}, with $J=16$.
For $Z_j=q_i(1-q_i)(1-\cos(\omega_j\ell_i))/N$ and $C=D_i/N$,
the iteration in Section~\ref{mid:edge} gives admissible costs
$Ng_3$, improving $D_i$. For mixtures, use the unmodified relative
entropy costs. Every edge test retains this distinction.

\subsection{Upper correlations}

Boolean inputs satisfy a stronger Bessel bound. At a fixed output set
$e_i=U_+-U_-$ along edge $i$, $y=U(1-U)$, $m=4r^2/(1-r^2)$ and
$K(y)=1+7y/2+81y^2/4$. For $0<l\le r<1$,
\begin{equation}\label{sl:projection}
 \sum_i e_i^2\left(1+\frac{(1-e_i^2/l^2)_+^2
                       (1-13e_i^2/(20l^2))^2}{K(y)}\right)\le my .
\end{equation}
To prove it, in the conditional product law let $P_1$ be the affine
projection of $f$ onto the input bits, written as zero-one variables.
The coefficients are $t_i'=e_i/r\in[0,1]$ by conditioning. Put
$\sigma^2=ab$, $R=y-\sigma^2\sum_i(t_i')^2$ and
$Z=\sigma^2\sum_i(\sin(\pi t_i')/\pi)^2$. Jensen's inequality
for $\cos(2\pi\sqrt{x})$ on $[0,1/4]$, extended constantly by $-1$
beyond, gives
\[
 \cos(2\pi\sqrt R)\le\E_P\cos(2\pi(P_1-f))
 \le e^{-2\pi^2 Z},
\]
using integrality and the product characteristic function. For
$c=19.74\ge2\pi^2$ this yields $R\ge A(Z)$, where
$A(v)=\arccos^2(e^{-cv})/(2c)$, since
$\arccos^2(e^{-x})$ is concave with derivative $2\theta\cot\theta$
at $\theta=\arccos(e^{-x})$. For $Z_0=yK/(1+K)$ the polynomial
check in \texttt{inherited/note02/tail/verifier.py} gives
\[
 \cos\sqrt{2cy/(1+K)}\,\exp(cZ_0)\ge1\qquad(0\le y\le1/4)
\]
by using lower Taylor polynomials through degrees 14 and 16,
respectively, and clearing $(1+K)^{23}$. Thus $A(Z_0)\ge y/(1+K)$.
Since $R+Z\le y$, we have $Z\le Z_0$, whence $R\ge Z/K$ by
concavity. Finally
$\sin(\pi t)/\pi\ge t(1-t^2)(1-13t^2/20)$ on $[0,1]$ by the
degree-seven lower Taylor bound on $[0,1/2]$ and reflection on the other
half (the reflected polynomial is larger there). Decreasing $r$ to $l$
in the factors after $t$ when $e_i\le l$ proves \eqref{sl:projection}.

On a band $[l,h]\subset[.800,.920]$ replace the numerator in
\eqref{sl:projection} by
\[
 \psi(e)=(1-e^2/l^2)^2(1-13e^2/(20l^2))^2-
                (7/20)^2(h^2/l^2-1)^2 .
\]
This is a lower bound. For $l<e\le h$ one needs
$|1-13e^2/(20l^2)|\le7/20$, which follows from
$13h^2\le27l^2$ throughout these bands. The condition is checked separately on every correlation interval.

For $S(x)=\sum_{j=0}^8 x^j$, polynomials $W,V\ge0$, and
$\epsilon>0$ put
\[
 B(x)=W(x)(x-x^{10})-
       \frac{2V(x)(1-x)^2\log(1-x)}{1-x+\epsilon}.
\]
The exponent ten here is fixed by $x(1-x)S(x)=x-x^{10}$.
An overbar denotes the mean on an edge and $\nabla$ its full
difference. Combining \eqref{sl:projection} with the entropy bound,
\[
 M=e^2\left(\overline{WS}+\psi(e)\overline{WS/K}
        +\overline{V C^*/(1-U+\epsilon)}\right),
 \qquad \sum_i\E M_i\le m\E B(U),
\]
where $K=K(U(1-U))$ and $C^*$ is a lower bound for the normalized
cost $g_3$ at the corresponding endpoint. The edge check certifies
\[
 M\ge e\nabla J+2t\nabla H-t^2\overline P
 \qquad(0\le t\le\beta_{\max})
\]
with polynomials $J,H,P$, $P>0$. Use $t=t_i$ on each edge direction
and sum to get, with $Y=\mathcal L T_r g$,
\begin{equation}\label{sl:uppertest}
 \E[2YJ(U)+4LH(U)-wP(U)-mB(U)]\le0 .
\end{equation}

The lower bounds for the normalized costs satisfy $C^*_\pm\le g_{3,\pm}$
on the whole edge triangle
$U_+=1-x(1-b_hy)$, $U_-=1-x(1-a_hy)$, $0\le x,y\le1$.
Their rational formulas, integral-remainder proof, entropy-gain
enclosures and tail checks are in Part~A of the supplementary note
\emph{Endpoint certificate details}
(\code{proof_details/Endpoint_Certificate_Details.tex}).
Parts B and D of \code{q06/section/PROOF.md} specify the
correspondence between these bounds and the coefficient tables and
verify it as part of the edge comparison. Positivity of all denominators is included.

Finally add \eqref{sl:uppertest} to $20(D_q-U^q)$ together with
centered linear terms, a multiple $\lambda C_q$, and
\[
 \mathcal Q(g,N,Y,L)-w\mathcal Q(1,r,r,1)-(1-w)\delta,\qquad
 \delta\ge \mathcal Q(1,r^j,jr^j,0)\quad(j\ge2),
\]
where $N=2U-1$. The last expression has nonpositive expectation by Parseval.
The check interpolates the data bilinearly in $r,w$, bounding each
spectral term for $2\le j<160$ by chord interpolation with the
second derivative remainder on six subintervals. Beyond this range
both $h^j$ and $jh^j$ decrease. The degree-twelve approximation error is at most
$3\cdot10^{-10}(40+(1+1/(1-h))\max|\lambda|)$ by
$\|Y\|_2\le1/(1-h)$, taking the maximum over corners.
For $-x^2\log x$, the shifted Chebyshev coefficients from $j=3$
are $3(-1)^j/[j(j^2-1)(j^2-4)]$, obtained by multiplying the
cosine expansion for $\log x$ by $-x^2$. At degree $n=40$ add the
absolute tail $3/[4(n-1)n(n+1)(n+2)]$. After multiplication by
$1-r^2$, each Bernstein coefficient in $r,w$ is quadratic in $Y,L$.
The verifier checks positive definiteness and strict positivity of
the minimum by completing the square for $g=\pm1$, $0\le U\le1$.

\subsection{Two sections and their spectra}

We now retain the two sections in a coordinate attaining $\beta$.
Write its positive and negative sections as $1-X,Y$, respectively.
On the remaining cube
$X,Y$ are indicators with $X+Y\le1$ and $\E X=\E Y=d=(1-\beta)/2$.
Write $u=T_rX$, $v=T_rY$, $P=\mathcal Lu$, $P'=\mathcal Lv$,
and now use $L=\Pi_1(X-Y)$. Here the local symbols $P,P'$ denote
noise derivatives; the critical order is denoted by $q$ in this section.
Set
\[
 A=b(1-u)+av,\qquad B=a(1-u)+bv,\qquad J=r(1-u-v)/2 .
\]
The quantities
\begin{align*}
 F_0&=a^q+b^q-A^q-B^q,\\
 T_0&=A^{q-1}(J-bP+aP')+B^{q-1}(-J-aP+bP')-r(b^{q-1}-a^{q-1})/2
\end{align*}
have means $2G_q,-2rG_q'/q$, respectively. Each row uses
$(F_0+\lambda T_0)/((1+m)/2)^{10}$, where $m$ is the midpoint
of its correlation range $[R,S]$. Write $d\in[D,E]$,
$w\in[w_-,w_+]$, $z=m^2$, $\xi=\eta(m-r)$ with $\eta=0,1$, and
\[
 zp_1=P-u+d,\quad zp_2=P'-v+d,\quad
 H(d)=w_+-(1-2d)^2,\quad s=\E L^2=w-(1-2d)^2.
\]
Superscript $\circ$ denotes reflection of all remaining signs.
For $X_1=X,X_2=Y,u_1=u,u_2=v$, collect the centered variables
\[
 X_i-d,\quad \frac{u_i-d+\xi(X_i-d)}m,\quad
 p_i,\quad X_i^\circ-d\quad(i=1,2),\qquad L .
\]
Denote this vector by $V$, placing $L$ before the reflected entries
as in the verifier. At level $j\ge1$ its coefficient vector
$V_j$ is obtained from the two Walsh coefficients $x_i$ of $X_i$
by using multipliers
$1,(r^j+\xi)/m,(j-1)r^j/z,(-1)^j$ and the entry
$\mathbf1_{j=1}(x_1-x_2)$ for $L$.
For a quadratic form $\mathcal Q$ the test is
\[
 \mathcal Q(V)-(\alpha+\gamma)d/2-\theta H(d)-5\cdot10^{-5},
\]
provided $\alpha,\gamma,\theta\ge0$ and
\begin{align*}
 \mathcal Q(V_j)&\le10^{-4}(x_1^2+x_2^2)
 +\mathbf1_{j\ {\rm odd}}(\alpha x_1^2+\gamma x_2^2)
 +\mathbf1_{j=1}\theta(x_1-x_2)^2 .
\end{align*}
Indeed the odd part of $X_i$ has squared norm at most $d/2$,
$s\le H(d)$ and $2d(1-d)\le1/2$.

The spectral check uses $2\times2$ positive semidefinite matrices.
Enclose $r^j$ by its chord on $[l,h]\subset[R,S]$ minus an error
in $[0,j(j-1)h^{j-2}(h-l)^2/8]$. Check the symmetric polarization
at all pairs of vertices of the resulting polygon of multipliers,
then average with products of the convex weights.
For $j$ with $(j-1)S^j<10^{-10}$ and $jS<j-1$, the limiting
multipliers for each parity are checked with tolerance
$9\cdot10^{-5}$. Each multiplier changes by at most $6\cdot10^{-10}$
since $m\ge.43$. For unit $(x_1,x_2)$ the limiting entries have
modulus at most two. With at most 42 products and coefficients
of modulus at most 26, the error is below $10^{-5}$.

Besides the entries of $V$ and odd powers of $L$ through seven, the
free tests include $(X_i^\circ-(-1)^k X_i)L^k$ for $2\le k\le7$ and
\begin{align*}
 &L^2(U_i-r^2 Z_i),\quad L^2(zp_i-r^2 Z_i),\\
 &L^3((1-r^2)zp_i+2r^2(U_i-rZ_i)),\\
 &L^4((1-r^2)zp_i+(3r^2-1)U_i-2r^4 Z_i),\\
 &L^3(u-v-r^3(X-Y)-(r-r^3)L),
\end{align*}
where $U_i=u_i-d$ and $Z_i=X_i-d$. These identities follow by
reflection or by canceling the multipliers on the levels present
in $L^k$. By the moment recursion,
$L^4-3H(d)L^2$, $L^8-7H(d)L^6$ and
$L^{12}-10395H(E)^6$ all have nonpositive mean.

\subsection{Additional tests on the two sections}

Monotonicity supplies constraints beyond the spectral bounds.
Reflect the remaining signs so $X$ increases and $Y$ decreases.
Write $A'=X-Y$, $C'=X+Y$, $L=\sum_i a_i\xi_i$ in this orientation,
$S_i=L-a_i\xi_i$, $m_j=\E L^j$, and set
\[
 A_j=\sum_i a_i\E[(\partial_i A') S_i^j],\qquad
 C_j=\sum_i a_i\E[(\partial_i C') S_i^j].
\]
The weights $a_i(\partial_i A'\pm\partial_i C')$ are nonnegative.
Expansion gives
\begin{align*}
 A_0&=s,\quad C_0=\E C'L,\quad A_1=\E A'L^2,\quad
 C_1=\E(C'-2d)L^2,\\
 A_2&=\E A'L^3-(m_4+s^2)/2 .
\end{align*}
Integrating $(S_i-t\mp c)^2$ against the two respective weights and
averaging gives the test
\[
 -A_2+2t A_1+2c C_1-(t^2+c^2)s-2tc C_0\le0 .
\]
Using just one weight and $(S_i-\epsilon c)^2$ for $\epsilon=\pm1$
gives
\[
 -A_2-\epsilon C_2+2c(C_1+\epsilon A_1)
                -c^2(s+\epsilon C_0)\le0.
\]
Here
\[
 C_2=\E C'L^3-\tfrac12 s C_0-\tfrac12\E[C'\Pi_1L^3],
 \quad
 r\E[C'\Pi_1L^3]=\E[(u+v-2d-z(p_1+p_2)/2)L^3].
\]
The first identity uses $\Pi_1 L^3=3sL-2\sum_i a_i^3\xi_i$ and
the second annihilates level three. With $h=H(E)$,
$|C_0|=|\|\Pi_1X\|_2^2-\|\Pi_1Y\|_2^2|\le E/2$, so replace
$\epsilon s C_0/2$ by $\epsilon h C_0/2-E(h-s)/4$ as a lower bound.

For the weighted test put $\delta_i=a_i^2-3s/4$ and
$Z_4=\E[C'\Pi_2L^4]$. Averaging the squares
$(S_i\mp(c+k\delta_i))^2$ with the same weights gives
\begin{align*}
 0\ge{}&-A_2+2c C_1-c^2s-\tfrac{k}{4}Z_4
 -2ck(3s^2/4-m_4/2)\\
 &\hspace{3em}-\tfrac{k^2}{16}(m_6-3sm_4+3s^3).
\end{align*}
Indeed $\Pi_2 L^4=6sL^2-8L\sum_i a_i^3\xi_i+\text{constant}$,
so $\sum_i a_i\delta_i\E[(\partial_i C')S_i]=-Z_4/8$.
The other coefficients follow from $m_4,m_6$ above. Also
$2r^2Z_4=\E[(3(u+v-2d)-z(p_1+p_2))L^4]$ by canceling level four.

Set $l=\max(0,w_--(1-2D)^2)$, so $l\le s\le h$. To obtain
pointwise tests, replace positive multiples of $s^2$ by tangents from
below and negative multiples by the same multiples of the chord.
Use $sm_4\ge h m_4-3h^2(h-s)$ and bound $s^3$ from above by its chord.
For the remaining sixth moment test, Cauchy--Schwarz gives
$\sum_i a_i^6\ge(\sum_i a_i^4)^2/s$ for $s>0$. Thus
\[
 m_6\ge6s^3-9s m_4+4m_4^2/s,\qquad
 m_6-Bm_4\ge(15s^3-18Bs^2-B^2s)/16
\]
by minimizing in $m_4$. The second inequality holds also at zero.
For $B\ge5h/2$ the right side is concave, so use its lower chord.
In all these affine bounds replace $s$ by $L^2$ under expectation.
The lower weight bound is retained whenever the sixth moment lower bound,
the weighted square, or a direct lower bound on $w$ is active.

\subsection{Entropy of nested sections}

For mixtures, the ordering of the sections also affects the entropy
cost. Return to the original orientation. For $0\le\alpha\le1$,
$\gamma=1-\alpha$, put $H=\alpha(1-X)+\gamma Y$,
$x=T_rH$, $p=1-x$ and $\phi(x)=((x-\tau)_+/(1-\tau))^k$
with $k\ge2$, $0\le\tau<1$. In the input law at a fixed output
use density $(1-H)/p$. As $1-X\ge Y$, the relative entropy of this measure with respect to the input law is
\[
 \Lambda_*=\log(1/p)+\gamma\log\gamma\,(1-u-v)/p .
\]
The marginal calculation \eqref{sl:KLidentity} applies unchanged.
For $B_k$ satisfying
\[
 B_k(C_++t^{k-1}C_-)\ge\frac2k\sum_{i=0}^{k-1}t^i
 \qquad(0\le t\le1,\quad 0\le e/p_+\le2r/(1-r)),
\]
we obtain
\[
 \E[(1-r^2)(\mathcal Lx)\phi(x)-
              2r^2 B_k\phi'(x)p^2\Lambda_*]\le0.
\]
Indeed when $x_+>\tau$ take $t=(x_--\tau)_+/(x_+-\tau)$ and
multiply the scalar bound by $e^2\phi'(x_+)/8$. Since
$x_+-\tau-(x_--\tau)_+\le e$, this bounds
$e(\phi(x_+)-\phi(x_-))/4$ by
$r^2B_k\sum_\pm\phi'(x_\pm)p_\pm^2 D_{i,\pm}/(1-r^2)$.
Sum over edges and use $\sum_iD_i\le\Lambda_*$ at each output.
The case $x_+\le\tau$ is immediate.
The integer check in \texttt{section\_work/klbounds.py} bounds the
integrals from below by Jensen on 32 subintervals and uses chords of
the right side and tangents of $t^{k-1}$ on the grid $1-(i/144)^2$.

For a single indicator and $\tau=0$, one may replace $B_k\Lambda_*$
by $b_0\Lambda-c_0x$ when the same scalar inequality holds with
$B_kC_\pm$ replaced separately by
$(b_0-c_0 x_\pm/\Lambda_\pm)g_{3,\pm}$.
This follows by using the improved costs of Section~\ref{sl:kl}.
For $k=8,12,40$ the data in \texttt{section\_work/profiles.py}
are checked by \texttt{tilt2.py} using interval arithmetic in the
correlation, the nonnegative log-odds parameter, and the ratio $t$.
The logarithmic tests $\log d-(1-r^2)\log u$ and its analogue in $v$
have nonpositive means by \eqref{eq:zero}.

\subsection{Checking the continuous parameters}

The two-section coefficient tables are stored in
\code{q06/section/proof/sections.json} under the identifier
\code{q3}; \code{q06/section/verify06.py} reconstructs and verifies its 178 rows
and the 96 rows indexed by \code{v1}. All real powers are
enclosed using the interval for $P$. A lower weight
endpoint is retained whenever a lower bound on the weight, a sixth-moment
test, or a weighted pivotal test is active. The analytic formulas
above and \code{q06/section/PROOF.md} specify their correspondence.

To verify the inequalities on the continuous domain, the program
enumerates the section states, subdivides
$r,d,u,v$ on $u,v\ge0$, $u+v<1$, and subtracts
$h_i^2\sup(\partial_{ii}\mathcal P)_+/8$ in each coordinate
before multilinear interpolation. Completing the squares eliminates
the two derivative variables. Substitution $L=\pm2x/(1-x)$ and
Bernstein subdivision check both remaining rays, including infinity.
The logarithmic and dyadic power enclosures are detailed in Part~B
of \emph{Endpoint certificate details}; the full expected error is
deducted before the strict test.

The strictly positive bounds after subtraction of the spectral and power
approximation errors prove the row inequalities. The program
\code{q06/section/check_upper.py} verifies the condition
$13h^2\le27l^2$ on all fifteen high-correlation intervals.
\end{proof}

\paragraph{Normalization and a uniform residual.}
Before setting the derivative to zero, the expectations in the three
constructions are bounded above by the following quantities:
\[
\begin{array}{c|c|c}
 \text{input family}&\text{upper bound}&b\text{ after normalization}\\\hline
 \text{lower correlations}&K G_P-2r\,\mathrm{crit}\,G'_P/P
     &-2r\,\mathrm{crit}/(PK)\\
 \text{two sections}&(2G_P-2r\,\mathrm{stat}\,G'_P/P)/s_0
     &-r\,\mathrm{stat}/P\\
 \text{upper bands}&20G_P-2r\lambda_cG'_P/P
     &-r\lambda_c/(10P)
\end{array}
\]
Here $K>0$, $s_0=((1+(R+S)/2)/2)^{10}>0$, and all coefficient
domains are compact. The two-section multiplier $\mathrm{stat}$ is
constant on a row; the coefficients for lower correlations are affine in $r$, and
the upper coefficients are bilinear in $r,w$. The exact arithmetic check
\code{audit_derivative_ratios.py} uses $P>49/5$ and checks
$|b|<1/8$ at the required endpoints. For an affine positive
denominator, its quotient with an affine numerator lies between the
endpoint quotients; the bilinear case uses its four corner values.

The inequalities hold with a uniform positive lower bound, even
for unbounded auxiliary variables. After completing squares, each denominator is positive
and bounded above on its closed parameter cell. For a ray
$L=L_0+x/(1-x)$ the checked polynomial is the original residual
times $(1-x)^m$, and is strictly positive on $[0,1]$; restoring the
factor cannot decrease its positive minimum. In the two-section
recursion, rectangles wholly in $u+v\ge1$ are omitted. The finite
union of accepted closed rectangles covers $u+v<1$, hence its
closure; this omission cannot remove the uniform margin. These
facts justify a positive row margin independently of the cube
dimension.

\section{Local alternatives at the three-bit threshold}\label{str:section}

Functions close to a dictator or a small majority can be treated
directly. Fix an increasing shifted balanced indicator and put
\[
 M_k=\operatorname{sign}(X_1+\cdots+X_k),\qquad
 d_k=\Pr(g\ne M_k)\qquad(k\text{ odd}).
\]
We may append unused coordinates. We have $d_1=\delta$ and
$a_1=\beta\ge a_2\ge\cdots\ge0$. Each comparison either bounds the gap
from below or restricts the Fourier coefficients. We retain the
derivative terms without assuming stationarity or the sign of the gap.
Supplement directory abbreviations relative to the endpoint archive root are:
\[
\begin{array}{ll}
 \mathsf{A}&\texttt{inherited/note01/Qstar\_01}\\
 \mathsf{B}&\texttt{inherited/note02}\\
 \mathsf{C}&\texttt{inherited/Qstar\_03}\\
 \mathsf{D}&\texttt{q05/rigidity}
\end{array}
\]
Each computer-assisted inequality holds on the specified closed
intervals. The directories contain the reductions and arithmetic tests.

\subsection{Pointwise exclusions}

\begin{lemma}[Outer intervals, computer-assisted]\label{str:outer}
For a nondictator we have $G_{10}(r,f)>0$ if $0<r\le .14$ or
$.92\le r<1$. The same conclusion holds for $l\le r<1$ and
$\beta\ge B$ for each of the following pairs.
\[
\begin{array}{c|rrrrrrr}
 l&.850&.860&.865&.870&.875&.890&.900\\
 B&.650&.625&.600&.575&.550&.500&.475
\end{array}
\]
Also $G_{p_3}(r,f)>0$ for $.14\le r<1$ and $0<\delta\le.14$.
\end{lemma}

\begin{proof}
For small $r$, compare the noisy function with its first projection.
Write $e=1-w>0$, $R=T_rg/r-L$, $m_j=\E L^j$ and
$H_j=4(3/4)^j(2j-1)!!$. Then
\[
 m_4\le1+3e,\qquad m_{2j}-\beta^{2j}\le H_je\quad(j\ge3).
\]
For $\beta\le3/4$ this follows from \eqref{eq:first75} and comparison
of even moments with a Gaussian of variance $w$. Otherwise, the average
of the two sections of $g$ is supported on a set of mass at most
$1-\beta$. H\"older's inequality against a normalized linear form gives
$v=w-\beta^2\le\sqrt3(1-\beta)^{3/2}\le(1-\beta^2)/2$.
Hence $v\le e$, $m_4\le w^2+4wv$ and $v+\beta^2/3\le13/32$.
In the expansion of $L^{2j}$ replace the tail by a Gaussian of variance
$v$ and use $(2i-1)!!\ge3^{i-1}$. The terms involving the tail,
divided by $(2j-1)!!$, sum to at most
$3jv(v+\beta^2/3)^{j-1}\le4e(3/4)^j$.

Hypercontractivity gives $\|R\|_3\le2r\sqrt e$ and
$\|1+r(L+tR)\|_{24}^2\le1+23r^2$ for $0\le t\le1$.
Taylor's formula for $(1+rL+rR)^{10}$ therefore has remainder at most
$180r^4e(1+23r^2)^4$ after its linear term in $R$.
By orthogonality and $g^2=1$,
\[
 \E L^2R=r\E[g(g-L)^2]\le re,\qquad
 \E L^3R=r^2(\E gL^3-m_4)\le r^2(\sqrt{wm_4}-m_4).
\]
In particular $m_4+4\E L^3R\le\max(m_4,w)$. For $4\le j\le9$
subtract $(\beta X_1)^j$ in the pairing with $R$. The squared norm
of the difference is at most $m_{2j}-\beta^{2j}$ by the binomial
expansion. Separating parities in $R$ now yields
\begin{align*}
 -\frac{2^{10}G_{10}}{r^2 e}
 &\le -45+990r^2+\sum_{j=3}^5\binom{10}{2j}r^{2j-2}H_j
       +180r^2(1+23r^2)^4\\
 &\qquad +10\sum_{j=4}^9\binom9j r^{j+(j\bmod 2)}\sqrt{H_j}
 < -45+43.56 .
\end{align*}
The positive terms are evaluated at $.14$ in
$\mathsf A$/\texttt{rigidity.py}.

For the upper intervals, put $D(x)=x-x^{10}$ and
$B_r=1-a^{10}-b^{10}$. The two noisy sections before mixing the first
sign are $P\ge N$, with $\E(1-P)=\E N=\delta$. Expansion gives
\begin{equation}\label{str:tail}
 2G_{10}\ge(1-B_r)\E D(P)+(1-B_r/9)\E D(N)-2\delta B_r .
\end{equation}
Pair the mixed terms using $t^j+t^{10-j}\le t+t^9$ for
$t=N/P\in[0,1]$ and $1\le j\le9$, with the zero case by continuity. Then apply $(P-N)(1-P^9)\le D(P)$ and $(P-N)N^9\le D(N)/9$.

We control the two expectations in \eqref{str:tail} by the projection
bound \eqref{sl:projection}. For an increasing noisy indicator $u$, write $\nabla$ for the full
edge difference, $\mathcal L$ for the number operator, and $V$ for an
increasing polynomial from $0$ to $1$ with these endpoint values.
An edge majorant for $(\nabla V(u))^2$ obtained by weighting
\eqref{sl:projection} by $W(u)D(u)/[u(1-u)]$, $W\ge0$, gives
\[
 \frac{r^2}{1-r^2}\E[W(u)D(u)]
 \ge \E F\mathcal LF\ge\tfrac32\E F^2-2(\E F)^2
\]
for $F=V(N)$ when $u=N$, or $F=1-V(P)$ when $u=P$. The last
inequality uses $W_1(F)\le\|[F(X)-F(-X)]/2\|_2^2\le\E F^2/2$.
For $\delta\le\delta_*=(1-B)/2$ the polynomial comparisons in
$\mathsf B$/\texttt{tail/proof.md}, Section 4, give
\[
 \E D(N)\ge\frac{(1-r^2)\delta(3/2-2\delta_*)}{L_+},\qquad
 \E D(P)\ge\frac{(1-r^2)\delta(3/2-2\delta_*)}{L_-}
\]
with positive $L_\pm$ affine in $r^2$. Substitution in
\eqref{str:tail} gives strict positivity on each stated parameter range.

For $r\ge.92$ the remaining small-$\beta$ ranges are
$\beta\le .425,.380,.400,.450$ on successive intervals cut at
$.92,.93,.945,.95,1$. In this case apply the projection to $U$
itself. The edge tests retain the quantities
$A_i=\E\nabla_i V(U)$, using
\[
 \sum_i\big(\E(\nabla_i V(U))^2+A_i^2\big)
 \ge8\operatorname{Var}(V(U)).
\]
This follows by counting each singleton twice in the Fourier expansion.
Under the assumption $\E D(U)\le B_r/2$, the weighted projection and
the polynomial bounds in Sections 3 and 4a of the same proof give a
contradiction.
The verifier \texttt{tail/verifier.py} checks the edge and scalar
inequalities on the full domains, including the extra subdivision
in $\sum_i A_i^2$ below $.945$. The complementary ranges use
Section 4 with $(l,B)=(.915,.425),(.930,.380),(.925,.400),
(.910,.450)$, respectively.

Finally, at distance $\delta$ from the first dictator write the sections
as $1-X,Y$ of means $1-\delta,\delta$. For $u=T_r X$, $v=T_rY$
on the remaining signs and $t=a/b$, the normalized gap is the mean of
\[
 1-\frac{(1-u+tv)^q+(t(1-u)+v)^q}{1+t^q}.
\]
For $0<\delta\le.09$, $\mathsf A$, Section 5 and
\texttt{dictator.py}, bound the loss by two tangents to
$[1-(1-u)^{10}]/u$ according to $X$ and the gains by hypercontractivity.
For $.09\le\delta\le.125$ use $\mathsf B$/\texttt{large} at order ten.
For $.125\le\delta\le.14$ use $\mathsf B$/\texttt{medium} at order
$9.87$ or ten. These last two tests combine
$\E\log u\ge\log\delta/(1-r^2)$ from reverse hypercontractivity
with the spectral estimate
\[
 \E(u^2-r^2Xu)\le(1-r^2)\delta^2+r(r-r^2)W_1(X)
\]
and the corresponding estimates for $v$. The spectral estimate follows
by dropping all levels above one. The large-section test uses
\eqref{eq:indicator38}, and the medium-section test uses the refined ternary estimate
below with $X-X(-\,\cdot\,)$ of mass at most $2\delta$.
The \texttt{proof.md} files in these two directories specify the
remaining entropy inequalities and polynomial checks, including their
limits at $r=1$. Interpolation with order two then gives the conclusion.
\end{proof}

\subsection{Rounding the first projection}

Large first-level weight will force closeness to three-bit majority.
The rounding argument uses the following ternary estimate. For ternary $h$ with $\E|h|\le p\in[.25,.35]$,
\begin{equation}\label{str:tern}
 W_1(h)\le p-1/16+4c(p-.25)^2,\qquad
 c=\begin{cases}.29&p\le.32,\\ .35&p>.32.\end{cases}
\end{equation}
To prove this estimate, suppose $v=W_1(h)>p-1/16$ and write
$B=\Pi_1h=\sum b_iX_i$. Then
$P=\prod_i\cos(2\pi b_i)\ge\cos(2\pi\sqrt{p-v})>0$.
If all $|b_i|<1/4$, the second-frequency argument for
\eqref{eq:first75} applies verbatim since $v>3/16$ and
$\E(B-h)^2<1/16$. Thus at least two factors are negative.
Putting $x=p-.25$, their absolute values are at most $\sin(2\pi x)$.
Separate the cases of two and at least four negative factors to get
\[
 P\le4\pi^2x^2\max\{e^{-2\pi^2(p-1/16-2p^2)},\sin^2(2\pi x)\}.
\]
This maximum is at most $.354$ up to $.32$ and $.433$ thereafter.
Hence $P<.18$ and $\arcsin P\le1.02P$, giving
$v\le p-1/16+1.02P/(4\pi)$ and \eqref{str:tern}.

\begin{lemma}[Rounding, computer-assisted]\label{str:round}
If $\beta\le.65$ and $w\ge.72$, then $d_3<.026$.
If $\beta\le.60$ and $w\ge.705$, then $d_3<.060$.
\end{lemma}

\begin{proof}
Round the $a_i$ to multiples of $1/2$. Write $k$ for the number
rounded to $1/2$ and $\lambda$ for the total squared rounding error.
For $\beta\le.5$, use $Z=\cos(\pi(L-g))$ and the quadratic minorant
of $(\arccos z/\pi)^2$ interpolating value and derivative at $-s$
and value at $1$. Its validity follows from the nonpositive third
derivative, by the power series in $1-z$. As $\E Z\le0$, the negative
linear coefficient can be discarded in the lower bound on $1-w$.
For $s=.36$ and $w\ge.72$ this gives $\E Z^2<.36$, improving to
$.34$ for $w\ge.745$. For $s=.49$ and $w\ge.705$ it gives
$\E Z^2<.49$. Now
\[
 0<1-2\E Z^2=-\prod_i\cos(2\pi a_i)\le e^{-2\pi^2\lambda}.
\]
Thus $k$ is odd. The distance
$|\sqrt w-\sqrt k/2|\le\sqrt\lambda$ and \eqref{eq:first75}
leave only $k=3$ in the first case and $k=3,5$ in the second.

For $\beta>.5$ let $\alpha=\beta-.5$, $v=w-\beta^2$,
$D=.03$ or $.045$ respectively. The integer-valued average of the two
sections of $g$ gives by Jensen
\[
 \prod_{i>1}\cos(2\pi a_i)\ge c=\cos(2\pi\sqrt{\alpha^2+D})>0 .
\]
The scalar checks in $\mathsf A$/\texttt{rigidity.py} and
\texttt{rigidity/rig\_audit/verify.py} give
$c>\max(e^{-2\pi^2 v},e^{-2\pi^2(1-\sqrt v)^2})$.
Thus exactly two tail coefficients round to a half. For $D=.03$ the
range $\alpha\ge.10$ is excluded by
$\cos^2(2\pi\alpha)e^{-2\pi^2(.72-\beta^2-2(1-\beta)^2)}<c$,
using $a_i\le1-\beta$ for $i>1$. The total errors, including the
first coordinate, satisfy $\lambda\le.07$ and $\lambda<.199$,
respectively.

The odd sum over the rounded coordinates has modulus at least one, so
\[
 2d_k\le\E|X_1+\cdots+X_k|-w-k/4+\lambda .
\]
In the first case $d_3\le.05$. Expanding around $M_3$ and applying
H\"older to the error set gives
$ .75-w\ge2d_3-4((j-1)!!)^{2/j}d_3^{2-2/j}$ for even $j$.
The right side exceeds $.03$ at both endpoints of $[.027,.05]$
for $j=6$ and $[.026,.027]$ for $j=8$. Concavity excludes both
intervals.

For the second case write $N$ for a standard normal and put
\[
 C_t(u)=tu+u^{2/3}\big(\E(N-t)_+^3\big)^{1/3},\qquad t\ge0.
\]
For any $0\le F\le1$ of mean $u$ we have
$\|\E XF\|_2\le\min(\sqrt{u/2},C_t(u))$.
The first bound follows by antisymmetrization. For the second, apply
H\"older in the direction of the centroid and replace signs successively
by Gaussians, using convexity in $s$ of
$[(z+\sqrt s)_+^3+(z-\sqrt s)_+^3]/2$.
If $k=5$, then $d_5<.060$ and expansion around $M_5$ gives
$w\le45/64-3d_5/2+16C_{1.3}(d_5/2)^2\le45/64$,
where convexity reduces the last inequality to the endpoints.
Hence $k=3$ and $d=d_3<.122$.

Let $s_0=(-1,-1,-1)$ and let $s_i$ have its unique positive coordinate at $i$ for
$1\le i\le3$. With tail $Y$ define
$F_i(Y)=[f(s_i,Y)+1-f(-s_i,-Y)]/2$,
$u_i=\E F_i$, $b_i=\E YF_i$. Direct expansion gives
\begin{equation}\label{str:means}
 \sum_{i=0}^3u_i=4d,\qquad a_i=1/2+u_i-2d\quad(1\le i\le3),
 \qquad (a_j)_{j>3}=\tfrac12\sum_{i=0}^3 b_i .
\end{equation}
For $.060\le d\le.122$ the normalized vector
$(u_1,u_2,u_3,u_0)/(4d)$ belongs to the decreasing probability
simplex. Bound each $\|b_i\|$ by an affine tangent to one of the
centroid majorants above. The resulting bound on $w$ is separately
convex in $d$ and the normalized vector. The verifier in
\texttt{rigidity/rig\_audit} subdivides the interval and simplex,
discards cells violating $a_1\le.60$, and checks the remaining
vertices. The 198 final cells give $w<.705$, as required.
\end{proof}

\subsection{Neighborhoods of majorities}\label{str:balls}

For a nearby reference, separate errors that decrease the noisy output
from those that increase it. Let $H$ be
an increasing shifted indicator on $k$ signs with $H(-x)=1-H(x)$ and
write $m=2^{k-1}$. List the inputs on which it equals one as $y_i$,
and their reflections as $-y_i$. Let $P,N$ be the corresponding
columns of the noise matrix on the first $k$ signs and $X=P\mathbf1$.
Set $u_i=1-f(y_i,\cdot)$ and $v_i=f(-y_i,\cdot)$, so that
$\sum_i\E u_i=\sum_i\E v_i=s=m\Pr(f\ne H)$ by balance.
The output on the row $x$ is $X_x-U_x+V_x$ with
$U=PT_ru$ and $V=NT_rv$, where the noise acts on the tail.
We use the following inequalities for $9<q<10$.
\begin{align*}
 (X-U+V)^q&\le(X-U)^q+(X+V)^q-X^q,\\
 X^q-(X-U)^q&\ge\alpha X^{q-1}U-\gamma X^{q-2}U^2,\\
 (X+V)^q-X^q&\le\sum_{j=1}^{10}\binom qj X^{q-j}V^j .
\end{align*}
The first inequality follows from monotonicity of convex increments. In the second, $\alpha-\gamma t$ is any
tangent to the decreasing convex function
$q\int_0^1(1-zt)^{q-1}\,dz$ on $[0,1]$. The last follows from the
negative eleventh derivative. The tangents may depend on the row.

For $s>0$, take either family of errors $e_i$, with its row $C$ of
kernel entries. Order the means $s z_i=\E e_i$ decreasingly.
With $A_i=\sum_{l\le i}C_l$, $A_0=0$, $p=1+(j-1)r^2$ and
$s\le s_+$, we have
\[
 \frac{\E(T_r\textstyle\sum_i C_ie_i)^j}{s}
 \le s_+^{j/p-1}\left[\sum_i z_i(A_i^p-A_{i-1}^p)\right]^{j/p}.
\]
Indeed, apply hypercontractivity, then bound each increment of the
$p$th power by its value when all preceding indicators equal one.
The bound is convex in $z$ and exact for $j=1$. If $G_q(r,H)\ge0$
we may replace $2mG_q(r,H)/s$ by its lower bound with $s_+$ in the
denominator. Adding the loss and subtracting the gain then gives a
concave lower bound on $2mG_q(r,f)/s$.

Concavity reduces the comparison to the vertices on each side. The
ordered simplex has vertices uniform on initial segments, by the
decomposition with weights $i(z_i-z_{i+1})$.
Both orders can be chosen to respect the partial order generated by
adding plus signs and moving them left. Thus one need only examine
the lower ideals of the positive words, numbering $4,32,2874$ for
$k=3,5,7$, respectively. For a three-bit majority with words in
the order $011,101,110,111$, the two normalized vectors satisfy
$\beta=1/2+(s/2)(z_1+z'_1-1)$. For $s\in[s_-,s_+]$ with $s_->0$,
a restriction on $\beta$ therefore gives a slab in the product of the
two simplices by interval division. Its additional vertices are
intersections of the original edges with the two parallel boundary planes.

On such an annulus we can improve the second moment. Write
$S=\sum_i C_ie_i$ and choose affine centroid bounds
$\|\E Ye_i\|\le c_i\E e_i+b_i$ from the proof of
Lemma~\ref{str:round}. With $c=\sum_i C_ic_iz_i$ and $b=\sum_i C_ib_i$,
Parseval gives
\begin{align*}
 \frac{\E(T_rS)^2}{s}
 &\le r^4\sum_i z_i(A_i^2-A_{i-1}^2)
 +(1-r^4)s_+\Big(\sum_i C_iz_i\Big)^2\\
 &\quad +(r^2-r^4)(s_+c^2+2cb+b^2/s_-).
\end{align*}
Indeed $\sqrt{W_1(S)}\le sc+b$. Any fixed convex mixture of the
two second-moment bounds preserves convexity and the vertex reduction.

We use these bounds in the following ranges.
\begin{enumerate}
\item The comparison at $p_3$ for $d_3\le.033$ and $.14\le r<1$
uses $\mathsf A$, Section 6. On $[.14,.35]\cup[.65,.82]$,
\texttt{tensor.py} bounds each moment by H\"older on pairs of
columns after applying hypercontractivity to the individual sections.
For $r\ge.82$, \texttt{secants.py} uses the two endpoint chords
at order ten. In between, \texttt{sharp/certify.py} bounds
the moment divided by $s$ by
$s_+^{j/p-1}(\sum C_iz_i^{1/p})^j$ with $p$ evaluated at the
upper correlation endpoint. This replacement is valid since
$s_+=4d_{\max}<1$. The first three masses on each side can be
sorted independently \emph{after separating the two sums and before
choosing the tangents}. Indeed, permuting the first three signs
permutes rows and fixes the majority vector. The test replaces the
concave powers by upper tangents on each subsimplex.
\item On $[.44,.81]$ the local comparisons at $p_3$ apply when
$d_3\le.065$, $d_5\le.062$ or $d_7\le.062$.
The reference inequalities at distance zero follow from the contact
calculation and the order-ten comparisons in
$\mathsf B$/\texttt{symmetric/majority.tex}. The data
\texttt{local\_new/q04\_3\_35.json} and
\texttt{q04\_3\_7.json} give the radii $.062$.
For $d_3$, \texttt{rigidity/section\_second\_certificates3.json}
extends the bound to $.065$ on $[.44,.52]$. The files
\texttt{wide\_3\_3.json} and \texttt{sections3.json} in $\mathsf D$
give the remaining radii, including the annuli $[.063,.065]$
on $[.52,.56]$.
\item The same test for the sign
$H_6=\operatorname{sign}(2X_1+X_2+\cdots+X_6)$ excludes
$\Pr(g\ne H_6)\le.070$ on $[.44,.81]$, using
\texttt{research/weighted\_certify.py}. The same comparison for $M_9,M_{11},M_{13}$ gives the radii $.037,.032,.028$, respectively, throughout
$[.44,.81]$. The eight closed bands and their order-$P$ parameters
are in \code{q06/rigid/odd06.py}; the comparisons use
\code{q05/rigidity/oddrow.py}. Pairwise head-kernel sums and
monotone layer averages bound the ordered-simplex vertices without
enumerating all ideals. The reference inequalities are checked separately
in \code{q06/rigid/oddref.py}. All three programs use order code \code{3}
and apply directly at the critical order.
\end{enumerate}
Here and below, the checks either enclose entire correlation cells or
compare positive sums $A>B$ at the endpoints in the variable
$z=\log(b/a)$. If
$(\log(B/A))''\ge-C$, it suffices to have
$B<(1-C|\Delta z|^2/8)A$ at both ends by the chord bound.
After division by $b^k$ each kernel sum is a positive polynomial in
$e^{-z}$ of degree at most $k$. Its log curvature is a variance,
at most $k^2/4$. The additional differentiation for the changing
exponent $j/p$ and the slab vertices is given in
$\mathsf C$/\texttt{local/proof.md} and
\texttt{rigidity/local96/proof.md}, Sections 3--6.

\paragraph{Uniform local alternatives.}

We need these local comparisons to give a uniform positive gap at a
fixed distance from the reference families.

For $0\le r\le23/25$ and $0\le u,v\le1$, put
$m=\min(\E u,\E v)$.  Since $P-1<9$ and
\[
 r^2\le\frac{529}{625}<\frac{275}{324}
   =\left(1-\frac2{27}\right)\left(1-\frac1{12}\right),
 \qquad
 \frac{529}{625}<\frac67
   =\frac{1-5/7}{1-2/3},
\]
the two forms of reverse hypercontractivity give
\begin{align}
 \E[(T_ru)^{P-1}T_rv]
 &\ge\E[(T_ru)^9T_rv]
 \ge\|T_ru\|_{2/3}^9\|v\|_{1/12}\notag\\
 &\ge\|u\|_{5/7}^9\|v\|_{1/12}
 \ge(\E u)^{63/5}(\E v)^{12}
 \ge m^{25}.\label{newc:mixedpower}
\end{align}
The last line uses $h^p\ge h$ on $[0,1]$ and $63/5+12=123/5<25$.

For a balanced indicator $R$ and balanced $0\le f\le1$, set
$X=T_rR$, $U=T_r(R-f)_+$, $V=T_r(f-R)_+$, and $d=\E|f-R|$.
Then $U\le X$ and $\E U=\E V=d/2$.  Integration in $V$ and
superadditivity of $x^{P-1}$ give
\begin{align}
 &\E[(X+V)^P-X^P-(X-U+V)^P+(X-U)^P]\notag\\
 &\qquad\ge P\E[U^{P-1}V]
 \ge P(d/2)^{25}.\label{newc:flank}
\end{align}
This includes zero distance and is uniform for $0\le r\le23/25$.

When an ordered-section comparison holds at order $P$, it gives the scalar bound
\[
 S_P=G_P(r,R)+\E[X^P-(X-U)^P]
                   -\E[(X+V)^P-X^P]\ge0.
\]
Since $T_rf=X-U+V$, subtracting this expression from $G_P(r,f)$
gives exactly the left side of \eqref{newc:flank}. Thus
$G_P(r,f)\ge S_P+P(d/2)^{25}$.
On a closed correlation band, a positive lower bound on $d(f,R)$
therefore gives a uniform positive gap. On distance annuli the strict bounds can
control the normalized gap directly. Comparisons at a higher order are
transferred separately using
\eqref{eq:raw} and \eqref{eq:parseval}.

The other reference functions $M_5,M_7,H_6,M_9,M_{11},M_{13}$ have
positive minimum gaps on their certified closed bands. If that minimum is $g_R>0$,
the elementary Lipschitz estimate
\[
 |G_P(r,f)-G_P(r,R)|\le P\E|f-R|
\]
gives a gap at least $g_R/2$ for $d(f,R)\le g_R/(2P)$.
For larger distances, use the preceding bound.
For the three-bit reference, the hypothesis
$d(f,\mathcal D\cup\mathcal H)\ge\eta$ already gives
$d(f,R)\ge\eta$. Thus each local case has a positive
margin depending only on $\eta$, even at the majority contact.

\subsection{Reduction to the central region}

\begin{proposition}[Localization alternative, computer-assisted]
\label{str:local}
Put $K=[.14,.92]$ and $\mathcal R=\mathcal D\cup\mathcal H$.
For each $\eta>0$ there is $\varepsilon_0(\eta)>0$ such that an
increasing shifted balanced indicator with $d(f,\mathcal R)\ge\eta$
and $r\in K$ satisfies at least one of the following alternatives:
\begin{enumerate}
\item $G_P+|\partial_rG_P|/8\ge\varepsilon_0(\eta)$;
\item $.44\le r\le.81$, $\beta\le.65$, $w\le.72$, and
\begin{equation}\label{ana:globalradii}
 \begin{gathered}
 d_3>.065,\quad d_5,d_7>.062,\quad d_{H_6}>.070,\\
 d_9>.037,\quad d_{11}>.032,\quad d_{13}>.028.
 \end{gathered}
\end{equation}
In this second alternative, $\beta\le.60$ also implies $w<.705$.
\end{enumerate}
\end{proposition}
\begin{proof}
Choose $\varepsilon_0(\eta)$ below the normalized margins of the
finitely many comparisons below. If the first alternative fails, their
assumptions must fail, giving the following restrictions.
If $\beta\ge.72$, the near-dictator comparisons of
Lemma~\ref{str:outer} apply at order $10$ or $9.87$.
The coefficient of $G_2$ in \eqref{eq:raw} is positive and continuous
on $K$, and \eqref{eq:parseval} bounds $G_2$ below by a constant
times $\eta$. This is a uniform pointwise comparison.
It remains to consider $\beta<.72$.

If $\beta\le.65$ and $w\ge.72$, rounding gives $d_3<.026$;
the $.033$ comparison gives a local positive margin as above.
In this coefficient range, it remains to consider $w<.72$. For $.65<\beta<.72$, apply
\eqref{str:tern} to the average of the two sections, with
$p=1-\beta$ and $x=.75-\beta\in(.03,.10)$, to obtain
$w\le.75-x/2+(1+4c)x^2\le.736944<.737$.

The rows for lower correlations cover $[.14,.44]$ under $w\le.737$
and $\beta\le.75$, giving a differential comparison there.
The 96 \texttt{v1} rows with $E\le.175$ cover the remaining
$\beta\in[.65,.72]$ ranges without the weight bound $.72$; the
order-ten pointwise comparisons cover the remaining high correlations.
The exact closed-box unions are checked in
\code{q06/section/localization.py}, function \code{reduction}.
Thus either a comparison has already been reached or
$r\in[.44,.92]$, $\beta<.65$, $w<.72$.

The same \texttt{v1} rows give $\beta<.60$ on $[.74,.89]$ and
$\beta<.55$ on $[.84,.88]$, unless a comparison applies.
Together with the high-correlation pointwise comparisons, these meet all side conditions
of the fourteen upper bands. The closed union of v1, tail and upper
boxes covers $[.81,.92]\times[0,.65]\times[0,.72]$.
The projection condition $13h^2\le27l^2$ holds on every upper
correlation band $[l,h]$.

It remains to consider $r\in[.44,.81]$. If any distance in
\eqref{ana:globalradii} fails, its local comparison gives a
pointwise margin. Otherwise all those distances hold. Finally,
if $\beta\le.60$ and $w\ge.705$, rounding gives $d_3<.060$,
already covered by the $.065$ local comparison. The local margins
from Section~\ref{str:balls}, the positive interpolation coefficients
and the positive residuals of the certificates justify the common positive
choice of $\varepsilon_0(\eta)$.
\end{proof}

\section{First-level bounds away from majorities}\label{str:support}

Distance from the reference majorities gives stronger upper bounds on
the first-level weight.

For a sign $R$ on a prefix of the coordinates, let $d_R=\Pr(g\ne R)$.
To test $w\ge W$, rescale by setting $h=\sqrt{W/w}\,g$, $a'_i=\E hX_i$.
Then $\sum (a'_i)^2=W$ and $\E hR\le1-2D_R$ if
$d_R\ge D_R$ and $D_R\le1/2$. Moreover, already established
bounds $\beta\ge b_0$ and $w\le W_0$ give
$a'_1\ge b_0\sqrt{W/W_0}$. In particular
\[
 \sum_{i\le k}a'_i\le
 k2^{1-k}\binom{k-1}{(k-1)/2}-2D_{M_k}
 \qquad(k\text{ odd}).
\]
Indeed $hS\le |S|-1+hM_k$ for $S=\sum_{i\le k}X_i$.

\begin{proposition}[Support bounds, computer-assisted]\label{str:caps}
Suppose $\beta\le.65$, $w\le.72$, $d_3\ge.065$,
$d_5,d_7\ge.062$, $d_9\ge.037$, $d_{H_6}\ge.070$, and
$w\le.705$ if $\beta\le.60$. In each row below, if the first
four columns hold, then $w<W$. All entries are in thousandths.
\[
\begin{array}{c|rrr|r|rrr}
 \beta&D_{M_3}&D_{M_5}&D_{M_7}&W&D_{H_8}&D_{K_5}&\min a'_1\\\hline
 {}[0,400]&65&62&62&670&-&-&0\\
 {}[0,550]&65&62&62&690&-&-&0\\
 {}[0,550]&73&73&62&688&-&-&0\\
 {}[0,450]&73&73&73&682&48&25&0\\
 {}[0,425]&73&73&73&679&60&37&0\\
 {}[550,575]&77&67&67&690&1&25&544\\
 {}[550,580]&80&70&70&690&1&25&544\\
 {}[550,580]&82&73&74&688&1&25&549\\
 {}[550,600]&77&62&62&693&1&25&545\\
 {}[575,600]&85&67&67&690&14&37&568
\end{array}
\]
The last three columns give implied bounds.
\end{proposition}

\begin{proof}
The two auxiliary signs are
$H_8=\operatorname{sign}(2X_1+\sum_{i=2}^8X_i)$ and
$K_5=\operatorname{sign}(2X_1+2X_2+X_3+X_4+X_5)$.
Their leading coefficients are $35/64$ and $1/2$, respectively.
Use $2d_R\ge|\beta-\E X_1R|$. Lower bounds on $a'_1$ follow from
$\beta\sqrt{W/.705}$, except in the eighth row, which uses $.690$
from the preceding row.

A box specifies intervals for the first $k$ coefficients, the norm
$\sigma$ of the remaining coefficients, and an upper bound on
$a'_{k+1}$. For a unit tail form
$Z=\sum_{i>k}a'_iX_i/\sigma$ (an independent sign if $\sigma=0$),
choose $Y=\sum_{i\le k}c_iX_i+tZ$ and compare the two estimates
\begin{align*}
 2\E hY&=W+\sum_{i\le k}c_i^2+t^2
           -\sum_{i\le k}(a'_i-c_i)^2-(\sigma-t)^2,\\
 \E hY&\le\E|Y-\gamma X_1-\nu R|+\gamma a'_1+\nu(1-2D_R),
 \qquad \nu\ge0 .
\end{align*}
Conditioning on the prefix reduces the upper estimate to shifted
absolute moments. For example, for $0\le u<x$,
\[
 \E|x+Z|-x=\E(|Z|-x)_+
 \le\frac{8\E(N-u)_+^3}{27(x-u)^2}
\]
by cubic comparison and maximization of $(y-x)_+/(y-u)^3$ for
$y>x$. A second bound uses the squared distance to the odd integers,
bounded by $(|y|-1)^2$. As a function of $z=\cos(\pi y)$ this
distance squared is $(1-\arccos(z)/\pi)^2$. Its expansion in
$1+z$ has nonnegative coefficients. Hermite interpolation at
double interior nodes, optionally with a simple node at $-1$,
therefore gives polynomial minorants. Expectations of their cosine
expansions at $\sum a'_iX_i/\eta$ are products of cosines.
For the tail use
$|\cos\pi t|\le\exp(-\pi^2\operatorname{dist}(t,\mathbb Z)^2/2)$
and, on $[0,1/2)$, monotonicity of $-\log(\cos\pi t)/t^2$.

The full bounds and the outward rounding rules are in
\code{rigidity/majority_cover_audit/proof.md},
\code{rigidity/weighted8_cover/hinge_proof.md} and
$\mathsf D$/\texttt{smooth.md}. Each split either bisects an interval
or halves the upper bound on the tail coefficients. In the latter
case, the complementary branch isolates the next coefficient and
updates $\sigma^2$ by subtracting its square. The number of remaining
signs stays unrestricted. Rows two through ten use, in groups,
\texttt{replay96support.sh}, \texttt{clean.sh} and
\texttt{replayCaps.sh} in $\mathsf D$. The verification excludes every final coefficient box.

For row one the support bound with $D_{M_9}=.035$ excludes
$w\ge.670$ by \texttt{verify\_nine.cpp} in
\texttt{rigidity/weighted8\_cover}. Its premise follows from the
independent radius $d_9>.037$ in \eqref{ana:globalradii}, which
supplies the required distance bound for $M_9$.
\end{proof}

\subsection{Distance bounds and shifted sections}\label{str:profile}
Assuming \eqref{ana:globalradii}, apply local comparisons only when
their closed correlation and singleton intervals contain the entire
cell. If the established lower bound on distance is $d$ and a verified
annulus is $[u,v]$ with $u\le d<v$, then either the actual distance is
at most $v$, giving a local positive comparison, or it exceeds $v$.
Iterating over the finitely many endpoints and taking the minimum over
correlation cells gives either the asserted radii or a uniform positive
margin away from $\mathcal R$. Each certificate is applied only after
its assumptions have been established. The
programs \code{q06/rigid/profiles.py}, \code{profiles1.py} use only
order code \code{3}, together with order-independent structural bounds.
Proposition~\ref{str:caps} converts the resulting distances into upper
bounds on the first-level weight.

We also have structural distance bounds. For odd $n$ put
$m_n=2^{1-n}\binom{n-1}{(n-1)/2}$ and
$S_n=\sum_{i\le n}X_i$. Conditional disagreement with $M_n$ is
nonincreasing in $|S_n|$: couple the positive layers by nested
initial segments of a random permutation, and the negative layers
by reverse nesting, with the tail fixed. Hence
\[
 n\beta\ge\E gS_n
 =\E|S_n|-2\E[|S_n|\1_{\{g\ne M_n\}}]
 \ge nm_n(1-2d_n).
\]
Also $|\beta-m_n|\le2d_n$ by singleton mismatch. A closed singleton
interval $[b,M]$ therefore gives
\begin{equation}\label{ana:radius-floor}
 d_n\ge\max\left\{\frac{m_n-M}{2m_n},\frac{b-m_n}{2}\right\}.
\end{equation}
The programs use these bounds for $n=3,5,7$, subtracting one
unit before integer division to preserve the strict lower bounds
stored by the code. These implications use neither the noise order nor
the target gap.

A further bound on $d=d_3$ uses shifts between the first three signs
and the tail. In \eqref{str:means}, for each $j>3$,
$F_0|_{Y_j=1}\le F_i|_{Y_j=-1}$ for $i=1,2,3$. Taking expectations
and summing gives $a_j+b_{0j}\le2(d-u_0)$.
If $\beta\le M$, $w\ge W>3M^2$ and $d\le D$, the tail norm $\sigma$
is at least $\sigma_*=\sqrt{W-3M^2}$.
On a subinterval with $u_0\ge l$, the coefficients of the normalized
tail form $Z$ are at most $2(D-l)/\sigma_*$ since $b_{0j}\ge0$.
For thresholds $s,t\ge0$, apply $\E ZF\le t\E F+\E(Z-t)_+$
using $s$ for $F_0$ and $t$ for the other three functions. This gives
\[
 2\sigma_*\le4Dt+(s-t)u_0+\E(Z-s)_++3\E(Z-t)_+ .
\]
The interval for $u_0$ lies in
$[\max(0,3/2-2D-3M),D]$ by \eqref{str:means} and monotonicity.
The shifted absolute-moment bounds apply since
$2\E(Z-t)_+=\E|Z-t|-t$. The 530 tests of
$\mathsf D$/\texttt{cross.py} contradict the displayed inequality
on their prescribed intervals, or exclude $d\le D$ directly using
$\beta\ge1/2-d$. Their lower bounds on $d_3$ can be combined with
the neighborhood radii by taking the maximum.

\section{Dual inequalities in the central region}\label{mid:stationary}

For the remaining cells, we add terms of nonpositive expectation to the
target differential expression and verify positivity pointwise.

Fix $P=p_3$. A central certificate row specifies a closed box
$[R,S]\times[\beta_0,M]\times[l,h]$ for $(r,\beta,w)$, lower
bounds on the distances $d_3,d_5,d_7$, and two lists of integer
multipliers. All distances refer to the same increasing shifted
indicator $f$. We use $a_i=\E X_i g$, $g=2f-1$,
$L=\sum_i a_iX_i$, $w=\E L^2$, $\beta=a_1$.

\begin{proposition}[Central comparison, computer-assisted]\label{mid:cert}
For the fifty contact rows in
\code{q06/section/proof/contact06.json}, the 335 four-state rows
in \code{q06/four}, and the 358 signed rows in \code{q06/signed},
assume that
$(r,\beta,w)$ belongs to the indicated box, its three stated
distance bounds hold, and \eqref{ana:globalradii} holds.
The latter includes the radii used by the joint even-mass tests
in the 41 \code{z2} rows. Then the affine functions $c,\tau$
of the row satisfy $c>0$ and
\begin{equation}\label{mid:certificate}
 2cG_P(r,f)-\frac{2r}{P}\tau\,\partial_r G_P(r,f)>0.
\end{equation}
After division by $2c$, the
inequality has a uniform positive residual and normalized
derivative coefficient $|r\tau/(Pc)|<1/8$.
\end{proposition}

The following construction links the pointwise tests to the cube inequality.
The moment identities are independent of the order; the programs
construct the power and derivative columns at $P$.

\subsection{Antipodal pairs and the derivative}

Antipodal pairing separates the even and odd contributions to the gap
and its derivative. Let $e=(g(X)+g(-X))/2$ and $o=g-e$. The possible
states $(e,o)$
are $(\pm1,0),(0,\pm1)$. Set $V=T_rf(-X)$,
$H=U+V-1$, $K=U-V$, $t=r^2$, and write
\[
 F=H/t,\qquad J=(K-rL)/r^3,\qquad D_e=\partial_t F,\qquad
 D_o=\partial_t J .
\]
Then $H=T_r e$, $K=T_r o$. The two derivatives
$Y_+=r\partial_rU$ and $Y_-=r\partial_rV$ satisfy
\[
 Y_\pm=H+t^2D_e\ \pm\left(\tfrac32K-rL+r^5D_o\right).
\]
The left side of \eqref{mid:certificate} is the expectation of
\begin{equation}\label{mid:base}
 c(a^P+b^P-U^P-V^P)
 +\tau\left(Y_+U^{P-1}+Y_-V^{P-1}
               -\tfrac r2(b^{P-1}-a^{P-1})\right).
\end{equation}
The factor two accounts for the outputs. We add expressions of nonpositive expectation to \eqref{mid:base} and
prove that the result is positive pointwise. Pairing makes the
expression invariant
under $(U,V,L,o,D_o)\mapsto(V,U,-L,-o,-D_o)$, interchanging the
first sign as well when it is recorded. Thus we can take $L\ge0$,
with ties oriented consistently. All expectation identities below are
on the original cube.

For example, add \eqref{mid:spline} at the two outputs with
$\Omega=1$ or $\Omega=2f(-X)$. The latter weight is decreasing,
and its two values are $1+e-o$ and $1+e+o$. The same pairing is
used for the shifted entropy estimates and the power tests in \code{inherited/Qstar_03/par/proof.md}.

\subsection{Spectral tests}

Write $\mathcal U=(e,F,D_e)$ and $\mathcal V=(o-L,J,D_o)$.
Their Walsh coefficient vectors on levels $2k+2$ and $2k+3$,
respectively, are scalar multiples of
$v_k=(1,t^k,kt^{k-1})$, with last entry zero at $k=0$.
Hence $E_0=e-F$ and $D_e$ have no levels below four.
Similarly $O_0=o-L-J$ and $D_o$ start at level five. Fourier
orthogonality therefore gives, for example,
\[
 \E E_0L^2=\E D_e L^2=\E O_0L^3=\E D_oL^3=0.
\]
Removing one further level gives
$\E[(D_e-E_0/(1-t))L^4]=\E[(D_o-O_0/(1-t))L^5]=0$.
The corresponding identities with one power of $L$ replaced by
$X_1$ follow by the same degree count.

\begin{lemma}[Adjacent Walsh levels]\label{mid:adj}
Let $A,B$ be quadratic forms and $C$ a bilinear form on
$\mathbb R^3$. If $\lambda\ge0$ bounds the largest eigenvalue of
\[
 \begin{pmatrix}
 A(v_k)& C(v_k,v_j)/2\\
 C(v_k,v_j)/2&B(v_j)
 \end{pmatrix}
 \quad\text{for } k\ge0,\quad j\in\{k-1,k\}\cap\mathbb Z_{\ge0},
\]
then
\[
 \E[A(\mathcal U)+B(\mathcal V)+X_1 C(\mathcal U,\mathcal V)]
 \le\lambda(1-w).
\]
\end{lemma}
\begin{proof}
Multiplication by $X_1$ toggles membership of $1$ in the Walsh
index. An even index of size $2k+2$ is paired with an odd one of
size $2k+1$ or $2k+3$. For a singleton partner, only the even
diagonal bound is needed. The empty even index vanishes by balance.
Summing these two-dimensional bounds proves the result because
$\|e\|_2^2+\|o-L\|_2^2=1-w$.
\end{proof}

For the signed cross terms, $k<29$ is checked by expanding in
$(r-R)/(S-R)$ through degree seven, enclosing the remainder by
the sum of the absolute omitted coefficients. Each matrix is a
convex combination of the enclosed Bernstein coefficient matrices.
The diagonal and determinant tests for $\lambda I$ minus each such
matrix suffice. For $k\ge29$, both indices are at least $28$.
Since $29S^2<28$, the last two components are at most $S^{56}$
and $28S^{54}$. The row-sum bound for the perturbation of the
constant matrix then gives a uniform estimate. The diagonal case
$C=0$ also admits direct scalar Bernstein tests.

Multiplication by $L$ gives further adjacent-level bounds on mixed terms.
Write $R_+$ for the part raising Walsh degree by one and
$R_-=R_+^*$ for the lowering part. With $e_j$ the level-$j$
projection of $e$, put
\[
 A_j=R_+e_{2j+2}+R_-e_{2j+4},\qquad
 B_j=R_+e_{2j+2}+tR_-e_{2j+4},\qquad \psi_j=t^j(1-t^j).
\]
The degree-$2j+3$ components of $Le,LF$ are $A_j,t^j B_j$.
Consequently Cauchy--Schwarz gives
\[
 |\E O_0LF|^2\le \E[JO_0]\sum_{j\ge1}\psi_j\|B_j\|_2^2.
\]
The last sum is bounded above by either of
\begin{align*}
 &(2-t)\E e^2L^2+(1-t)h\E eF-\E L^2 F^2,\\
 &(1+\xi)(1-t)^2h\,\E[kFE_0+\lambda_k E_0^2]
          +(1+\xi^{-1})t^2\E[e^2L^2]/4,
\end{align*}
where $\xi>0$ and
$\lambda_k=\sup_{j\ge1}(2j+3-k)_+ S^{2j}/(1-S^{2j})$.
Indeed $R_-R_+-R_+R_-$ is diagonal with entries
$w-2\sum_{i\in I}a_i^2$ on index $I$. For the first estimate,
sum the identity
\[
 \|B_j\|_2^2=t\|A_j\|_2^2+(1-t)
    \left(\|R_+e_{2j+2}\|_2^2-t\|R_-e_{2j+4}\|_2^2\right)
\]
with weights $t^j$ from $j=-1$, subtract $\|LF\|_2^2$ and
remove the $j=-1$ term. The two boundary contributions together
are $2(1-t)\|R_-e_2\|_2^2\le2(1-t)\|Le\|_2^2$.
For the second estimate use
$B_j=(1-t)R_+e_{2j+2}+tA_j$, $\psi_j\le1/4$, and
$\|R_+e_i\|_2^2\le(i+1)w\|e_i\|_2^2$ by Cauchy--Schwarz on each
output coefficient.

\subsection{Pivotal moments}

For the pivotal coordinates, write $g=c_i(X_{-i})+X_i I_i(X_{-i})$.
Monotonicity gives
$I_i\in\{0,1\}$, $\E I_i=a_i$ and $c_i^2=1-I_i$.
For $S_i=L-a_iX_i$ consider the positive measure
$\sum_i a_i\E[I_i\delta_{S_i}]$ with moments $A_j^*$.
Put $P_2=A_2^*$, $B_*=\sum_i a_i^3\E I_i S_i^2$,
$m_j=\E L^j$, and $s_j=\sum_i a_i^j$. The identities
\[
 m_4=3w^2-2s_4,\qquad m_6=15w^3-30ws_4+16s_6
\]
follow by grouping even multiplicities. For the mixed moments define
\[
 Z_4=\frac{(H-t^2e)L^4}{t(1-t)},\qquad
 Z_5=\frac{(K-r^5o)L^5}{r^3(1-t)}
              -(t^{-1}-1/4)L^6 .
\]
The moment constraints use the following identities:
\begin{align*}
 A_0^*&=w,\qquad A_1^*=\E eL^2,\qquad
 P_2=\E oL^3-(m_4+w^2)/2,\\
 A_3^*&=\E eL^4-\tfrac34 wA_1^*-\tfrac38\E Z_4,\\
 A_4^*&=\E[oL^5-\tfrac3{10}Z_5-\tfrac5{16}L^6]
             -wP_2-\tfrac3{16}wm_4-\tfrac18 w^3,\\
 20B_*&=10wP_2+\tfrac{15}4wm_4-\tfrac52 w^3-\E Z_5 .
\end{align*}
To verify them, expand $A_j^*=\sum_i a_i\E gX_i(L-a_iX_i)^j$.
With $L_3=\sum_i a_i^3X_i$, the projections satisfy
\[
 \Pi_2 L^4=\Pi_2(6wL^2-8LL_3),\qquad
 \Pi_3 L^5=10w\Pi_3 L^3-20\Pi_3(L^2L_3).
\]
These follow by collecting the coefficients of distinct pairs and
triples. Now $\E Z_4=\E e\Pi_2 L^4$,
$\E Z_5=\E o\Pi_3 L^5+5m_6/4$ by cancellation of the top level.
Substituting $\E gL^2 L_3=B_*+2ws_4-s_6$ and
$\E L^3 L_3=3ws_4-2s_6$ gives the displayed formulas.
Positivity of the measure allows us to integrate any square
$(s^2+us-v)^2$ against it. We also have $B_*\le M^2 P_2$.
To express the resulting bounds as linear combinations of expectations,
use the tangent at $(l+h)/2$ and the chord on $[l,h]$ to bound
$w^j$, $j=2,3$, and evaluate these affine functions at $L^2$ under
the expectation.
The same procedure applies to products, for example
$wP_2\ge lP_2$ and
$wm_4\ge l m_4+l(3l-2M^2)_+(w-l)$.

The next bound couples the even part to the pivotal measure with the
first coordinate removed. Set $m=\E e^2$,
$\nu=w-\beta^2$, $x=s_4-\beta^4$, $C=X_1L$,
$Q_1=\E I_1 S_1^2$. When $0<M$ and $M\ge\max\{\beta,m\}$, for
$d>0$ we have
\begin{align}
 P_2-\beta Q_1\ \ge{}&
 \frac{M\nu m^2+x m}{M+m}-(d+M)\E e^2 L^2+M\beta\E e^2 C
 \notag\\[-2pt]
 &-\frac{M^2\nu}{4d}\left(\frac{33}{10}m+\frac15\right).
 \label{mid:adaptive}
\end{align}
To prove it, write $h_i=-c_i(-X_{-i})$. Taking the half-difference of
$e^2=(1+g(X)g(-X))/2$ and reflecting all remaining signs gives
$\E X_i e^2 A=-\E I_i h_i A$ for odd $A(X_{-i})$.
Moreover $\E I_i h_i^2\le\min(a_i,m)$. For the second bound, when
$I_i(X_{-i})\ne I_i(-X_{-i})$ precisely one value of $X_i$ gives
$e^2=1$. Half the probability of this event equals $\E I_i h_i^2$.
Put $p_i=\max(m,a_i)$. Expanding
$\sum_{i>1}a_i\E I_i(S_i-p_i h_i)^2\ge0$ and applying the preceding
observations yields
\[
 P_2-\beta Q_1\ge m\sum_{i>1}a_i^2p_i
       -2\E\left[e^2 L\sum_{i>1}a_i p_i X_i\right].
\]
Now $p_i\ge(Mm+a_i^2)/(M+m)$, by splitting at $a_i=m$.
The linear form $R_0=\sum_{i>1}a_i(p_i-M/2)X_i$ has variance
$\sigma^2\le M^2\nu/4$ and fourth moment at most $3\sigma^4$.
The covariance bound gives
$\E e^2R_0^2\le\sigma^2(m+\sqrt{2m(1-m)})
\le\sigma^2(33m/10+1/5)$. Use
$2LR_0\le dL^2+R_0^2/d$ to obtain \eqref{mid:adaptive}.

The shifted version replaces $S_i$ in the square by $S_i-uX_1$.
In the linear-form estimate use $L-uX_1$ in place of $L$ and
$\sum_{i>1}a_i\E I_i S_iX_1=Q_1$, by expansion.
The weighted squares use $\sqrt{1-\lambda a_i^2}\,S_i$ and
$(uX_1+v h_i)/\sqrt{1-\lambda a_i^2}$ for $0\le\lambda<M^{-2}$.
The precise linear bounds for these variants are in
\texttt{q05/notes/pivotal.md} and
\code{q05/central_adj98/signed_lattice.md}.
The verifier checks $m\le M$ where required, using $m\le1-w$ or
the conditional bound below.

\subsection{Joint bounds and conditioning on the first sign}

To control the even mass, suppose $\nu>0$ and write
$Z=(L-\beta X_1)/\sqrt\nu$. Condition on all signs
except the first. With $\delta=(o_+-o_-)/2$
and $z=(o_++o_-)/2$, monotonicity gives
$(\delta,z)\in\{(0,0),(1,0),(0,\pm1),(1/2,\pm1/2)\}$.
The conditional mean of $e^2$ is $1-\delta^2-z^2$. Hence for
real $u$ and $v\ge0$, any even function $h_0$ with
\[
 h_0(y)\ge\max\{1,u,v|y|,(1+u+v|y|)/2\}
\]
gives $m\le\E h_0(Z)-u\beta-v\sqrt\nu$, by adding
$u\delta+vZz$ before averaging. The tests use even quartics with
cosine terms. Their expectations are controlled by
$\E Z^2=1$, $\E Z^4=3-2x/\nu^2$ and independence of the signs.

We obtain joint bounds for the cosine terms as follows. Write $\Phi_s=\E\cos(sL)=\prod_i\cos(sa_i)$.
If $sM<3\pi/2$ and the product is negative, an odd number $k$
of leading coefficients exceed $\pi/(2s)$. Thus
$k(\pi/(2s))^2\le h$. On this initial set the function
$\log(-\cos y)+y^2/2$ is concave, with second derivative
$-\tan^2 y$. Apply Jensen and an upper tangent with nonnegative
slope, using the prefix bounds from the distances and the
second and fourth moments to bound the mean argument. On the
remaining coordinates use $\log\cos y\le-y^2/2-y^4/12$
for $0\le y<\pi/2$, by integration of
$\tan y\ge y+y^3/3$. This gives a lower bound on $\Phi_s$ for
each possible $k$. Taking the minimum over these bounds and enclosing the exponential by
its chord gives affine lower bounds in $w$ on subintervals. An unrestricted product always satisfies
$\Phi_s\ge-1$.

The auxiliary subdivision in $(\beta,s_4)$ is common to the
cosine, even-mass and pivotal estimates. On each cell the upper
bound for a weighted sum is checked at both ends of its weight
interval and interpolated. For example the cost from
\eqref{mid:adaptive}, maximized over $0\le m\le m_*$ with a fixed
cell bound $m_*$, is convex in $w$ as a supremum of affine
functions. After clearing $M+m$, checking a proposed upper bound
reduces to minimizing a quadratic on $[0,m_*]$.
These grouped terms have nonpositive mean as a sum; their individual
means may have either sign.
The precise endpoint tests and their integer implementation are
in \texttt{q05/rigidity/audit98.md} and the files specified there.

In the 358 signed rows we retain $X_1$ as part of the state. Orient the
remaining signs so that $L-\beta X_1\ge0$. For the two first-sign
choices the folded values $x,y\ge0$ obey $x-\epsilon y=2\beta$,
where $\epsilon$ is the sign of the second linear value before
folding. Denote the folded states by $s,t'$ and their odd parts by
$o_s,o_{t'}$. The expression
$x-\epsilon y-o_s+\epsilon o_{t'}$ averages to zero over these
pairs, since the mean difference of the unfolded odd parts is
$2\E X_1o=2\beta$. We may therefore use piecewise affine functions
$P_s$ whose sum on each pair, plus a common multiple of this
expression, is nonpositive. Ordered states are enumerated before
reflection. The knots are $j/16$, $0\le j\le48$, with constant
continuation beyond $3$. It therefore suffices to check vertices of the knot rectangles
intersected with the strip
$2\beta_0\le x-\epsilon y\le2M$.
The only unbounded direction, simultaneous translation of two
arguments beyond $3$, leaves the test unchanged.
For affine tests on noisy outputs the ordered pair before folding
belongs to $\operatorname{conv}\{(0,0),(1,1),(b,a)\}$, since the
two ordered sections first undergo noise in the remaining signs
and then in the first sign. The triangle increases with $r$,
so its three vertices at $S$ suffice, with the order reversed
for the antipodal outputs.

\subsection{From multipliers to strict positivity}

\begin{proof}[Proof of Proposition~\ref{mid:cert}]
For each row interpolate its two integer columns \texttt{D} and
\texttt{T}, divided by $10^{12}$, to obtain $c$ and $\tau$.
The distance comparisons are componentwise. The other multipliers
use denominator $10^{10}$ and the same affine interpolation.
The verifier requires positive endpoint values for $c$, nonnegative
multipliers on one-sided inequalities, and the joint tests described
above for groups of terms. Multipliers of identities may have either sign. For the
spectral terms subtract $\lambda(1-l)$ as in
Lemma~\ref{mid:adj}. The files
\code{inherited/Qstar_03/par/proof.md},
\code{notes/pivotal_hankel.md} and
\code{q06/section/PROOF.md}, \code{q06/signed/PROOF.md}
and \code{q06/strong/PROOF.md} identify the inequality represented by
each column in the certificate tables.

Use the degree-thirteen shifted Chebyshev approximation to $u^{P-1}$
with uniform error $\eta$, and multiply it by $u$ to approximate $u^P$.
For $s=P-1$, use the tail $|c_{14}|(s+14)/(2s)$
from Section~\ref{sl:section}, enclosing the polynomial coefficients
by interval arithmetic.
With $c_{\max}=\max c$, $T=\max|\tau|$, subtract the approximation
allowance
\[
 \eta\left[2c_{\max}+T\{1+(1-S)^{-2}\}\right].
\]
Indeed $\E U=\E V=1/2$, $a+b=1$, and Parseval gives
$\E|Y_+|+\E|Y_-|\le\sup_{k\ge1} k S^k\le(1-S)^{-2}$.
This allowance is an expectation bound. No pointwise bound on
the two derivatives is required. Subtract the nonnegative slack
of the row and multiply by $W=r^6(1-r^2)/(R^6(1-R^2))$ to clear
denominators. The resulting expression $\mathcal P$ satisfies
\[
 \E\mathcal P\le W\left(2cG_P-\frac{2r}{P}\tau G'_P\right).
\]

To check the continuous domains, subdivide the output variables at
every profile breakpoint. Bernstein degree reduction adds the uniform
residual $\|A-EB\|_\infty$ between the original coefficients and
the elevated reduced vector. The derivative quadratic forms are
positive definite and are minimized exactly; the remaining expression
is separately concave in the two output-control vectors, so corner
tests suffice. Certified degree-ten cosine interpolants cover
$0\le L\le6$; for $L\ge6$ use $|\cos|\le1$ and
$L=6+x/(1-x)$. Part~C of \emph{Endpoint certificate details}
records the logarithmic remainders, cosine error and all finite
parameter domains. The resulting enclosures hold on each entire cell,
including its boundary.

The fixed-point scale is $2^{36}$. Outward conversion to Bernstein
coefficients and de Casteljau subdivision require strictly positive
integer coefficients on each final cell; both bounded pieces and compactified rays are
checked. The programs verifying the four-state and signed certificates are
\code{q06/replay4.py} and \code{q06/signed/replay6.py};
the contact rows are generated and verified by
\code{q06/section/verify06.py --part old}.
They generate the certificates using an enclosure of the critical order,
check the distance and entropy conditions, and run the integer programs
with undefined-behavior checks. The joint estimate for 41 four-state rows
is proved next. Together these checks yield
$\E\mathcal P$ bounded below by a positive row constant, and
hence \eqref{mid:certificate}. After division by the positive row
factor $W$ and by $2c$, the residual remains uniformly positive.
To bound the derivative coefficient, the verifier uses
$r|\tau|/(Pc)\le S\max_{R,S}|\tau/c|/(49/5)<1/8$.
It also checks the fifty contact rows with the same
normalization. The largest upper bound over all 1,098 input
records is
$2518273448350/25008122616827<.101<1/8$; upper bands are
counted once, with every weight and correlation corner included.
\end{proof}

\section{Completing the endpoint comparison}\label{sec:endpoint}\label{sec:finish}
We complete the remaining joint estimate, assemble the parameter cover,
and apply the minimum principle to obtain a gap bound.

\subsection{A joint fourth-moment and characteristic-function bound}

Write
$e(x)=(g(x)+g(-x))/2$, $o=g-e$, $m=\E e^2$,
$L=\sum_i a_iX_i$, and $s_4=\sum_i a_i^4$.
Partition the allowed values into closed cells
\[
 b_0\le\beta\le B,\quad A\le w\le H_0,\quad
 P_4\le s_4\le R_4,
\]
and use the certified upper bound $m\le M$ for each cell.
Let $\Phi(z)=\E\cos(zL)=\prod_i\cos(za_i)$.

When $\Phi(z)<0$, an odd number $k$ of the first factors are negative.
The checked conditions $zB<3\pi/2$ and
$49(\pi/(2z))^2>H_0$ imply $k\le47$.
For $m_k=\E|X_1+\cdots+X_k|/k$, oddness gives
\[
 \sum_{i\le k}a_i=\E o(X_1+\cdots+X_k)\le k m_k-m.
\]
Using $\log|\cos t|\le-\operatorname{dist}(t,\pi\mathbb Z)^2/2$
therefore yields
\begin{equation}\label{newe:cosine1}
 \log|\Phi(z)|\le-z^2w/2+\pi z(km_k-m)-k\pi^2/2.
\end{equation}
A second bound uses the concavity of
$J(t)=\log(-\cos t)+t^2/2$ on the negative lobe. Its second
derivative is $-\tan^2t$. If $T$ is a positive-slope tangent to $J$
and
\[
 Y=\min\{B,\sqrt{H_0/k},(R_4/k)^{1/4},
                  m_k-2\underline d_k/k\},
\]
then Jensen's inequality on the negative factors and
$\log\cos t\le-t^2/2-t^4/12$ on the positive lobe give
\begin{equation}\label{newe:cosine2}
 \log|\Phi(z)|\le-z^2w/2+kT(zY)
                    -z^4(P_4-kB^4)_+/12.
\end{equation}
Splitting off the largest coefficient gives the additional version
used by the verifier. The shifted-head bounds and admissible cases are listed in \code{QSTAR_06/q06/strong/PROOF.md}.

In each case choose one affine upper bound from
\eqref{newe:cosine1}--\eqref{newe:cosine2} on the whole rectangle
$[A,H_0]\times[0,M]$, or choose the constant bound $1$ for the
product magnitude. Convexity of the exponential bounds the product
by the bilinear interpolation of its four corner bounds.
At each corner take the maximum of zero and the bounds over feasible cases.
The same four interpolation weights must be used for every frequency
and for the mass term.

More explicitly, if $[l,h]$ is the outer weight interval, set
$v=L^2$ and $C(v)=(l+h)v-lh$. For free
$\lambda_0,\lambda_1,\eta$ and nonnegative $\alpha,\mu_z$, consider
\begin{equation}\label{newe:joint}
 \lambda_0\frac{h-v}{h-l}+\lambda_1\frac{v-l}{h-l}
 +\alpha\frac{v^2-3C(v)}2-\sum_z\mu_z\cos(zL)+\eta e^2.
\end{equation}
Since $\E v^2=3w^2-2s_4$ and $w^2\le C(w)$, the third term has
mean at most $-\alpha P_4$. The other affine terms and the cosine
bounds use the common four weights. A nonpositive upper bound at
all four corners thus proves nonpositive mean throughout the cell.
This supplies one admissible joint term for Lemma~\ref{ana:duality}.
In all forty-one tests, the multiplier of the optional term involving
$F^2-r^2F\partial_{r^2}F$ is zero.

\subsection{Cover of the parameter domain}
\begin{proposition}[Finite differential separation, computer-assisted]
\label{newe:cover}\label{lem:cover}\label{ana:differential-separation}
For every $\eta>0$ there is $\varepsilon(\eta)>0$, independent of
dimension, such that every increasing shifted balanced indicator
satisfying $d(f,\mathcal D\cup\mathcal H)\ge\eta$ obeys
\begin{equation}\label{newc:certmargin}
 G_P(r,f)+\tfrac18|\partial_rG_P(r,f)|\ge\varepsilon(\eta)
 \qquad(.14\le r\le.92).
\end{equation}
\end{proposition}
\begin{proof}
Start with Proposition~\ref{str:local}. On each
remaining closed correlation and singleton rectangle, combine the
order-$P$ local annuli and then apply the structural support bounds
of Section~\ref{str:support}. A failed lower bound on distance gives
its local comparison. A support bound excludes the coefficient cell
or tightens its weight bound, independently of gap and derivative
signs. The remaining cells therefore satisfy all hypotheses of their
respective certificates.

All support normalizations and conditional lower-weight premises
are those of Section~\ref{str:support}. In particular the
lower bound on the shifted-section radius follows from the
weight endpoint specified by the certificate, independently of its conclusion.

The cover consists of 948 closed boxes: 72 section/contact boxes,
five upper-correlation boxes, 178 two-section boxes,
294 four-state boxes using the preceding tests, 41 with
\eqref{newe:joint}, and 358 signed boxes. Their inequalities are
Propositions~\ref{sl:prop} and \ref{mid:cert}, including their stated
reference-distance premises. All order-dependent powers enclose
$P$ itself. The exact domains and ceilings are in
\code{q06/cover.json}.

Partition the singleton axis at every box endpoint and support-bound
breakpoint. On each resulting closed interval and each unit correlation
interval, retain the valid upper bound on the weight. A weight cell is marked
only when a row contains the whole closed product. The required
volume is $163\,487\,250$ unit cells, with uncovered volume zero.
The interval-union check and the independent reconstruction from
source annuli, support implications and integer bit masks agree.
Their implementations are \code{q06/coverage6.py},
\code{independent.py}, and \code{crosscheck/side.py}.
The independent reconstruction starts its radii at zero; it does
not assume the localized radii it is meant to prove.

Each certificate has a uniform positive residual after all spectral
and approximation allowances. Section~\ref{sl:section} explains why
quadratic elimination and compactified rays preserve that residual.
The finitely many local and higher-order pointwise comparisons have uniform margins
away from $\mathcal D\cup\mathcal H$ by Section~\ref{str:balls}.
All normalized derivative
coefficients have modulus below $1/8$. Lemma~\ref{ana:decision-separation} therefore gives
\eqref{newc:certmargin}.
\end{proof}

\begin{corollary}[Separation of sorted indicators]\label{newc:sorted}
For every $\eta>0$ there is $\eta_{\rm sort}(\eta)>0$, independent
of dimension, such that
\[
 r\in[.14,.92],\quad d(f,\mathcal D\cup\mathcal H)\ge\eta
 \quad\Longrightarrow\quad G_P(r,f)\ge\eta_{\rm sort}(\eta)
\]
for every increasing shifted balanced indicator.
\end{corollary}
\begin{proof}
Let $c(r)>0$ be the coefficient of $G_2$ in \eqref{eq:raw} with
intermediate order $P$ and upper order $10$. It is continuous on
$K=[.14,.92]$. At either endpoint of $K$, Lemma~\ref{str:outer}
and \eqref{eq:parseval} give
\[
 G_P\ge c(r)G_2\ge
 \frac{c(r)r^2(1-r^2)}8\,d(f,\mathcal D)
 \ge c_\partial\eta,
 \quad
 c_\partial=\min_{r\in\partial K}
 \frac{c(r)r^2(1-r^2)}8>0.
\]
For this fixed function, a minimum of the gap on the interval is
attained either at an endpoint or where its derivative vanishes.
Apply \eqref{ana:minimum-bound} with
$\eta_{\rm sort}(\eta)=\min\{c_\partial\eta,\varepsilon(\eta)\}$.
\end{proof}

\begin{proof}[The endpoint and sharpness in Theorem~\ref{thm:threshold}]
Corollary~\ref{newc:sorted} proves positivity on $K$ for every
sorted indicator outside $\mathcal D\cup\mathcal H$.
For the references, nonnegativity and the unique majority contact
are given by Lemma~\ref{lem:majority}. Outside $K$, use the
order-ten outer comparisons and interpolation. Sorting and the
vertex reduction therefore give $G_P\ge0$ on the entire balanced
slice, in every dimension. Interpolation with $G_2$
gives all orders in $[2,P)$, strictly for nondictator indicators at
interior correlation. At the contact $G_P(r_3,H)=0$ and
$G_2(r_3,H)>0$; applying \eqref{eq:raw} with intermediate order
$P$ and any larger order $s$ gives $G_s(r_3,H)<0$.
Thus $p_*=P$, also in each dimension $n\ge3$ by appending unused
coordinates.

At an interior correlation, equality and Lemma~\ref{lem:minima}
make the input an indicator
and every sort a coordinate symmetry or identity. Reversing the
sorts gives exactly the signed permutations of the sorted
reference families, with the majority case occurring only at $r_3$.
In dimensions one
and two the other balanced indicator vertices are parities, whose
moments use $r^2<r$; their thresholds are infinite. At $r=0$ all
balanced inputs tie, and at $r=1$ equality characterizes indicators.
This establishes the endpoint result without the order-one or
lower-order comparisons.
\end{proof}

\section{Quantitative stability below the critical order}
\label{sec:newquant}

We transfer the quadratic gap to intermediate powers to obtain an
explicit bound in terms of dictator distance.

Put $P=p_3$. For balanced $0\le f\le1$, write $g=2f-1$,
$a_i=\E[gX_i]$, $\beta=\max_i|a_i|$ and $w=\sum_i a_i^2$.
Minimizing over signed coordinates gives the distance; Parseval and
$\E g^2\le1$ give the quadratic estimate:
\begin{align}
 2d_1(f,\mathcal D)&=1-\beta,\label{newq:distance}\\
 4G_2(r,f)&=r^2-\|T_rg\|_2^2
       \ge r^2(1-r^2)(1-w).\label{newq:quadratic}
\end{align}
We use $G_P\ge0$ and the positive coefficients of Lemma~\ref{lem:contact}.

\begin{proposition}[First-level estimate]\label{newq:firstlevel}
For every $g:\{-1,1\}^n\to[-1,1]$,
\begin{equation}\label{newq:fkn}
 w<\frac2\pi+\frac{\beta^2}{2},\qquad
 1-w\ge\left(1-\frac2\pi\right)(1-\beta).
\end{equation}
The second inequality has equality exactly for $g=\pm X_i$;
its coefficient is optimal even among balanced signs.
\end{proposition}
\begin{proof}
We use the Rademacher inequality with bounded coefficients
\begin{equation}\label{newq:radbound}
 \E\left|\sum_i d_iX_i\right|\le N m(N),\qquad
 |d_i|\le1,\quad N=\sum_i d_i^2>0,\quad
 m(t)=\frac{\Gamma(t/2)}{\sqrt\pi\,\Gamma((t+1)/2)}.
\end{equation}
This is Lemma~\ref{lem:capped-rademacher}, proved in
Appendix~\ref{sec:capped-rademacher} by a majorant of $|x|$
with contact at the odd integers and a comparison at paired frequencies.

If $\beta>0$, apply \eqref{newq:radbound} to $d_i=a_i/\beta$.
For $L=\sum_i a_iX_i$ and $N=w/\beta^2\ge1$ this gives
$w=\E[gL]\le\E|L|\le\beta N m(N)$, hence $\beta\le m(N)$.
The gamma recurrence implies $m(t+2)=tm(t)/(t+1)$, so
\[
 h(t):=(t-\tfrac12)m(t)^2,\qquad
 h(t+2)-h(t)=\frac{m(t)^2}{2(t+1)^2}>0,\qquad
 \lim_{t\to\infty}h(t)=\frac2\pi
\]
by Stirling's formula. Thus $w-\beta^2/2\le h(N)<2/\pi$.
For $\beta\le1/2$, the linear bound follows from
$\beta^2/2\le\beta/4<(1-2/\pi)\beta$; the case $\beta=0$ is
immediate. For $\beta>1/2$, orient a largest coefficient positively
and write $L=\beta X_1+V$. Since
$\max(\beta,t)\le\beta+t^2/(4\beta)$ for $t\ge0$,
\[
 w\le\E\max(\beta,|V|)
 \le\beta+\frac{w-\beta^2}{4\beta},\qquad
 1-w\ge(1-\beta)\frac{3\beta-1}{4\beta-1}
       \ge\frac{1-\beta}{2}.
\]
Equality in the claimed linear bound therefore requires $\beta=1$,
equivalently $g=\pm X_i$. For majority on $2j+1$ signs,
$\beta=\binom{2j}{j}4^{-j}\to0$ and $w=(2j+1)\beta^2\to2/\pi$,
so $(1-w)/(1-\beta)\to1-2/\pi$.
\end{proof}

For bounded balanced inputs, \eqref{newq:quadratic} and
\eqref{newq:fkn} in particular give
\begin{equation}\label{newq:bounded-quadratic}
 G_2(r,f)\ge\frac{1-2/\pi}{2}r^2(1-r^2)d_1(f,\mathcal D)
          \ge\frac18r^2(1-r^2)d_1(f,\mathcal D).
\end{equation}

We next bound the interpolation coefficient. Let $c_{s,A}(r)$ be the coefficient of $G_2$
in \eqref{eq:raw}
for $A>2$, $2<s<A$, and $0<r<1$, with $c_{2,A}=1$.
Write $S=A-2$, $\sigma=s-2$, $a=(1-r)/2$, $b=(1+r)/2$,
$I_t=\int_a^b x^t\,dx$, and $\mu_t=I_{t+1}/I_t$.
For lower order two, the coefficient measures of
Proposition~\ref{ip:coefficient-measures} take the following form.
Put
\[
 C_S=\int_0^a t^S(\mu_S-t)\,dt>0,\qquad
 \omega_S(x)=\frac{\mu_S}{S+1}-\frac{x}{S+2}-C_Sx^{-S-1}.
\]
Then
\[
 x^{S+1}\omega_S(x)=\int_a^x t^S(\mu_S-t)\,dt,
\]
so $\omega_S$ vanishes at $a,b$, is positive inside, and
$\omega_S''=-C_S(S+1)(S+2)x^{-S-3}<0$.
The two moment equations and integration by parts give
\[
 c_{s,A}=\frac{s(s-1)}2
       \frac{I_\sigma(\mu_S-\mu_\sigma)}
            {I_0(\mu_S-\mu_0)},\qquad
 I_t(\mu_S-\mu_t)=(S-t)\int_a^b x^t\omega_S(x)\,dx.
\]
Consequently, with normalized expectation under $\omega_S$,
\begin{equation}\label{newq:coefficientexpectation}
 \frac{c_{s,A}}{A-s}
 =\frac{(\sigma+1)(\sigma+2)}{2S}\E_{\omega_S}x^\sigma.
\end{equation}
The coefficient is thus a power moment of a positive concave density.
We next control its dependence on both orders.

\begin{lemma}[Unimodality of normalized Mellin moments]
\label{ip:mellin-endpoint}
Let $0<a<b<1$, and let $\omega\in C^2([a,b])$ be concave,
positive on $(a,b)$, and zero at $a,b$. The function
\[
 B(\nu)=\nu(\nu+1)\int_a^b x^{\nu-1}\omega(x)\,dx
\]
is strictly increasing up to a unique maximum on $(0,\infty)$
and strictly decreasing thereafter. In particular, its minimum
on every compact subinterval is attained at an endpoint.
\end{lemma}
\begin{proof}
Twice integrating by parts gives
\[
 B(\nu)=\omega'(a)a^{\nu+1}-\omega'(b)b^{\nu+1}
                  +\int_a^b x^{\nu+1}\omega''(x)\,dx.
\]
For $h(\nu)=B'(\nu)/b^{\nu+1}$,
\[
 (b/a)^{\nu+1}h'(\nu)
 =\omega'(a)\log a\log(a/b)
 +\int_a^b(x/a)^{\nu+1}\omega''(x)\log x\log(x/b)\,dx.
\]
The right side is strictly decreasing in $\nu$: concavity and
positivity with zero boundary values force $\omega''<0$ on
some interior interval. Thus $h'$ changes sign at most once,
from positive to negative. Moreover,
\[
 h(0)=b^{-1}\int_a^b\frac{\omega(x)}x\,dx>0,\qquad
 \lim_{\nu\to\infty}h(\nu)=-\omega'(b)\log b<0.
\]
The limit follows from the integrated formula by dominated
convergence, and concavity gives $\omega'(b)<0$.
Hence $h$ has exactly one zero, crossing from positive to
negative. Since $B'$ has the sign of $h$, the conclusion follows.
\end{proof}

\begin{proposition}[Monotonicity in the upper order]
\label{ip:upper-order-monotonicity}
For fixed $s\ge2$ and $0<r<1$, the quantity
$(A-2)c_{s,A}(r)/(A-s)$ is nonincreasing in $A>s$,
strictly so if $s>2$.
\end{proposition}
\begin{proof}
We compare density ratios. The density $\omega_S$ solves
$-\omega_S''=C_S(S+1)(S+2)x^{-S-3}$ with zero boundary values.
The Dirichlet Green kernel
\[
 \mathcal K(x,t)=
 \frac{(\min(x,t)-a)(b-\max(x,t))}{b-a}
\]
therefore represents $\omega_S$, up to a positive scalar, as
$\int_a^b\mathcal K(x,t)t^{-S-3}\,dt$.
For $x_1<x_2$, the ratio
$\mathcal K(x_2,t)/\mathcal K(x_1,t)$ is constant for
$t\le x_1$, increases strictly on $(x_1,x_2)$ as
\[
 \frac{b-x_2}{x_1-a}\frac{t-a}{b-t},
\]
and is constant for $t\ge x_2$.

For $S_2>S_1$, the ratio $\omega_{S_2}(x)/\omega_{S_1}(x)$
is, up to a positive scalar, the expectation of the decreasing
function $t^{-(S_2-S_1)}$ under density proportional to
$\mathcal K(x,t)t^{-S_1-3}$. The preceding increasing density
ratio and the covariance identity show that this expectation
decreases strictly with $x$. Applying the same identity to the
normalized $\omega$ densities yields
$\E_{\omega_{S_2}}x^\sigma\le\E_{\omega_{S_1}}x^\sigma$ for
$\sigma\ge0$, strictly for $\sigma>0$.
Now use \eqref{newq:coefficientexpectation}.
\end{proof}

These two results reduce the uniform bound to an endpoint estimate.

\begin{lemma}[Interpolation coefficients]\label{newq:refined}
For $0<r<1$, $157/20\le S=A-2\le8$, and $2\le s<A$,
\begin{equation}\label{ip:uniform-bound}
 \frac{c_{s,A}(r)}{A-s}>
 K(S):=\frac{(S+1)(S+2)-27/160}{S\,2^{S+1}}.
\end{equation}
In particular,
\begin{align}
 \frac{c_{s,P}(r)}{P-s}&>C_0:=\frac{477}{20000}
       &&(2\le s<P),\label{newq:refinedcoefficient}\\
 c_{s,10}(r)&>\frac{14373}{655360}(10-s)>
                    \frac{10-s}{46}
       &&(2\le s<10).\label{newq:upperten}
\end{align}
For every upper order $2<A\le10$ one also has
\begin{equation}\label{ip:all-upper-orders}
 c_{s,A}(r)>
 \frac{14373}{81920}\frac{A-s}{A-2}>
 \frac{A-s}{46}\qquad(2\le s<A).
\end{equation}
\end{lemma}
\begin{proof}
Apply Lemma~\ref{ip:mellin-endpoint} with $\nu=\sigma+1$ in
\eqref{newq:coefficientexpectation}. The minimum over
$0\le\sigma\le S$ occurs at an endpoint.
At $\sigma=0$ the ratio is $1/S$; we bound its limiting value
at $\sigma=S$ next.

Write $u=r^2$, $M=S+1$, and
\[
 \Delta_t=\frac{(1+r)^t-(1-r)^t}{2tr},\qquad
 D=\Delta_{M+1}-\Delta_M.
\]
Differentiating the preceding moment formula at $\sigma=S$
gives the limiting ratio
\begin{equation}\label{newq:limitingratio}
 R_A(r)=\frac{N}{2^{S+1}D},\qquad
 N=\Delta_{S+1}\Delta_{S+2}
       -(1-u)^{S+1}\frac{\operatorname{artanh}r}{r}.
\end{equation}
Here
\[
 D=\frac1{2r}\int_{-r}^r x(1+x)^S\,dx
 \ge\frac{S u}{3},
\]
because $(1+x)^S-(1-x)^S\ge2Sx$ for $0\le x\le1$ and $S\ge2$.

Define
\[
 P_v(u)=\sum_{j=0}^3\binom v{2j}\frac{u^j}{2j+1},\qquad
 D_4(u)=\sum_{j=1}^4\binom S{2j-1}\frac{u^j}{2j+1},
\]
and
\[
 T_4(u)=\sum_{j=0}^4(-1)^j
       \left(\binom Sj+\frac23\binom S{j-1}\right)u^j,
 \qquad \binom S{-1}=0.
\]
Taylor's formula, using the positive eighth derivative of
$(1+x)^v$, gives $\Delta_{v+1}>P_v>0$ for
$v=S,S+1$. Since $7<S\le8$, every odd binomial coefficient
$\binom Sj$ with $j\ge9$ is nonpositive, so $D\le D_4$.
Finally,
\[
 (1-u)\frac{\operatorname{artanh}r}{r}
 =1-\sum_{j\ge1}\frac{2u^j}{(2j-1)(2j+1)}
 \le1-\frac{2u}{3}.
\]
The function $(1-u)^S(1-2u/3)
=\frac13(1-u)^S+\frac23(1-u)^{S+1}$ has negative fifth
derivative. Its fourth Taylor polynomial is $T_4$, whence
$N>P_SP_{S+1}-T_4$.

Set $L=(S+1)(S+2)/S$. The polynomial
$P_SP_{S+1}-T_4-LD_4$ has zero constant and linear coefficients.
Its quadratic and cubic coefficients are
\[
 \begin{aligned}
 A_2(S)&=\frac{S^4-6S^3-25S^2-18S-12}{90},\\
 A_3(S)&=\frac{(S-1)
 (5S^5-14S^4+41S^3+264S^2+108S+144)}{2520}.
 \end{aligned}
\]
Both increase on $S\ge7$. For $A_2$ this follows from
$90A_2'\ge10S^2-50S-18>0$; for $A_3$, write
$5S^5-14S^4=S^4(5S-14)$. Direct evaluation at $S=157/20$ gives
$A_2>-9$ and $A_3>360$.
The fourth coefficient is
\[
 A_4(S)=\frac{(S-2)(S-1)}{907200}
 \bigl(103S^6-555S^5+355S^4+555S^3
       -31778S^2+4680S-14400\bigr)>0.
\]
Indeed, for $S\ge7$,
$S^5(103S-555)-31778S^2
\ge S^2(166S^3-31778)>0$ and all remaining displayed terms
have positive sum. The fifth and sixth coefficients are positive
because they come only from the product $P_SP_{S+1}$.
It follows that
\[
 N-LD>u^2(-9+360u)
 \ge-\frac{9u}{160}
 \ge-\frac{27D}{160S}.
\]
Together with \eqref{newq:limitingratio}, this proves
$R_A(r)>K(S)$. Also $1/S>K(S)$, since
$(S+1)(S+2)\le90<2^{S+1}$ on the stated interval.
The order-endpoint reduction now proves
\eqref{ip:uniform-bound}.

\paragraph{Endpoint constants.}
For $S=P-2$ we use
$78613/10000<S<39307/5000$.
The estimate $2^{S+1}<11628/25=465.12$ needs only elementary
series bounds: $\log2>6931/10000$, and, for
$y=(693/5000)(6931/10000)$,
\[
 e^y>1+y+\frac{y^2}{2}+\frac{y^3}{6}
     >\frac{3200}{2907}.
\]
Indeed $S+1<9-693/5000$, so $2^{S+1}<512e^{-y}<11628/25$.
Consequently
\[
 K(S)>
 \frac{(78613/10000+1)(78613/10000+2)-27/160}
      {(39307/5000)(11628/25)}
 =\frac{969057641}{40627715200}
 >\frac{477}{20000}.
\]
At $S=8$, the exact value is
$K(8)=14373/655360>1/46$.
This proves \eqref{newq:refinedcoefficient} and \eqref{newq:upperten}.

Finally, Proposition~\ref{ip:upper-order-monotonicity} gives
\[
 (A-2)\frac{c_{s,A}}{A-s}
 \ge8\frac{c_{s,10}}{10-s}
 >8\,\frac{14373}{655360}
 \qquad(2\le s<A\le10).
\]
Since $A-2\le8$, this proves \eqref{ip:all-upper-orders}.
\end{proof}

To use these scalar coefficient bounds in a deficit inequality, the
deficit multiplying the coefficient must be nonnegative. The quadratic
comparison supplies this condition on the cube.

\begin{proof}[Proof of Theorem~\ref{thm:quantitative}]
For $2\le s<P$ and $0<r<1$, \eqref{eq:raw}, $G_P\ge0$,
\eqref{newq:distance}--\eqref{newq:quadratic}, and the two estimates above give
\[
 G_s\ge c_{s,P}G_2
 \ge\frac{C_0(1-2/\pi)}2(P-s)r^2(1-r^2)d_1(f,\mathcal D)
 \ge\frac{P-s}{231}r^2(1-r^2)d_1(f,\mathcal D).
\]
Indeed $\pi>3.14$ gives $C_0(1-2/\pi)/2>
27189/6280000>1/231$.
The argument applies to bounded $f$ using only
$0\le T_rf\le1$ and $\E T_rf=1/2$.
At $s=P$ use the endpoint comparison; at $r=0$ the gap is zero,
and at $r=1$ it is $1/2-\E f^s\ge0$.

Finally $d_1(H,\mathcal D)=1/4$ for three-bit majority.
By \eqref{newe:derivatives}, $G_s(r_3,H)\sim A_*(P-s)$ as
$s\uparrow P$, where $A_*=-\left.\partial_tG_t(r_3,H)\right|_{t=P}>0$.
Its four noisy values also give, for fixed
$2\le s<P$,
\[
 G_s(r,H)\sim\frac{s(s-1)}{2^{s+3}}r^2\quad(r\downarrow0),\qquad
 G_s(r,H)\sim\frac{s}{8}(1-r)\quad(r\uparrow1).
\]
These examples prove the three claimed orders of vanishing.
\end{proof}
\subsection{Completion of the order range}\label{sec:order-completion}

To reach the entropy endpoint and powers between one and two, we first
need the following ninth-order estimate.

\begin{proposition}[Ninth-order consequence]\label{prop:nine}
For every balanced indicator,
$G_9(r,f)\ge r^2(1-r)\delta/400$.
\end{proposition}
\begin{proof}
At order nine, Theorem~\ref{thm:quantitative} gives
$G_9\ge(P-9)r^2(1-r^2)\delta/231$.
Since $P-9>4/5$ and $4/(5\cdot231)>1/400$, the assertion follows.
\end{proof}

\begin{proof}[Completion of Theorems~\ref{thm:main} and \ref{thm:threshold}]
Appendix~\ref{sec:shannon}, using the ninth-order comparison for
$1-f$, proves $\mathcal G_1\ge r^2(1-r)\delta/100$.
For $1<s<2$, Lemma~\ref{lem:contact} with $h=1$, $A=2$ gives
the comparison and strictness for nondictators at interior correlation.
All higher orders and their equality cases were proved above;
direct substitution gives both correlation endpoints for indicators.
\end{proof}

\begin{corollary}[The balanced slice]\label{cor:slice}\label{prop:intermediate}
The comparisons above, together with their lower bounds proportional
to dictator distance, extend to
$0\le f\le1$ of mean $1/2$, with
$\delta=\min_d\E|f-d|$. At $r=1$ equality holds precisely for
indicators, and at interior correlation the equality cases are those
already specified.
\end{corollary}
\begin{proof}
Strict convexity and the vertex argument give the qualitative
statements. To preserve distance in a quantitative bound, first
suppose $2^kf$ is integer-valued. Form a uniform integer
$J\in\{0,\ldots,2^k-1\}$ from the products of $k$ disjoint pairs
of additional signs and put $F(x,y)=\1_{\{J(y)<2^kf(x)\}}$.
Then $F$ is balanced, $\E_yF=f$, and the original singleton coefficients
are unchanged. The additional singleton coefficients vanish because those
signs enter only through products of disjoint pairs. Thus $\delta(F)=\delta(f)$.
Averaging $T_rF$ over the additional signs gives $T_rf$, and Jensen
transfers each comparison and each lower bound proportional to this
dictator distance. Balanced dyadic approximations
converging uniformly give the general case by continuity.
\end{proof}

\section{Stability and transition at the critical order}\label{sec:contactstability}

\subsection{A general stability principle}

We study how maximizers change under perturbations of the objective
function, starting with a quantitative stability estimate.

For $\psi\in C^2([0,1])$, write
\[
 J_\psi(r,f)=\E\psi(T_rf),\qquad
 \mathcal B_n=\{f:\{-1,1\}^n\longrightarrow[0,1]:\E f=1/2\}.
\]
Start with a fixed finite list of balanced indicators and include
all their embeddings and signed coordinate permutations. Let
$\mathcal R_n$ be the resulting nonempty reference family in each
dimension under consideration. Write $d(f,R)=\E|f-R|$,
$d(f,\mathcal R_n)=\min_R d(f,R)$, and
$U_\psi(r)=\max_R J_\psi(r,R)$.
Fix $K=[r_-,r_+]\Subset(0,1)$.  Markov contraction gives
\begin{equation}\label{newc:lipschitz}
 |J_\psi(r,f)-J_\psi(r,h)|
       \le\|\psi'\|_\infty\E|f-h|\qquad(0\le f,h\le1).
\end{equation}

\begin{lemma}[Local variation]\label{newc:local}
Let $R$ be a balanced indicator, $\|\psi''\|_\infty\le M$, and
\[
 V_{\psi,R,r}=T_r\psi'(T_rR),\qquad
 \min_{R=1}V_{\psi,R,r}-\max_{R=0}V_{\psi,R,r}\ge\lambda>0.
\]
For $f\in\mathcal B_n$, $\delta=d(f,R)$, and
$\zeta=2/(1+r_+^2)>1$, one has
\begin{align}
 J_\psi(r,R)-J_\psi(r,f)
 &=\E[V_{\psi,R,r}(R-f)]+E,
 &|E|&\le\tfrac12M\delta^\zeta,\label{newc:variation}\\
 J_\psi(r,R)-J_\psi(r,f)
 &\ge\tfrac12\lambda\delta-\tfrac12M\delta^\zeta.
 \label{newc:localbound}
\end{align}
In particular, the reference is a strict local maximizer with a
linear loss in $\delta$, uniformly when $M$ and $\lambda$ are uniform.
\end{lemma}
\begin{proof}
Taylor's formula and self-adjointness give the first identity.
To bound the remainder, hypercontractivity, $|f-R|\le1$, and
$r\le r_+$ give
\[
 \|T_r(f-R)\|_2^2
 \le\|f-R\|_{1+r^2}^2
 \le\delta^{2/(1+r^2)}\le\delta^\zeta.
\]
Since both $f$ and $R$ are balanced, the addition and deletion
masses are $\delta/2$.  Thus the linear term is at least
$\lambda\delta/2$.
\end{proof}

\begin{theorem}[Quantitative stability for a finite reference family]
\label{newc:profile-principle}
Let $\phi\in C^2([0,1])$ and suppose the following two conditions
hold uniformly over all dimensions, $r\in K$, and $f\in\mathcal B_n$.
\begin{enumerate}
\item For every $R\in\mathcal R_n$, the first variation has a positive gap:
\begin{equation}\label{newc:gradient-gap}
 \min_{R=1}T_r\phi'(T_rR)
 -\max_{R=0}T_r\phi'(T_rR)\ge\lambda>0.
\end{equation}
\item For every $\delta>0$ there is $\eta_\delta>0$ such that
\begin{equation}\label{newc:baseline-separation}
 d(f,\mathcal R_n)\ge\delta
 \quad\Longrightarrow\quad
 U_\phi(r)-J_\phi(r,f)\ge\eta_\delta.
\end{equation}
\end{enumerate}
There exist $\varepsilon,c,C>0$ such that whenever
$\psi\in C^2([0,1])$ and $\|\psi''-\phi''\|_\infty\le\varepsilon$,
\begin{equation}\label{newc:profile-coercivity}
 c\,\mathfrak d_\psi(r,f)
 \le U_\psi(r)-J_\psi(r,f)
 \le C\,\mathfrak d_\psi(r,f),
\end{equation}
where
\[
 \mathfrak d_\psi(r,f)=
 \min_{R\in\mathcal R_n}
 \{d(f,R)+U_\psi(r)-J_\psi(r,R)\}.
\]
This quantity combines distance to a reference function with its deficit
relative to the best reference function. Consequently the maximizers are
exactly the references attaining $U_\psi(r)$. The objective functions
are considered modulo affine functions; no convexity assumption on
$\psi$ is needed.
\end{theorem}
\begin{proof}
Subtract from $\psi$ the affine discrepancy
$\psi(0)-\phi(0)+x(\psi'(0)-\phi'(0))$.
All differences between balanced objectives are unchanged.
For the normalized objective, integration gives
$\|\psi'-\phi'\|_\infty\le\varepsilon$ and
$\|\psi-\phi\|_\infty\le\varepsilon/2$.
Put $M=\|\phi''\|_\infty+1$ and take
$\varepsilon\le\min\{1,\lambda/4\}$.  Markov contraction gives
\[
 \|T_r\psi'(T_rR)-T_r\phi'(T_rR)\|_\infty\le\varepsilon,
\]
so the gradient gap for $\psi$ is at least $\lambda/2$.
Set
\[
 \delta_0=\min\left\{\tfrac14,
       \left(\frac{\lambda}{4M}\right)^{1/(\zeta-1)}\right\}.
\]
Lemma~\ref{newc:local} gives
$J_\psi(r,R)-J_\psi(r,f)\ge(\lambda/8)d(f,R)$
when $d(f,R)\le\delta_0$.  For such an $R$,
\[
 U_\psi-J_\psi(f)
 \ge U_\psi-J_\psi(R)+(\lambda/8)d(f,R)
 \ge\min\{1,\lambda/8\}\,\mathfrak d_\psi.
\]
If no reference is that close, put $\eta=\eta_{\delta_0}$ and
further require $\varepsilon\le\eta/2$.  The reference maximum and
the objective each change by at most $\varepsilon/2$, whence
$U_\psi-J_\psi(f)\ge\eta/2$.  On the other hand,
\[
 \mathfrak d_\psi\le1+2(\|\phi\|_\infty+1),
\]
This gives the lower bound away from the references.
Finally, \eqref{newc:lipschitz} and the affine normalization give
the upper bound after minimizing over references, with
$C=\max\{1,\|\phi'\|_\infty+1\}$.
\end{proof}

\subsection{From sorted indicators to balanced inputs}

We verify the stability hypotheses for dictators and three-bit
majorities, then extend the separation estimate from sorted
indicators to all balanced inputs.

Put $P=p_3$, $K=[.14,.92]$, and
$\mathcal R_n=\mathcal D_n\cup\mathcal H_n$.
For the power function $x^s$, $2\le s\le10$, the first variation
$sT_r[(T_rR)^{s-1}]$ is symmetric and strictly increasing in the
one or three coordinates on which the reference depends. Its smallest value on $R=1$
therefore exceeds its largest value on $R=0$.  Compactness of
$[2,10]\times K$ gives a uniform positive gap in the first variation.  By
Lemma~\ref{newc:local}, there are $c_0,\delta_0>0$ such that
\begin{equation}\label{newc:power-local}
 G_s(r,f)\ge G_s(r,R)+c_0d(f,R)
 \qquad(d(f,R)\le\delta_0, r\in K, 2\le s\le10).
\end{equation}

\begin{proposition}[Quantitative transfer of separation]
\label{newc:separation}
For each $t>0$, let $\eta_{\rm sort}(t)>0$ be a lower bound for
$G_P(r,f)$ over increasing shifted balanced indicators satisfying
$r\in K$ and $d(f,\mathcal R_n)\ge t$.  Such bounds exist by
Corollary~\ref{newc:sorted}.  Set
\[
 c_{\rm sort}=P(.14)^P/4,
\]
and, for $\delta>0$, define
\begin{align*}
 \tau&=\tfrac14\min\{\delta,\delta_0\},\\
 \eta_{\rm ind}(\delta)
 &=\min\{\eta_{\rm sort}(\tau),c_0\tau,c_{\rm sort}\tau^{25}\},\\
 \eta_{\rm bal}(\delta)
 &=\min\{\eta_{\rm ind}(\delta/2),
                (\delta(.14)^3/2)^P\}.
\end{align*}
Every balanced indicator at distance at least $\delta$ from
$\mathcal R_n$ has gap at least $\eta_{\rm ind}(\delta)$.
Every $f\in\mathcal B_n$ at that distance has gap at least
$\eta_{\rm bal}(\delta)$.
\end{proposition}
\begin{proof}
For indicators, consider a sort in one coordinate or a shift in two
coordinates as in Lemma~\ref{lem:minima}, with $k=1$ or $2$
affected coordinates. If $h$
is the difference of the two relevant sections, put
$U=T_rh_+$, $V=T_rh_-$, and $\mu_\pm=\E h_\pm$.
The affected noisy values change from $t+rU,t+rV$ to
$t,t+r(U+V)$, with a common $t\ge0$.  Integrating the superadditive
derivative $Px^{P-1}$ and then using \eqref{newc:mixedpower}
gives a moment gain at least
\begin{align}
 2^{-k}Pr^P\E[U^{P-1}V]
 &\ge 2^{-k}Pr^P
 \mu_+^{63/5}\mu_-^{12}\notag\\
 &\ge c_{\rm sort}\min(\mu_+,\mu_-)^{25}.
 \label{newc:sortloss}
\end{align}
This includes vanishing masses.
After a suitable coordinate reflection or transposition, the step changes
the input on measure $2^{1-k}\min(\mu_+,\mu_-)$.  The reference
family is invariant under those symmetries, so the change in
$d(f,\mathcal R_n)$ is at most that quantity.

All intermediate gaps are nonnegative by
Theorem~\ref{thm:threshold} and at most the initial gap $g$.
Consequently each step changes the reference distance by at most
$(g/c_{\rm sort})^{1/25}$.  Suppose
$g<\eta_{\rm ind}(\delta)$ and the initial distance is at least
$\delta$.  The final sorted distance is less than $\tau$, and every
step changes it by less than $\tau$.  Since the initial distance is
at least $4\tau$, some intermediate distance belongs to $(\tau,2\tau)$.
The local estimate \eqref{newc:power-local}, together with
$G_P(r,R)\ge0$, then gives a gap greater than $c_0\tau$, a contradiction.
The estimate is independent of the length of the sorting chain.

The polytope of bounded balanced inputs is the convex hull of its
balanced indicator vertices. Write $f=\E_I I$. For $x,y\ge0$ and
$P\ge2$,
\[
 x^P-y^P-Py^{P-1}(x-y)\ge|x-y|^P.
\]
Averaging with $x=T_rI$, $y=T_rf$ shows that some balanced indicator
$I$ satisfies
\begin{equation}\label{newc:mixture}
 G_P(r,I)+\|T_r(I-f)\|_P^P\le G_P(r,f)=g.
\end{equation}
Both terms on the left are nonnegative.  If
$g<\eta_{\rm bal}(\delta)$, the indicator conclusion gives a
reference $R$ with $d(I,R)<\delta/2$.  Since $2R-1$ has degree at
most three and $L^2$ norm one,
\begin{align*}
 |d(f,R)-d(I,R)|
 &=|\langle T_r(I-f),T_{1/r}(2R-1)\rangle|\\
 &\le(.14)^{-3}\|T_r(I-f)\|_P
 \le(.14)^{-3}g^{1/P}<\delta/2.
\end{align*}
Here $T_{1/r}$ acts only on the fixed-degree polynomial, and
$P/(P-1)\le2$.  Hence $d(f,\mathcal R_n)<\delta$, proving the claim.
\end{proof}

We next bound the change in the deficit under perturbations of the
objective function, starting with an integral representation.
\begin{lemma}[Integral representation of the deficit]
\label{newc:call-kernel-duality}
Let $D,U$ be $[0,1]$-valued random variables with equal means, and put
\[
 K(t)=\E(D-t)_+-\E(U-t)_+,\qquad
 Q=\E D^2-\E U^2,\qquad N=\int_0^1(-K(t))_+\,dt.
\]
The kernel compares expected excesses above each threshold.
For every $\chi\in C^2([0,1])$,
\begin{equation}\label{newc:call-kernel-identity}
 \E\chi(D)-\E\chi(U)=\int_0^1 K(t)\chi''(t)\,dt,
 \qquad \int_0^1K(t)\,dt=\frac Q2.
\end{equation}
Moreover,
\begin{equation}\label{newc:call-kernel-norm}
 \sup_{\substack{\chi\in C^2([0,1])\\\|\chi''\|_\infty\le1}}
 \bigl|\E\chi(D)-\E\chi(U)\bigr|
 =\int_0^1|K(t)|\,dt=\frac Q2+2N.
\end{equation}
\end{lemma}
\begin{proof}
Use $\chi(x)=\chi(0)+x\chi'(0)+\int_0^1(x-t)_+\chi''(t)\,dt$;
the affine terms cancel. Taking $\chi(x)=x^2/2$ gives the second
identity. The upper bound in \eqref{newc:call-kernel-norm} follows
from $|\chi''|\le1$. For the reverse bound choose
$\chi_\eta''(t)=K(t)/\sqrt{K(t)^2+\eta^2}$ and let
$\eta\downarrow0$. The continuity of $K$ gives a $C^2$ function,
and dominated convergence gives the stated supremum.
\end{proof}

\begin{lemma}[Control of the deficit by the second-moment deficit]
\label{newc:curvature-control}
Let $T$ be a self-adjoint Markov operator whose spectrum on the
mean-zero subspace lies in $[0,r]$, where $0\le r\le1$.
For $0\le f\le1$, put $\mu=\E f$, $U=Tf$, and let
$D=\mu+r(B-\mu)$ with $B$ Bernoulli of mean $\mu$.
Write $Q=\E D^2-\E U^2$. If $\chi\in C^2([0,1])$ and
$m\le\chi''\le M$, then
\begin{equation}\label{newc:signed-curvature}
 (m-M/2)Q\le\E\chi(D)-\E\chi(U)\le(M-m/2)Q.
\end{equation}
In particular,
\begin{equation}\label{newc:curvature-domination}
 \bigl|\E\chi(D)-\E\chi(U)\bigr|
 \le\frac32\|\chi''\|_\infty Q.
\end{equation}
For balanced inputs on the cube, put
$G_\chi(r,f)=(\chi(a)+\chi(b))/2-\E\chi(T_rf)$. Then
$|G_\chi(r,f)|\le(3/2)\|\chi''\|_\infty G_2(r,f)$, uniformly
in dimension and at both correlation endpoints.
\end{lemma}
\begin{proof}
Couple $B$ to the input by $\E[B\mid X]=f(X)$, preserving its
Bernoulli law. With $h=f-\mu$, $v=\mu(1-\mu)$ and
$C=rv-\langle h,Th\rangle$, the spectral hypothesis and
$\|h\|_2^2\le v$ give
\[
 0\le rC\le Q=r^2v-\|Th\|_2^2,\qquad
 \E(U-D)^2=2rC-Q.
\]
The two values of $D$ are $a_\mu=\mu(1-r)$ and $b_\mu=a_\mu+r$.
Since $\chi'(D)$ is affine in $B$ and $\E(U-D)=0$,
\[
 \E[\chi'(D)(U-D)]
 =-\bigl(\chi'(b_\mu)-\chi'(a_\mu)\bigr)C.
\]
The derivative difference lies in $[mr,Mr]$. Taylor's formula
therefore bounds the deficit below by
$(m-M)rC+(M/2)Q$ and above by $(M-m)rC+(m/2)Q$.
Using $rC\le Q$ and $m\le M$ proves
\eqref{newc:signed-curvature}; take $m=-\|\chi''\|_\infty$,
$M=\|\chi''\|_\infty$ for \eqref{newc:curvature-domination}.
Degenerate means and $r=0$ are immediate.
On the cube the nonconstant eigenvalues are $r^{|S|}\in[0,r]$,
and at balance $D$ is the dictator comparison law.
\end{proof}

\begin{proposition}[Sharpness for Markov operators]\label{newc:markov-sharpness}
For each fixed $0<r<1$, the constant $3/2$ in
\eqref{newc:curvature-domination} is optimal in the stated Markov
class, even for balanced indicators. At $r=1$ the sharp constant
is $1/2$; at $r=0$ both gaps vanish.
\end{proposition}
\begin{proof}
Choose $0<\varepsilon<(1-r)/(2(1+r))$ and put
\[
 \alpha=\frac{1-2\varepsilon}{4},\quad
 \beta=\frac{1+2\varepsilon}{4},\quad
 \pi=(\alpha,\beta,\beta,\alpha),\quad
 Y=(-\tfrac12-\varepsilon,-\tfrac12+\varepsilon,
       \tfrac12-\varepsilon,\tfrac12+\varepsilon).
\]
On four points with weights $\pi$, take $f=(0,0,1,1)$ and
$T_{ij}=\pi_j(1+rY_iY_j/v)$, where $v=1/4-\varepsilon^2$.
Since $\E Y=0$ and $\E Y^2=\E[(f-1/2)Y]=v$, the operator is
$T=\Pi+rP_Y$, with $\Pi$ and $P_Y$ the orthogonal projections
onto constants and $\operatorname{span}(Y)$. Its entries are
nonnegative because $r\le\alpha/\beta$. Thus it is Markov,
self-adjoint, and has spectrum $1,r,0,0$. Moreover
\[
 U=Tf=\tfrac12+rY,\qquad
 D\in\{(1-r)/2,(1+r)/2\}\ \text{equiprobably},\qquad
 Q=\E D^2-\E U^2=r^2\varepsilon^2.
\]
Write $K(t)=\E(D-t)_+-\E(U-t)_+$, $a=(1-r)/2$ and $h=r\varepsilon$.
The lower negative piece has zeros at $a-h$ and
$a+(\alpha/\beta)h$, and $K(a)=-\alpha h$; symmetry gives the other.
Thus the two negative pieces are triangles of base
$h(1+\alpha/\beta)$ and height $\alpha h$, so
$\int K_-=(\alpha/\beta)Q/2$.
Lemma~\ref{newc:call-kernel-duality} therefore gives
\[
 \sup_{\substack{\chi\in C^2([0,1])\\\|\chi''\|_\infty\le1}}
 \frac{|\E\chi(D)-\E\chi(U)|}{Q}
 =\frac12+\frac\alpha\beta .
\]
Now $\varepsilon\downarrow0$ proves sharpness at the fixed $r$.
At $r=1$, the Bernoulli comparison dominates every $[0,1]$-valued
law of the same mean in convex order, so $K\ge0$ and
$\int|K|=Q/2$. The function $\chi(x)=x^2/2$ attains this ratio
when $Q>0$, for example with $T=\Pi$ and a balanced indicator.
At $r=0$, the spectral hypothesis gives $U=D=\E f$.
\end{proof}

\begin{corollary}[Explicit perturbation bounds below the critical order]
\label{newc:subcritical-profiles}
Let $2\le s<P$. If $\psi\in C^2([0,1])$ satisfies
\[
 \|\psi''-s(s-1)x^{s-2}\|_\infty
       \le\frac{159}{20000}(P-s),
\]
then, for every $0\le r\le1$, every balanced $0\le f\le1$ satisfies
\[
 G_\psi(r,f)\ge\frac{477}{40000}(P-s)G_2(r,f)
 \ge\frac{P-s}{462}r^2(1-r^2)d_1(f,\mathcal D).
\]
Thus dictators are the only maximizers at every interior correlation.
The assertion requires no convexity of $\psi$.
\end{corollary}
\begin{proof}
The endpoint comparison and \eqref{newq:refinedcoefficient} give
$G_s\ge(477/20000)(P-s)G_2$, including correlation endpoints by continuity. Apply
Lemma~\ref{newc:curvature-control} to $\chi=\psi-x^s$.
The second inequality follows from
\eqref{newq:bounded-quadratic} and the same rational estimate used
in Theorem~\ref{thm:quantitative}.
\end{proof}

\subsection{Comparing the reference functions near the critical order}

For an objective function $\psi$, let
\[
 D_\psi(r)=J_\psi(r,D),\quad H_\psi(r)=J_\psi(r,H),\quad
 \Gamma_\psi(r)=D_\psi(r)-H_\psi(r).
\]
Symmetry makes each objective constant on its reference family.

\begin{corollary}[Global comparison with dictators and three-bit majorities]
\label{newc:profile-envelope}
There are absolute $\varepsilon,c,C>0$ such that, for all $n\ge3$,
$0\le r\le1$, $f\in\mathcal B_n$, and
$\|\psi''-P(P-1)x^{P-2}\|_\infty\le\varepsilon$,
\begin{equation}\label{newc:profile-envelope-bound}
 c r^2(1-r^2)\Delta_\psi(r,f)
 \le\max\{D_\psi(r),H_\psi(r)\}-J_\psi(r,f)
 \le C\,\Delta_\psi(r,f),
\end{equation}
where
\[
 \Delta_\psi(r,f)=
 \min\{d(f,\mathcal D)+(-\Gamma_\psi(r))_+,\,
        d(f,\mathcal H)+(\Gamma_\psi(r))_+\}.
\]
For interior correlations, the maximizers are exactly the references
attaining the displayed maximum.  In dimensions one and two the
same conclusion holds with the available family $\mathcal D$ alone.
At $r=0$ every balanced input maximizes; at $r=1$ the maximizers
are exactly the balanced indicators.
\end{corollary}
\begin{proof}
On $K$, apply Theorem~\ref{newc:profile-principle} using
Proposition~\ref{newc:separation} and the positive gap in the first variation
verified above.  The reference maximum at order $P$ is $D_P$, since
$G_P(r,H)\ge0$.

For correlations outside $K$, sorting and convexity extend the order-ten
comparison from increasing shifted indicators to all balanced inputs.
Apply interpolation to the original function to retain its quadratic
deficit and distance. These order-ten comparisons, \eqref{newq:upperten},
and \eqref{newq:bounded-quadratic} give, including endpoints by continuity,
\begin{equation}\label{newc:endregions}
 \begin{gathered}
 G_s(r,f)\ge\frac{10-s}{46}G_2(r,f)
       \ge c_Er^2(1-r^2)d(f,\mathcal D),\\
 c_E=\frac{10-P}{368},\quad
 r\notin(.14,.92),\quad 2\le s\le P.
 \end{gathered}
\end{equation}
In particular, $G_P\ge\eta_EG_2$ there for $\eta_E=(10-P)/46$.
For $\chi=\psi-x^P$, Lemma~\ref{newc:curvature-control} therefore
gives, after requiring $\varepsilon\le\eta_E/3$,
\begin{equation}\label{newc:exterior-profile}
 G_\psi(r,f)\ge(\eta_E-3\varepsilon/2)G_2(r,f)
                  \ge(\eta_E/2)G_2(r,f).
\end{equation}
For interior correlations this strictly favors dictators over every
input outside $\mathcal D$, including $H$.  Thus the reference maximum is
$D_\psi$ outside $K$, and \eqref{newq:bounded-quadratic} gives the required
lower bound there.  On $K$, Theorem~\ref{newc:profile-principle}
gives the stronger lower bound with prefactor one.

For the upper bound, affine normalization gives
$\|\psi'\|_\infty\le P+\varepsilon$; now apply
\eqref{newc:lipschitz} and minimize over the available references.
At $r=0$ the objective is constant.  At $r=1$,
\eqref{newc:exterior-profile} and $G_2(1,f)=\E f(1-f)$
give precisely the stated equality cases.
\end{proof}

Set $\Gamma(s,r)=G_s(r,H)$. At the contact, write
\begin{equation}\label{newc:normal}
 A=-\Gamma_s(P,r_3)>0,\qquad
 B=\tfrac12\Gamma_{rr}(P,r_3)>0,\qquad
 \Gamma(P-u,r_3+t)=Au+Bt^2+o(u+t^2).
\end{equation}
The last expansion holds for $u\ge0$; the derivative signs were
certified in the scalar contact calculation.

\begin{proof}[Proof of Theorem~\ref{thm:contact-stability}]
Write
\begin{equation}\label{newc:delta}
 \Delta_s(r,f)=\min\{d(f,\mathcal D),\,
       d(f,\mathcal H)+(r-r_3)^2+P-s\}.
\end{equation}
For $s\le P$ sufficiently close to $P$, the second derivatives of
$x^s$ satisfy the perturbation bound in Corollary~\ref{newc:profile-envelope}.
The dictator is their reference maximum.  By the unique scalar
contact, \eqref{newc:normal}, and compactness away from that contact,
\[
 \Gamma(s,r)\asymp(P-s)+(r-r_3)^2
 \qquad(r\in K).
\]
Thus \eqref{newc:profile-envelope-bound} gives
$G_s(r,f)\asymp\Delta_s(r,f)$ on $K$ for these orders.
For orders separated from $P$, Theorem~\ref{thm:quantitative}
gives the lower bound directly, since $\Delta_s\le d(f,\mathcal D)$.
Outside $K$, use \eqref{newc:endregions}.

For the upper bound, \eqref{newc:lipschitz} gives
$|G_s(r,f)-G_s(r,R)|\le s\,d(f,R)$.
Taylor expansion near the scalar contact and continuity elsewhere imply
$\Gamma(s,r)\le C_1(P-s+(r-r_3)^2)$ on the compact rectangle
$[2,P]\times[0,1]$. Minimizing the resulting bounds over the dictator
and majority references proves
\begin{equation}\label{newc:jointbound}
 c r^2(1-r^2)\Delta_s(r,f)
 \le G_s(r,f)\le C\Delta_s(r,f).
\end{equation}
If $n<3$, the majority term is absent and the same argument applies
to the dictator family.
\end{proof}

We next describe the transition when the objective function varies.
\begin{proposition}[The transition surface in the space of objective functions]
\label{newc:profile-unfolding}
If the second derivative of $\psi$ is sufficiently close in uniform
norm to that of $\phi(x)=x^P$, there is a unique critical point $r_c(\psi)$ of
$\Gamma_\psi$ near $r_3$.  Put
$\gamma(\psi)=\Gamma_\psi(r_c(\psi))=\min_{r\in K}\Gamma_\psi(r)$.
For all dimensions $n\ge3$, the maximizing reference type on $0<r<1$
is determined as follows:
\begin{enumerate}
\item If $\gamma(\psi)>0$, only dictators maximize.
\item If $\gamma(\psi)=0$, both reference types maximize at
$r_c(\psi)$, and only dictators maximize elsewhere.
\item If $\gamma(\psi)<0$, there are exactly two switching
correlations.  Majorities maximize between them and dictators
outside, with both types at the switches.
\end{enumerate}
The function $\gamma$ is concave, being an infimum of linear
functionals of $\psi$.  Modulo affine functions, $\gamma=0$ is a $C^2$ hypersurface in
$C^2([0,1])$.  For any perturbation $\chi$,
\begin{equation}\label{newc:profile-normal}
 D\gamma_\phi[\chi]=\Gamma_\chi(r_3),\qquad
 D^2\gamma_\phi[\chi,\chi]
 =-\frac{\Gamma_\chi'(r_3)^2}{\Gamma_\phi''(r_3)}.
\end{equation}
\end{proposition}
\begin{proof}
The map $\psi\mapsto\Gamma_\psi$ is bounded linear from
$C^2([0,1])$, modulo affine functions, into $C^2(K)$.
The gap at $\phi$ is positive away from $r_3$ and has positive
second derivative near $r_3$.  These properties persist under
small perturbations on $K$; \eqref{newc:exterior-profile} supplies
strict positivity outside $K$ for every interior correlation.
The implicit function theorem gives the
unique critical point, and strict convexity near it gives the
three alternatives.  Corollary~\ref{newc:profile-envelope} excludes
all other functions.

The implicit equation $\Gamma_\psi'(r_c(\psi))=0$ gives
\[
 Dr_c(\psi)[\chi]
 =-\frac{\Gamma_\chi'(r_c(\psi))}
         {\Gamma_\psi''(r_c(\psi))}.
\]
Differentiating $\gamma$ once eliminates the derivative of $r_c$:
$D\gamma_\psi[\chi]=\Gamma_\chi(r_c(\psi))$.
This formula is continuously differentiable, proving that
$\gamma$ is $C^2$ and giving \eqref{newc:profile-normal}.
The first derivative is nonzero: for $\chi(x)=x^2$,
\[
 \Gamma_\chi(r_3)=G_2(r_3,H)
 =\frac{r_3^2(1-r_3^4)}{16}>0.
\]
The implicit function theorem therefore gives the claimed
codimension-one hypersurface.  All formulas vanish on affine
perturbations and hence descend to the quotient.
\end{proof}

The switching expansions below use the analyticity of the power
family; they are not claimed uniformly on a $C^2$ neighborhood.

\subsection{Local rates and the transition}

We quantify the local loss in the function, correlation, and order variables.
For $H=\1_{\{X_1+X_2+X_3>0\}}$, let $S=X_1+X_2+X_3$ and
let $V_j$ be the value of $PT_{r_3}[(T_{r_3}H)^{P-1}]$ on $S=j$.
Then $V_{-3}<V_{-1}<V_1<V_3$.  With
$\delta=d(f,H)$, $u=P-s$, and $t=r-r_3$,
\begin{align}
 G_s(r,f)
 &=Au+Bt^2+\E[V_S(H-f)]\notag\\
 &\quad+O\!\left(u^2+|ut|+|t|^3+
       (|u|+|t|)\delta+\delta^{8/5}\right).
 \label{newc:firstvariation}
\end{align}
Indeed, Lemma~\ref{newc:local} bounds the Taylor remainder by
$O(\delta^{8/5})$ on $.45<r<.50$, and the scalar gap and reference
gradient have the displayed Taylor expansions.  The estimate is
uniform as $|u|+|t|+\delta\to0$, allowing either sign of $u$.
For $0\le\delta\le1/4$, the exact range of the linear term is
\[
 \frac{V_1-V_{-1}}2\,\delta
 \le\E[V_S(H-f)]\le
 \frac{V_3-V_{-3}}2\,\delta.
\]
The endpoints are attained by
$f=H+\varepsilon(\1_{\{S=-j\}}-\1_{\{S=j\}})$, $j=1,3$.
For indicators, append auxiliary coordinates and restrict both
changes to a rare event to obtain the same limiting coefficients.
At a dictator the linear
distance coefficient is exactly $sr(b^{s-1}-a^{s-1})/2$.
Thus distance, correlation displacement, and order displacement
have sharp local orders one, two, and one, respectively.

\begin{theorem}[Local transition above the threshold]\label{newc:above}
There is an absolute $\eta>0$, not evaluated numerically, such
that for every $n\ge3$ and $P<s<P+\eta$ there are exactly two
switching correlations $0<r_-(s)<r_+(s)<1$.
For interior correlations, the maximizers over $\mathcal B_n$ are
precisely $\mathcal H_n$ between the switches, $\mathcal D_n$
outside their closed interval, and both families at either switch.
At $r=0$ all of $\mathcal B_n$ attains equality; at $r=1$ every
balanced indicator does.
\end{theorem}
\begin{proof}
The functions $x^s$ cross the transition surface transversely:
$\gamma(x^s)=-A(s-P)+O((s-P)^2)$.
For $\eta<10-P$ sufficiently small, Proposition~\ref{newc:profile-unfolding}
therefore gives exactly two switches and the reference classification
on the entire interior correlation interval.
The endpoint claims follow from Corollary~\ref{newc:profile-envelope}.
\end{proof}

Analyticity of the power family also gives explicit switching expansions.
All derivatives below are evaluated at $(P,r_3)$. Define
\[
 \kappa=\sqrt{A/B},\qquad
 m=-\frac{\Gamma_{rs}}{\Gamma_{rr}},\qquad
 \ell=-\frac{\Gamma_{rs}+\kappa^2\Gamma_{rrr}/6}{\Gamma_{rr}}.
\]
As $h\downarrow0$,
\begin{align}
 r_\pm(P+h)&=r_3\pm\kappa\sqrt h+\ell h+O(h^{3/2}),
       \label{newc:switches}\\
 r_{\rm opt}(P+h)&=r_3+mh+O(h^2),\label{newc:opt}\\
 \mathcal V(P+h)&=Ah+
 \frac12\left(\frac{\Gamma_{rs}^2}{\Gamma_{rr}}-\Gamma_{ss}\right)h^2
 +O(h^3),\label{newc:value}
\end{align}
where $\mathcal V(s)=\sup_{f\in\mathcal B_n,\,r\in[0,1]}-G_s(r,f)$.
For small positive $h$, $r_{\rm opt}$ is unique and the value is
independent of $n\ge3$.
Indeed $\Gamma(P+z^2,r_3+zy)/z^2$ extends analytically to
$-A+By^2$ at $z=0$, whose simple roots yield the switching
expansions.  The equation $\Gamma_r=0$ gives $r_{\rm opt}$;
substitution gives the displayed second-order value.
The contact calculation gives
\[
 \begin{aligned}
 A&=.00194599319041966\ldots,&B&=.06729742229867823\ldots,\\
 \kappa&=.17004796666326236\ldots,&\ell&=-.00058713890071050\ldots,\\
 m&=.09644647501713096\ldots .
 \end{aligned}
\]
The midpoint of the switches moves left, while the correlation giving
the largest deficit relative to a dictator moves right.

\section{A finite-dimensional classification through order ten}
\label{sec:finite-eight}

In dimensions at most eight, a finite calculation extends the local
classification through order ten.
Write \(D_s(r)=((1-r)^s+(1+r)^s)/2^{s+1}\) and
\(M_s(r,f)=\E(T_rf)^s\).

\begin{theorem}[Maximizers in dimensions at most eight]
\label{thm:finite-eight}
For \(3\le n\le8\), \(2\le s\le10\), and \(0<r<1\),
\[
 \max_{f\in\mathcal B_n}M_s(r,f)=\max\{D_s(r),M_s(r,H)\},
\]
with maximizers exactly the reference family of larger value,
or both families when their values agree.
The fixed-dimensional critical order is \(p_3\). Above \(p_3\),
the classification in Theorem~\ref{newc:above} holds through ten;
the interval between the two switches expands strictly with \(s\), and
\[
 \begin{aligned}
 .4358058724874271&<r_-(10)<.4358058724874272,\\
 .5614414525868223&<r_+(10)<.5614414525868224 .
 \end{aligned}
\]
For \(n\le2\), only dictators maximize at interior correlations
for every \(s\ge2\). At \(r=0\) every balanced input ties;
at \(r=1\) precisely the balanced indicators maximize.
\end{theorem}
\begin{proof}
Strict convexity and injectivity of the noise operator force maximizers
to be indicators. Sorting reduces them to increasing shifted indicators.
Equality in a sort, by positivity of the noise kernel, requires
a section difference of constant weak sign, so reversing sorts
recovers only signed coordinate permutations of the sorted references.
After adjoining unused coordinates, work in dimension eight.
The exhaustive inclusion/exclusion recursion in \code{N8/shift.py}
gives \(222\,132\) balanced increasing shifted indicators, represented
by their support masks. For each of
the \(222\,130\) nonreference masks, exact calculation gives
\(w=W_1(2f-1)\le497/512\). We prove \(G_{10}>0\) on \((0,1)\),
treating the endpoints analytically and certifying the remaining interval.

For \(0<r\le e=1/64\), write \(T_rg=r\Pi_1g+Z\).
Parseval and the degree-eight bound give
\(\E(T_rg)^2\le wr^2+(1-w)r^4\), \(\|Z\|_2\le r^2\),
\(\|T_rg\|_\infty\le3r\), \(\|\Pi_1g\|_\infty\le\sqrt8\),
and \(\E(\Pi_1g)^4\le3\).
Thus \(|\E(T_rg)^3|\le6r^4\) and
\(\E|T_rg|^j\le9r^4(3e)^{j-4}\) for \(j\ge4\), whence
\[
 \frac{2^{10}G_{10}}{r^2}\ge
 45(1-w)(1-e^2)
 -e^2\left(720+9\sum_{j=4}^{10}\binom{10}{j}(3e)^{j-4}\right)>0.
\]
At the other endpoint put \(I=\sum_{j=1}^8jW_j(g)\ge527/512\).
For \(G=G_{10}\), differentiation and Parseval give
\(G'(1)=5(1-I)/2\),
\(\|U'\|_2^2\le2I\), \(\|U''\|_2\le7\sqrt{2I}\), and hence
\(G''\ge-180I-70\sqrt{2I}>-280I\).
Consequently
\[
 G(1-t)\ge t\,[5(I-1)/2-140It]
 \ge(19955/524288)t>0\qquad(0<t\le1/4096).
\]

On \([1/64,1-1/4096]\), the upward-rounded integer certificate
\code{N8/scan8.cpp} supplies node lower bounds \(m_R\).
For successive nodes \(R<S\), Jensen and the verified bound at \(S\) give
\[
 G''\le2K_S,\qquad
 K_S=\frac{45}{8}(a_S^8+b_S^8)+\frac52b_S^5
       \max_{2\le j\le8}j(j-1)S^{j-2}.
\]
The curvature bound gives
\(G\ge\min(m_R,m_S)-K_S(S-R)^2/4\).
The certificate verifies that this lower bound exceeds
\(14\cdot10^{-9}\) on all \(79\) closed intervals determined by
its \(80\) rational nodes. This proves the comparison throughout the
interval, including all subinterval endpoints.

Positive-coefficient interpolation between orders two and ten
excludes every nonreference mask at every intermediate order.
The scalar verifier uses the exact tenth-order polynomial outside
\([.43,.57]\) and strict convexity of \(8G_s(r,H)/b^s\) on
\([9.86,10]\times[.43,.57]\); it gives the contact, both switches,
and the displayed root enclosures. Interpolation makes the
negative intervals strictly nested as the order increases.
For \(n\le2\) the other balanced vertices are parities, with
effective correlation \(r^2<r\). The endpoint claims follow from
\(T_0f=1/2\), \(T_1f=f\), and \(f^s\le f\).
\end{proof}
\section{Further questions}\label{sec:related-conjectures}
The first three questions were formulated jointly with A.~Dang.
We state the cases proved here or in the cited literature, including
the half-order result.
We then ask for a sharper curvature comparison for Boolean noise. Let
$D_\alpha=(p^\alpha+(1-p)^\alpha)/2$,
$H_\alpha=\E(T_\rho H)^\alpha$, and
$U_\alpha=\max(D_\alpha,H_\alpha)$.

\begin{conjecture}[Optimality of dictators and three-bit majority]
\label{relc:envelope}
For balanced indicators in every dimension $n\ge3$ and
$2\le\alpha\le10$, $0<\rho<1$, we have
$\E(T_\rho f)^\alpha\le U_\alpha$.
On each compact $K\subset(0,1)$ there are $c_K,C_K>0$ such that
\[
 c_K R_\alpha\le U_\alpha-\E(T_\rho f)^\alpha\le C_KR_\alpha,
 \quad
 R_\alpha=\min\{d_1(f,\mathcal D)+U_\alpha-D_\alpha,
                 d_1(f,\mathcal H)+U_\alpha-H_\alpha\}.
\]
The constants are uniform in $n$, $\alpha$ and $\rho\in K$.
\end{conjecture}
The upper bound holds with $C_K=10$ by $L^1$ contraction.
Our contact theorem proves the lower bound through $p_3$:
$D_\alpha-H_\alpha\asymp_K p_3-\alpha+(\rho-r_3)^2$ by
nondegenerate contact and compactness. The local-variation and
separation arguments extend it to $(p_3,p_3+\eta)$ after shrinking
$\eta>0$. Section~\ref{sec:finite-eight} settles the full range
for $n\le8$. What remains is the rest of the stated order range
in arbitrary dimension.

\begin{conjecture}[Cubic asymmetry]
\label{relc:cubic}
For every balanced sign $g$ and $0\le\rho\le1$,
\[
 |\E(T_\rho g)^3|\le\rho^2
       \bigl(\rho^2-\E(T_\rho g)^2\bigr).
\]
\end{conjecture}
With $W=T_\rho g$ and $\delta_2=\rho^2-\E W^2$, the two cubic
deficits are $(3\delta_2\mp\E W^3)/8$. Their separate positivity
only gives $|\E W^3|\le3\delta_2$. For $\delta_2>0$, the proposed
refinement controls their relative difference by $\rho^2/3$.
Antipodal functions do not test this refinement, since their third
moment vanishes.

For arbitrary priors, consider Tsallis information.
For $h_\alpha(u)=(1-u^\alpha-(1-u)^\alpha)/(\alpha-1)$, with
Shannon continuation at one, set
$I_\alpha(f)=h_\alpha(\E f)-\E h_\alpha(T_\rho f)$.
Let $\tau>3$ solve
$(3/2)^{\tau-2}+(1/2)^{\tau-2}=4$, so
$\tau=5.358148598471486\ldots$.
\begin{conjecture}[Arbitrary-prior Tsallis information]
\label{relc:tsallis}
For every indicator $f$, every $1/2\le\alpha\le\tau$ and every
$0\le\rho\le1$, $I_\alpha(f)\le I_\alpha(d)$ for a dictator $d$.
At interior correlations equality occurs only for dictators.
\end{conjecture}
The case $\alpha=1/2$ is proved in~\cite{kyhalf,le2026}.
At $\alpha=1$ this is the Courtade--Kumar inequality
\cite{kyck,ck2026,mb2026}. For $\alpha=2,3$, write
$h_\alpha(u)=c_\alpha u(1-u)$, where $c_2=2$ and $c_3=3/2$.
Parseval gives
\[
 I_\alpha(f)=c_\alpha\operatorname{Var}(T_\rho f)
 \le c_\alpha\rho^2\operatorname{Var}(f)
 \le c_\alpha\rho^2/4=I_\alpha(d).
\]
At an interior correlation, equality in the last two inequalities
forces balance and Fourier degree one, hence a dictator.
For balanced inputs, the half-order comparison and
Theorem~\ref{thm:threshold} give the full interval $[1/2,p_3]$.
For a two-bit AND, the coefficient of $\rho^2$
in $(2^\alpha/\alpha)I_\alpha(f)$ as $\rho\to0$ is
$[(3/2)^{\alpha-2}+(1/2)^{\alpha-2}]/4$, exceeding the
dictator coefficient one for $\alpha>\tau$. This arbitrary-prior
obstruction differs from the balanced majority threshold $p_3$.

Finally, the Markov estimate in Lemma~\ref{newc:curvature-control}
suggests a sharper comparison for Boolean noise. For a balanced
input let $K_f,N_f$ be the kernel and its negative area from
Lemma~\ref{newc:call-kernel-duality}, with $U=T_\rho f$ and $D$
uniform on $\{(1-\rho)/2,(1+\rho)/2\}$.

\begin{proposition}[Curvature gap for three-bit majority]
\label{relc:majority-curvature}
For $0<\rho<1$, three-bit majority $H$ satisfies
\begin{equation}\label{relc:majority-curvature-ratio}
 \frac{1}{G_2(\rho,H)}
 \sup_{\substack{\chi\in C^2([0,1])\\\|\chi''\|_\infty\le1}}
 |G_\chi(\rho,H)|
 =\frac12+\frac{1-\rho^2}{3(1+\rho^2)}.
\end{equation}
Consequently, any curvature coefficient valid uniformly in the
dimension, correlation and objective function must be at least $5/6$.
\end{proposition}
\begin{proof}
Put $a=(1-\rho)/2$, $b=(1+\rho)/2$ and
$\delta=\rho(1-\rho^2)/4$. The law of $T_\rho H$ has atoms
$a-\delta,a+\delta,b-\delta,b+\delta$ with probabilities
$1/8,3/8,3/8,1/8$. Hence
\[
 Q_H=G_2(\rho,H)=\frac{\rho^2(1-\rho^4)}{16}.
\]
The lower negative part of $K_H$ is a triangle with zeros at
$a-\delta$ and $a+\delta/3$, and value $-\delta/8$ at $a$.
Reflection about $1/2$ gives the only other negative part.
Thus $N_H=\delta^2/6$. By \eqref{newc:call-kernel-norm},
\[
 \frac{\int_0^1|K_H(t)|\,dt}{Q_H}
 =\frac12+\frac{\delta^2}{3Q_H}
 =\frac12+\frac{1-\rho^2}{3(1+\rho^2)}.
\]
Letting $\rho\downarrow0$ gives the uniform lower bound.
\end{proof}

\begin{conjecture}[Curvature comparison for Boolean noise]
\label{relc:curvature}
For every balanced $0\le f\le1$ on every finite cube, every
$0\le\rho\le1$ and every $\chi\in C^2([0,1])$,
\begin{equation}\label{relc:cube-curvature-bound}
 |G_\chi(\rho,f)|\le\frac56\|\chi''\|_\infty G_2(\rho,f).
\end{equation}
Equivalently, $N_f\le G_2(\rho,f)/6$.
\end{conjecture}
This conjecture would sharpen the perturbation bounds obtained from
Lemma~\ref{newc:curvature-control}. The lower bound $5/6$ is
uniform over objective functions: for each interior correlation the supremum
in \eqref{relc:majority-curvature-ratio} is approached by smooth
curvatures as in Lemma~\ref{newc:call-kernel-duality}, before taking
$\rho\downarrow0$. It does not assert that $H$ maximizes the
curvature ratio at each fixed correlation.

\appendix

\section{A Rademacher inequality with bounded coefficients}
\label{sec:capped-rademacher}

This inequality supplies the Rademacher bound for the stability estimates.
\begin{lemma}[Rademacher sums with bounded coefficients]\label{lem:capped-rademacher}
Let $X_1,\ldots,X_n$ be independent uniform signs, let $|d_i|\le1$,
and put $N=\sum_i d_i^2>0$. Then
\begin{equation}\label{eq:rad-bound}
 \E\left|\sum_i d_iX_i\right|\le N m_N,
 \qquad
 m_N=\frac{\Gamma(N/2)}{\sqrt\pi\,\Gamma((N+1)/2)}.
\end{equation}
Equality holds exactly when every nonzero coefficient has modulus one
and the number of nonzero coefficients is odd.
\end{lemma}
\begin{proof}
The beta integral gives
\[
 m_N=\frac2\pi\int_0^{\pi/2}\cos^{N-1}u\,du.
\]
We first construct an even majorant of the absolute value. For
$0<u<\pi$, define
\[
 \mathcal K(u)=\frac{\sin u+(\pi-u)\cos u}{\sin^2u}
 =-\frac{d}{du}\frac{\pi-u}{\sin u},
 \qquad
 \mathcal F(x)=\frac4{\pi^2}
 +\frac2{\pi^2}\int_0^\pi
       \mathcal K(u)(1-\cos(xu))\,du.
\]
The numerator of $\mathcal K$ decreases to zero, since its derivative
is $-(\pi-u)\sin u$. Thus $\mathcal K>0$.
The integral defining $\mathcal F$ converges locally uniformly in $x$:
$\mathcal K(u)=O(u^{-2})$ at zero and
$\mathcal K(u)=O(\pi-u)$ at the other endpoint.
We claim that, for $x\ge0$,
\begin{equation}\label{eq:rad-majorant}
 \mathcal F(x)-x=
 \frac4{\pi^2}\cos^2\!\left(\frac{\pi x}{2}\right)
 \left(1-2x\sum_{\substack{j\ge1\\j\ \mathrm{odd}}}\frac1{(x+j)^2}\right).
\end{equation}

Integration by parts, including the boundary value at $u=\pi$, gives
\[
 \mathcal F(x)=\frac4{\pi^2}\cos^2(\pi x/2)
       +\frac{2x}{\pi^2}\mathcal I(x),
 \qquad
 \mathcal I(x)=\int_0^\pi
       \frac{\pi-u}{\sin u}\sin(xu)\,du.
\]
The integrand of $\mathcal I$ is bounded at both endpoints. Multiply
it by $1-\cos(2Mu)$ and let the positive integer $M$ tend to infinity.
The Riemann--Lebesgue lemma shows that the limit is $\mathcal I(x)$.
The identities
\[
 \frac{1-\cos(2Mu)}{\sin u}
     =2\sum_{j=1,3,\ldots,2M-1}\sin(ju),
 \qquad
 \int_0^\pi(\pi-u)\cos(vu)\,du
     =\frac{1-\cos(\pi v)}{v^2}
\]
(with the continuous value at $v=0$) therefore give, away from odd
integers,
\[
 \mathcal I(x)=2\cos^2(\pi x/2)
 \sum_{\substack{j\ge1\\j\ \mathrm{odd}}}
       \bigl((x-j)^{-2}-(x+j)^{-2}\bigr).
\]
Parseval applied to $e^{\mathrm i(x-1)u}$ in the orthonormal basis
$e^{2\mathrm iku}$ of $L^2([0,\pi],du/\pi)$ yields
\[
 \sum_{j\in2\mathbb Z+1}(x-j)^{-2}
       =\frac{\pi^2}{4\cos^2(\pi x/2)}.
\]
Indeed, the squared modulus of the $k$th Fourier coefficient is
$4\cos^2(\pi x/2)/(\pi^2(x-2k-1)^2)$.
Substitution proves \eqref{eq:rad-majorant} away from odd integers;
continuity proves it everywhere.

For $x>0$, strict convexity of $(x+v)^{-2}$ gives the midpoint bound
\[
 2\sum_{j=1,3,\ldots}(x+j)^{-2}
 <\int_0^\infty(x+v)^{-2}\,dv=\frac1x.
\]
Equation~\eqref{eq:rad-majorant} and evenness thus show
$\mathcal F(x)\ge|x|$, with equality exactly at odd integers;
at zero the inequality is strict because $\mathcal F(0)=4/\pi^2$.

Now set $Y=\sum_i d_iX_i$ and
$\varphi(u)=\E\cos(uY)=\prod_i\cos(d_i u)$.
For $0<u<\pi/2$, the function
$v\mapsto\log\cos(u\sqrt v)$ is concave on $[0,1]$.
Its derivative is
$-\tfrac12u^2\tan(u\sqrt v)/(u\sqrt v)$, and
$\tan z/z$ increases on $(0,\pi/2)$.
The chord between zero and one therefore gives
\[
 \log\cos(d_i u)\ge d_i^2\log\cos u,
 \qquad \varphi(u)\ge\cos^N u.
\]
Writing $d=|d_i|$, the coefficient bound implies
$du\le d(\pi-u)\le\pi-du$, whence
$|\cos(d_i(\pi-u))|\le\cos(d_i u)$.
Consequently $|\varphi(\pi-u)|\le\varphi(u)$.
Since
\[
 \mathcal K(u)-\mathcal K(\pi-u)
       =\frac{\pi\cos u}{\sin^2u}>0,
\]
the paired frequencies satisfy
\[
 \mathcal K(u)\varphi(u)+\mathcal K(\pi-u)\varphi(\pi-u)
 \ge\bigl(\mathcal K(u)-\mathcal K(\pi-u)\bigr)\varphi(u)
 \ge\frac{\pi\cos^{N+1}u}{\sin^2u}.
\]
Pairing inside the convergent integral defining $\E\mathcal F(Y)$ gives
\[
 \E|Y|\le\E\mathcal F(Y)
 \le\frac4{\pi^2}+\frac2{\pi^2}\int_0^{\pi/2}
 \left(\frac{\pi\cos u}{\sin^2u}(1-\cos^N u)
                  +2\mathcal K(\pi-u)\right)du.
\]
Here
\[
 \int_0^{\pi/2}\mathcal K(\pi-u)\,du=\frac\pi2-1,
 \qquad
 \int_0^{\pi/2}\frac{\cos u}{\sin^2u}(1-\cos^N u)\,du
       =-1+N\int_0^{\pi/2}\cos^{N-1}u\,du,
\]
the second identity following by integration by parts. Both integrals
converge for every $N>0$. The constant terms cancel, leaving $Nm_N$.

If equality holds, every value of $Y$ is an odd integer by the strict
majorant above. Flipping one sign changes $Y$ by $2d_i$ up to sign,
so every $d_i$ is an integer. The coefficient bound forces each nonzero modulus to
be one, and their number is odd. Conversely, for an odd number of
unit coefficients, $Y$ always takes odd integer values and
$\varphi(u)=\cos^N u$, $\varphi(\pi-u)=-\varphi(u)$.
Every inequality is then an equality.
\end{proof}

\section{The one-sided Shannon inequality}\label{sec:shannon}
We now prove the logarithmic endpoint, using the order-nine comparison
already established for both labels.
Set $U=T_rf$, $F(x)=-x\log x$ with $F(0)=0$,
$h=F(a)+F(b)$, $R=r^2(1-r)$, and
$\delta=d_1(f,\mathcal D)$.
For balanced indicators we prove
\begin{equation}\label{eq:shannon}
 \mathcal G_1:=\E F(U)-h/2\ge R\delta/100.
\end{equation}
Below $r=1/2$, the transfer to Shannon is an analytic scalar argument.
The intermediate range combines moment bounds with scalar certificates.
Above $0.9$, we first prove a bound for a concave square-root kernel
on all cubes and then apply the curvature theorem. This construction
adapts~\cite{oai,cwy,yu78}. The endpoints $r=0,1$ are immediate.

\subsection{An analytic transfer at low correlation}
We transfer the quadratic and ninth-order bounds to the Shannon deficit.
For $0<r\le1/2$, the following assertion applies to every
$U\in[0,1]$ of mean $1/2$, with $G_k(U)=(a^k+b^k)/2-\E U^k$.
\begin{theorem}[Low-correlation Shannon transfer]
\label{ip:low-shannon-theorem}
There are coefficients $q(r)>13/40$ and $\nu(r)>4/5$ such that
every $U\in[0,1]$ of mean $1/2$ satisfies
\begin{equation}\label{ip:low-shannon-transfer}
 \mathcal G_1(U)\ge q(r)G_9(1-U)+\nu(r)G_2(U).
\end{equation}
Equality in this transfer holds precisely when
$U\in\{a,b\}$ almost surely. In particular, if
$G_9(1-U)\ge0$ and $G_2(U)\ge0$, then
\[
 \mathcal G_1(U)\ge\frac{13}{40}G_9(1-U)+\frac45G_2(U).
\]
\end{theorem}

\begin{proof}
Put $u=r^2$ and define
\[
 L=\frac{\operatorname{artanh}r}{r},\qquad
 \Pi=21+63u+27u^2+u^3,\qquad B=1+7u+7u^2+u^3.
\]
We require $H(x)=q(1-x)^9+\nu x^2-x\log x$ to have a common
tangent at the dictator values. Its two curvature moment equations give
\begin{equation}\label{ip:low-shannon-coefficients}
 q=\frac{32(L-1)}{u\Pi},\qquad
 \nu=L-\frac{9qB}{32}.
\end{equation}
Indeed, for $I_j=\int_a^b x^j\,dx$, those equations are
\[
 72qI_7+2\nu r=2rL,\qquad
 72q(I_7-I_8)+\nu r=r,
\]
and
$I_7=rB/128$, $I_8-I_7/2=ru\Pi/2304$.

\paragraph{Coefficient bounds.}
The positive series for $L$ gives
$L\ge1+u/3+u^2/5+u^3/7$. Therefore $q>13/40$ follows from
\[
 \frac{1280}{3}+256u+\frac{1280}{7}u^2-13\Pi
 =\frac{461}{3}-563u-\frac{1177}{7}u^2-13u^3
 \ge\frac{2963}{1344}>0
\]
for $0\le u\le1/4$.
To bound $\nu$, write
\[
 Q=9+42u-18u^3-u^4>0,\qquad
 \nu=\frac{9B-QL}{u\Pi}.
\]
Since
\[
 L\le1+\frac u3+\frac{u^2}5+\frac{u^3}{7(1-u)}
 =\frac{1-2u/3-2u^2/15-2u^3/35}{1-u},
\]
we obtain
\[
 \nu-\frac45\ge
 \frac{126-462u-114u^2+336u^3-238u^4-122u^5-6u^6}
      {105(1-u)\Pi}>0.
\]
For the last sign, discard the positive cubic term and evaluate
each remaining negative term at $u=1/4$; the resulting lower
bound for the numerator is $4761/2048$.

\paragraph{The residual and its boundary value.}
Let $R$ be $H$ minus its tangent line at $a$.
The two moment equations imply
$R(a)=R'(a)=R(b)=R'(b)=0$.
For $J=R''$, set
\[
 p(x)=xJ(x)=72q\,x(1-x)^7+2\nu x-1.
\]
Then
\[
 p''(x)=1008q(1-x)^5(4x-1).
\]
Thus $p$ is strictly convex on $(1/4,1)$. Since
$[a,b]\subset[1/4,1)$, the two zero-moment identities force
exactly two roots $z_1<z_2$ of $p$ in $(a,b)$, with signs
$+,-,+$ on $[1/4,1]$. On $(0,1/4)$ the function $p$ is strictly
concave, starts at $p(0)=-1$, and ends at a positive value.
It therefore has exactly one further root $z_0$ there, with
signs $-,+$.

Integrating the curvature signs from the two contacts
gives $R>0$ on
$[1/4,1]\setminus\{a,b\}$.
On $(z_0,a]$ we have $R''>0$; since $R'(a)=0$,
$R$ decreases toward its zero at $a$ and is positive to its left.
On $[0,z_0]$ the function $R$ is concave. It remains only to
check $R(0)>0$.
Direct substitution gives
\[
 R(0)=qT(a)+\nu a^2-a,\qquad
 T(a)=1-(1-a)^8(1+8a).
\]
The function $T$ is concave on $[1/4,1/2]$, since
$T''(a)=72(1-a)^6(1-8a)<0$.
Its endpoint values are $T(1/4)=45853/65536$ and
$T(1/2)=251/256$. Using its chord and the coefficient bounds,
\[
 R(0)>
 \frac45a^2-\frac{416121}{655360}a+\frac{35685}{262144}>0.
\]
The displayed quadratic has discriminant
$-13935486159/429496729600$ and positive leading coefficient.
In fact its minimum is $13935486159/1374389534720>1/100$.
Hence $R$ is positive everywhere except at the two contacts.

Finally, the affine term cancels on averaging, and
\[
 \mathcal G_1(U)=qG_9(1-U)+\nu G_2(U)+\E R(U).
\]
This proves the transfer and its equality statement.
\end{proof}

For a noisy Boolean input, the order-nine comparison and
\eqref{eq:parseval} consequently give
\[
 \mathcal G_1(T_rf)\ge\frac45G_2(r,f)
 \ge\frac1{10}r^2(1-r^2)\delta
 \ge\frac1{100}R\delta.
\]
This establishes the low-correlation bound analytically.

\subsection{Intermediate correlations}
We split according to the largest absolute first-level coefficient,
separating inputs near dictators from the remaining ones.
Write $V=T_r(2f-1)$ and $M=(a^9+b^9)/2$. Suppose $1/2\le r\le0.9$. If $\beta\le3/4$, then $w\le3/4$ and,
for $t=U-1/2$,
$\E(t^2-r^2(2f-1)t/2)\le3R/16$.
The verifier defines four coefficient functions
$K,\lambda\ge0,v,w_0$ by linear interpolation between the eight rational
knots from $0.5$ to $0.9$ and proves,
for $t=x-1/2$, $0\le x\le1$ and $\sigma=\pm1$,
\begin{equation}\label{eq:shmid}
 F(x)+\lambda(1-x)^9+K(t^2-r^2\sigma t/2)+vt+w_0\sigma
 \ge h/2+\lambda M+3KR/16+R/200.
\end{equation}
Averaging with $x=U$, $\sigma=2f-1$ proves the claim since
$\delta\le1/2$.
If $\beta\ge3/4$, orient a nearest coordinate and write the
sections as $1-u,v$, with $\E u=\E v=\delta\le1/8$.
Put $P=T_ru$, $Q=T_rv$ and $m=(1+3r^2+4r^4)/8$.
The density-$1/8$ bound gives
$\max(\E P^2,\E Q^2)\le\delta m$.
Concavity of $F$ and $F(1-P)\ge P(1-P)$ imply
\[
 2\mathcal G_1\ge\delta(1-m-h)-\E[QJ(Q)],\qquad
 J(z)=\frac{h-F(b+az)-F(a+bz)}z.
\]
The numerator has increasing concave derivative, so $J$ is increasing
and concave. Jensen under density $Q/\delta$ gives
$\E[QJ(Q)]\le\delta J(m)$.
The certified inequality
$m(1-m-R/50)+F(b+am)+F(a+bm)-(1+m)h>0$
now yields \eqref{eq:shannon}; $\delta=0$ is immediate.

\subsection{High-correlation entropy comparison}
We first bound a square-root kernel, then transfer the bound to entropy.
For $0.9\le r<1$, let $s=\sqrt{1-r^2}\le0.436$ and choose
$d=0.4,0.3,0.14,0.02$ on the successive $s$-intervals with endpoints
$0,0.1,0.2,0.3,0.436$. Set
\[
 \begin{gathered}
 G(x)=\sqrt{x}(1-x)(1+dx),\qquad
 c=\frac{G(a)+G(b)}2=\frac{s\sqrt{1+s}}4(1+ds/2),\\
 \omega(x)=-G''(x)=\frac{1+3(1-d)x+15dx^2}{4x^{3/2}}.
 \end{gathered}
\]
The centroid of $\omega$ on $[a,b]$ is $C/D$, where
$C=s(1+s/4+d(1+s/2-3s^2/8))$ and
$D=1+3s/2+ds(1+5s/4)$.
With $\ell=\log(b/a)$, the exact scalar checks give
\begin{equation}\label{eq:shnu}
 D>2C,\qquad \nu=\frac{D-C\ell/r}{D-2C}>0.68/16.
\end{equation}
Matching mass and first moment gives $\lambda>0$ such that
$J(x)=\lambda\omega(x)+2\nu-1/x$ has both moments zero on $[a,b]$.
Since $(x\omega(x))''>0$, the double-contact argument of
Theorem~\ref{ip:curvature-transfer} gives a nonnegative residual after an affine
term is subtracted from $F-\lambda G-\nu x(1-x)$.
Consequently the kernel bound $\E G(U)\ge c$ implies
\[
 \mathcal G_1\ge\lambda(\E G(U)-c)+\nu G_2
 \ge R\delta/100,
\]
because $G_2\ge r^2(1-r^2)(1-w)/4\ge1.9R\delta/8$.

\subsection{A scalar criterion for product noise}
We reduce the kernel bound to a two-variable inequality and a finite
induction base. Monotonicity of the following function lets us combine
bounds on coordinate sections.
\begin{lemma}[A monotone quadratic Bellman function]\label{lem:quadratic-bellman}
Let $L,\mu>0$, $0\le\alpha\le1$, and $k\in\R$. Suppose
\begin{equation}\label{eq:bellman-monotonicity}
 L\ge\max\{\alpha,1-\alpha\}+|k|\sqrt{\mu L}.
\end{equation}
For $Q\ge0$ and $v\in\R$, set
\[
 \psi(Q,v)=\frac{\sqrt{Q^2+4L\mu v^2}-Q}{2L},\qquad
 \mathcal B_x(y,z)=\frac{y+z}{2}
    +\psi\bigl(\alpha y+(1-\alpha)z,x+k(y-z)/2\bigr).
\]
Then $\psi$ is convex and positively homogeneous. On $y,z\ge0$,
$\mathcal B_x$ is nondecreasing in each of $y,z$.
Condition~\eqref{eq:bellman-monotonicity} is also necessary if
this monotonicity is required for every $x\in\R$.
If random variables $e,Q\ge0$ and $v\in\R$ satisfy
$e(Q+Le)\ge\mu v^2$ pointwise and have finite first moments, then
\begin{equation}\label{eq:quadratic-averaging}
 (\E e)(\E Q+L\E e)\ge\mu(\E v)^2.
\end{equation}
\end{lemma}

\begin{proof}
The function $\psi$ is a norm composed with a linear map, minus a
linear function, and hence is convex and positively homogeneous.
The quadratic inequality is equivalent to $e\ge\psi(Q,v)$.
Jensen therefore gives $\E e\ge\psi(\E Q,\E v)$, which is
\eqref{eq:quadratic-averaging}.
For $R=(Q^2+4L\mu v^2)^{1/2}>0$, differentiation gives
\[
 \partial_y\mathcal B_x
  =\frac12-\frac{\alpha}{2L}
      +\frac{\alpha Q}{2LR}+\frac{\mu kv}{R}
  \ge\frac12\left(1-\frac{\alpha}{L}
                      -|k|\sqrt{\frac\mu L}\right),
\]
and the same bound with $\alpha$ replaced by $1-\alpha$ holds
for $\partial_z\mathcal B_x$. Both are nonnegative by
\eqref{eq:bellman-monotonicity}. Continuity extends this conclusion
through $R=0$ and to the boundary of the quadrant.
Necessity follows by evaluating the one-sided derivatives at
$y=z=0$ and choosing either sign of $x\ne0$.
\end{proof}

\begin{theorem}[A scalar criterion for product noise]\label{thm:kernel-tensorization}
Fix $0\le r\le1$, $a=(1-r)/2$, $b=(1+r)/2$, and an integer
$j\ge2$. Let $K:[0,1]\to[0,\infty)$ be continuous and concave,
with $K(0)=K(1)=0$. Let $c>0$, and let $L,\mu,\alpha,k$ satisfy
the hypotheses of Lemma~\ref{lem:quadratic-bellman}.
Suppose that for every $0\le v\le u\le1$, with
\[
 D(u,v)=\frac{K(bu+av)+K(au+bv)-K(u)-K(v)}2,
\]
one has
\begin{equation}\label{eq:kernel-pair-abstract}
 D(u,v)\bigl(\alpha K(u)+(1-\alpha)K(v)+LD(u,v)\bigr)
 \ge\mu c^2\left(u-v+\frac{k}{2c}(K(u)-K(v))\right)^2.
\end{equation}
Let $B:[-1,1]\to[0,\infty)$ be continuous. For independent uniform
signs $\varepsilon_1,\ldots,\varepsilon_j$, define
\begin{equation}\label{eq:least-influence-envelope}
 \iota_j(m)=\frac1j\max\left\{
   \E\left[h(\varepsilon)\sum_{i=1}^j\varepsilon_i\right]:
   |h|\le1,\ \E h=m\right\}.
\end{equation}
This bounds the influence used in the induction. Assume that
\begin{equation}\label{eq:profile-closure}
 B(m)\le\mathcal B_x\bigl(B(m+x),B(m-x)\bigr)
 \quad\text{for }m\in[-1,1],\quad0<x\le\iota_j(m),
\end{equation}
and that $\E K(T_rf)\ge cB(2\E f-1)$ holds for every increasing
indicator depending on fewer than $j$ coordinates. Then it holds
for every $[0,1]$-valued input on every finite Boolean cube.
\end{theorem}

\begin{proof}
First take indicators. Sorting in one coordinate
preserves the mean and decreases
$\E K(T_rf)$. Indeed it preserves the sum of the two noisy section
values and increases their absolute difference: positivity of the
noise operator gives $T_r|f_+-f_-|\ge|T_r(f_+-f_-)|$.
Concavity of $K$ gives the assertion. Sorting a new coordinate
preserves monotonicity in previously sorted coordinates, so it is
enough to consider increasing indicators.

Induct on the number of active coordinates. When there are at least
$j$, choose a coordinate of least positive influence
$x=\E(f_+-f_-)>0$. For any $j$ active coordinates, every influence
is at least $x$; conditioning $2f-1$ on these coordinates in
\eqref{eq:least-influence-envelope} therefore gives
$x\le\iota_j(m)$, where $m=2\E f-1$. The two section means in
sign notation are $m+x$ and $m-x$.

Apply noise on the remaining coordinates and write $u=T_rf_+$,
$v=T_rf_-$, so $u\ge v$. Set
\[
 y=\E K(u)/c,\quad z=\E K(v)/c,\quad e=\E D(u,v)/c.
\]
Concavity gives $D\ge0$. By \eqref{eq:kernel-pair-abstract} and
\eqref{eq:quadratic-averaging},
\[
 e\bigl(\alpha y+(1-\alpha)z+Le\bigr)
    \ge\mu\bigl(x+k(y-z)/2\bigr)^2.
\]
Consequently $\E K(T_rf)/c\ge\mathcal B_x(y,z)$.
The induction hypothesis and monotonicity permit replacement of
$y,z$ by $B(m+x),B(m-x)$. Equation~\eqref{eq:profile-closure}
completes the induction for indicators.
For dyadic $f$, realize $f=\E_y F$ by thresholding a uniform
auxiliary binary integer, with $F$ an indicator of the same mean.
Averaging $T_rF$ over $y$ gives $T_rf$, so concavity transfers the
bound to $f$. Uniform dyadic approximation and continuity of $B$
give every bounded input.
\end{proof}

\begin{remark}[The profile check and the induction base]
The envelope $\iota_j$ has the dual representation
\[
 \iota_j(m)=\min_{t\in\R}
  \left\{\E\left|j^{-1}\sum_{i=1}^j\varepsilon_i-t\right|+tm\right\}.
\]
The upper bound follows from $h(Z-t)\le|Z-t|$ and $\E h=m$.
Equality is attained by $h=\operatorname{sgn}(Z-t)$, with a
fractional value on the threshold level chosen to enforce the mean.
The average of $j+1$ signs is the conditional expectation of the
average of its first $j$ signs given the sum of all $j+1$ signs;
Jensen therefore
gives $\iota_{j+1}(m)\le\iota_j(m)$.
Equivalently, the finite optimization allocates the
positive values of $h$ first to the largest values of
$\sum_{i=1}^j\varepsilon_i$, with at most one fractional level.
It satisfies $\iota_j(m)\le1-|m|$, so both profile arguments remain
in $[-1,1]$.
In particular,
\[
 \iota_4(m)=\min\{3/8,\,9/16-|m|/2,\,1-|m|\}.
\]
Thus a base of at most three coordinates gives the required profile
domain. Enlarging the verified base permits any larger
$j$ and its corresponding envelope; no change in the induction is
required.

For an algebraic form of \eqref{eq:profile-closure}, put
\[
 A=\frac{2B(m)-B(m+x)-B(m-x)}{2x^2},\qquad
 C=\frac{B(m+x)-B(m-x)}{2x}.
\]
If $A\le0$, profile closure is automatic. If $A>0$, it is
equivalent to
\begin{equation}\label{eq:profile-closure-polynomial}
 A\bigl(B(m)+(2\alpha-1)xC+(L-1)x^2A\bigr)
       \le\mu(1+kC)^2.
\end{equation}
Indeed the required quadratic root must be at least $x^2A$;
testing its defining quadratic at this value gives exactly
\eqref{eq:profile-closure-polynomial}.
\end{remark}

\subsection{Application to the square-root kernel}
For indicators of arbitrary mean, the scalar criterion gives
\begin{equation}\label{eq:shind}
 \E G(T_rf)\ge cB(m),\qquad m=2\E f-1.
\end{equation}
The certificate has eleven rows, each specifying an $s$-interval and
parameters $d$, $L\ge1$, $0<\alpha<1$, $\mu>0$, together with
$B(m)=(1-m^2)(1+\sum_{j=1}^8c_jm^j)\ge0$, $B(0)=1$.
At a shared endpoint, all parameters are taken from a single row.
Put $k=2c/(1+d)$. The rows satisfy
$L-\max(\alpha,1-\alpha)>k\sqrt{\mu L}$ and the following two
inequalities. For $0\le q\le p\le1$, define
$D_0=(G(bp+aq)+G(ap+bq)-G(p)-G(q))/2$ and
$S=\alpha G(p)+(1-\alpha)G(q)$. Concavity gives $D_0\ge0$, and
\begin{equation}\label{eq:shpair}
 D_0(S+LD_0)\ge\mu c^2
       \left(p-q+\frac{G(p)-G(q)}{1+d}\right)^2.
\end{equation}
For $0<x\le\min(3/8,9/16-|m|/2,1-|m|)$, set
$B_\pm=B(m\pm x)$,
$A=(2B(m)-B_+-B_-)/(2x^2)$ and $C_0=(B_+-B_-)/(2x)$.
The profile inequality is
\begin{equation}\label{eq:shprof}
 A\bigl(B(m)+(2\alpha-1)xC_0+(L-1)x^2A\bigr)
 \le\mu(1+kC_0)^2.
\end{equation}

Apply Theorem~\ref{thm:kernel-tensorization} with $K=G$ and $j=4$.
The displayed pair inequality is exactly
\eqref{eq:kernel-pair-abstract}, since $k=2c/(1+d)$.
The profile domain is $0<x\le\iota_4(m)$, and
\eqref{eq:shprof} implies profile closure by
\eqref{eq:profile-closure-polynomial}. The remaining base cases are
increasing indicators on at most three active coordinates, verified
as described below. Thus \eqref{eq:shind} holds in every dimension,
and its balanced case completes \eqref{eq:shannon}.

The remaining scalar checks are implemented by \code{shannon.py}.
Logarithms are bounded by rational series with geometric tails;
the square roots in \eqref{eq:shpair} are eliminated algebraically.
The resulting polynomial signs are verified by Bernstein
coefficients and midpoint subdivision. For the induction base, outward
rounding and monotonicity bound the expressions on every closed cell
of a rational grid. The complete reductions and
row conventions are in \code{proof_details/Shannon_details.tex}.

\section{Computational supplement}\label{sec:check}
The computational supplement contains coefficient tables, mathematical
derivations, and verification programs using exact arithmetic and
rigorous directed rounding. The associated repository is
\url{https://github.com/vukhacky/higher-order-stability}.
From its root, \verb|bash verify.sh full| runs the endpoint,
Shannon and dimension-eight verifications, together with checks
associated with the analytic reductions. The README specifies the
smaller scope of each individual mode.
The endpoint verification is in \code{QSTAR_06};
\code{00_READ_QSTAR_06.md} identifies the checks for the analytic
inputs and coefficient tables.
From that directory, \verb|bash q06/verify.sh full| rebuilds every
endpoint certificate group and runs both integer implementations.
The \texttt{quick} mode checks identities, consistency of parameters,
contact enclosures and coverage of the parameter domain. It does not
recompute every sign certificate. The two integer implementations
share the analytic reductions and ball-arithmetic packet construction.

At the archive root, \verb|python -B -S shannon.py| verifies all
eleven entropy profiles with integer and rational arithmetic.
From \code{N8}, \verb|bash verify.sh| regenerates the sorted masks,
checks the majority transition and covers the full correlation
interval, including the lower-curvature estimate near one.
The directory \code{QSTAR_04} contains shared analytic inputs and
the computation at order $49/5$. Verification of the critical-order
comparison uses the endpoint suite in \code{QSTAR_06}.

Decimal endpoints are rational or outward-rounded ball enclosures;
$p_3$ is used through its certified isolation interval.
The README records the software environment and commands.
Each verifier specifies its input files, the parameter domain, and the
inequalities checked. Checks of file integrity and domain coverage do not
replace the verification of the pointwise inequalities.

\section*{Use of AI tools}
The author used ChatGPT (OpenAI) to explore proof strategies, formulate
and simplify auxiliary inequalities, and assist with the development
and drafting of mathematical arguments in Sections~\ref{sec:setup}--\ref{sec:finite-eight}
and Appendices~\ref{sec:capped-rademacher} and~\ref{sec:shannon}.
ChatGPT also assisted with exposition, symbolic calculations, development
and debugging of computational verification programs, preparation of
the LaTeX source and reproduction instructions, and checks of proof
dependencies and references. The computer-assisted parts rely on the
analytic reductions and the exact or directed-arithmetic checks
specified in Appendix~\ref{sec:check}. The author takes responsibility
for all statements, proofs, computations, code, references, and the
final presentation.

\bibliographystyle{IEEEtran}
\bibliography{Higher_Order_Noise_Stability}
\end{document}